\RequirePackage{fix-cm}
\documentclass[11pt,a4paper]{article}
\usepackage{microtype}
\usepackage[margin=26mm,includeheadfoot]{geometry}
\usepackage{amsmath,amssymb,mathtools,bm}
\usepackage[mathlines]{lineno}
\modulolinenumbers[5]
\usepackage{amsthm}
\usepackage{booktabs,tabularx,longtable,array}
\usepackage{graphicx}
\usepackage{float}
\usepackage{placeins}
\floatstyle{ruled}
\newfloat{algorithm}{htbp}{loa}[section]
\floatname{algorithm}{Algorithm}
\usepackage{enumitem}
\usepackage[numbers,sort&compress]{natbib}
\usepackage{chapterbib}
\usepackage{xcolor}
\usepackage{hyperref}

\graphicspath{{figures/}}
\hypersetup{
 colorlinks=true,
 linkcolor=blue!55!black,
 citecolor=blue!55!black,
 urlcolor=blue!55!black,
 pdfencoding=auto,
 pdftitle={Density Power Factor Adjustment for Adaptive False Discovery Rate Control under Factor Dependence},
 pdfauthor={Kazuharu Harada},
 pdfkeywords={density power divergence, factor model, false discovery proportion, multiple testing,
  proportion of true null hypotheses, redescending M-estimation, unnormalized model}}

\numberwithin{equation}{section}
\newtheorem{theorem}{Theorem}[section]
\newtheorem{proposition}[theorem]{Proposition}
\newtheorem{corollary}[theorem]{Corollary}

\theoremstyle{definition}
\newtheorem{assumption}[theorem]{Assumption}
\newtheorem{definition}[theorem]{Definition}
\theoremstyle{remark}
\newtheorem{remark}[theorem]{Remark}

\newcommand{\R}{\mathbb R}
\newcommand{\E}{\mathbb E}
\newcommand{\Pp}{\mathbb P}
\newcommand{\Var}{\operatorname{Var}}
\newcommand{\Cov}{\operatorname{Cov}}

\newcommand{\FDR}{\operatorname{FDR}}
\newcommand{\FDP}{\operatorname{FDP}}
\newcommand{\Power}{\operatorname{Power}}

\newcommand{\argmin}{\operatorname*{arg\,min}}

\newcommand{\Hnull}{\mathcal H_0}
\newcommand{\Halt}{\mathcal H_1}
\newcommand{\wh}{\widehat}

\title{Density Power Factor Adjustment for Adaptive \\
    False Discovery Rate Control under Factor Dependence}
\author{Kazuharu Harada \\[2mm]
\small Tokyo Medical University}
\date{December 10, 2026}

\renewcommand{\figurename}{Figure}
\renewcommand{\tablename}{Table}
\makeatletter
\renewcommand{\fnum@figure}{\figurename~\thefigure}
\renewcommand{\fnum@table}{\tablename~\thetable}
\makeatother

\begin{document}
\maketitle

\begin{abstract}
In large-scale testing, latent factors shared by test statistics can compromise false discovery rate control and reduce power. Factor adjustment removes a common component fitted by regressing the statistics on the loadings, where non-null signals act as outliers. Ignoring the proportion of null hypotheses makes testing conservative unless signals are rare. We propose density power factor adjustment, which fits an unnormalized null model whose total mass represents the null proportion. Its single criterion has a redescending score and estimates the realized factors and the null proportion without modeling non-null effects or assuming sparsity. With known loadings and scales, weakly dependent Gaussian errors and well-separated signals, both estimators are consistent, and the procedure asymptotically controls the false discovery rate with power tending to one. For estimated loadings and scales, we propose a Student t version with a scale adjustment motivated by an oracle calculation. In simulations, our methods were generally competitive with or superior to the methods compared and, particularly under strong signals aligned with the loadings, maintained false discovery rate control and high power. The Student version kept the false discovery rate near the nominal level in small samples, where other factor-adjusted procedures exceeded it.
\end{abstract}


\section{Introduction}
\label{sec:introduction}

A central goal of large-scale multiple testing is to detect as many true signals as possible while controlling the false discovery rate (FDR).
When the null $p$-values are valid, the Benjamini--Hochberg (BH) procedure controls the FDR under independence and under certain forms of positive dependence~\citep{benjaminiHochberg1995,benjaminiYekutieli2001}.
Under more general dependence, the BH procedure is no longer guaranteed to control the FDR at the nominal level.
The Benjamini--Yekutieli (BY) procedure controls the FDR under arbitrary dependence with valid null $p$-values, but it can be substantially more conservative and less powerful than BH~\citep{benjaminiYekutieli2001}.

In many applications, dependence among test statistics can be approximated well by a low-dimensional factor structure.
In gene expression studies, for example, this dependence often reflects shared biological and technical variation~\citep{leekStorey2007,leekEtAl2010,listgartenEtAl2010}.
This common variation has two consequences.
First, it can increase the variability of the number of false discoveries~\citep{owen2005,friguetEtAl2009}.
As a result, the false discovery proportion (FDP) in a given dataset can be much larger than the nominal level, even when the FDR, which is the expected FDP, is controlled~\citep{efron2007,delattreRoquain2015,klugerOwen2024}.
Second, it adds noise to each test statistic, which lowers the signal-to-noise ratio and can reduce power~\citep{leekStorey2007}.

Two lines of work use the factor structure to address these problems.
The first estimates the FDP conditional on the realized factors: \citet{fanHanGu2012} developed principal factor approximation for a known covariance matrix, and \citet{fanHan2017} extended it to unknown dependence.
The second, called factor adjustment, estimates the values of the factors in the observed dataset, which we call the factor realization, and removes the estimated common component~\citep{friguetEtAl2009,fanEtAl2019}.
\citet{leekStorey2008} showed that conditioning on a suitable low-dimensional latent representation can yield independent tests.
By removing a major source of dependence and variability, accurate factor adjustment can stabilize the FDP and improve power~\citep{friguetEtAl2009}.

A common approach estimates the factor realization by regressing the test statistics on their factor loadings; in this regression, non-null signals act as outliers relative to the null model.
With known loadings and least squares, the resulting bias in the estimated common component equals the projection of the signal vector onto the column space of the loading matrix (Section~\ref{sec:models}).
Even a small proportion of large signals can therefore cause a large bias, particularly when the signals are aligned with the loadings.

Existing procedures limit the influence of non-null signals on the estimated factor realization in several ways: least absolute deviations (LAD) regression~\citep{fanHanGu2012,wangEtAl2026ACE}, Huber regression~\citep{fanEtAl2019}, Tukey's bisquare regression~\citep{wangEtAl2017}, sparse estimation of hypothesis-specific mean shifts using $\Theta$-IPOD in LEAPP~\citep{sunZhangOwen2012}, preliminary tests that select candidate null hypotheses~\citep{friguetEtAl2009,duWu2020}, and negative controls~\citep{gagnonBartschSpeed2012,wangEtAl2017}.
LAD and Huber regression have bounded scores that do not vanish for large residuals.
Their bias from aligned signals is therefore small when signals are rare but grows with the non-null proportion.
By contrast, redescending scores, such as Tukey's bisquare, tend to zero as the absolute residual tends to infinity.

Even with accurate factor adjustment, the BH procedure can be conservative.
Under independence, with uniformly distributed null $p$-values, its FDR equals $\pi_0 q$, where $q$ is the nominal level and $\pi_0$ is the proportion of null hypotheses~\citep{benjaminiHochberg1995,benjaminiYekutieli2001}.
The shortfall $(1-\pi_0)q$ is non-negligible unless signals are rare.
Adaptive procedures reduce this conservativeness by estimating $\pi_0$ and using the estimate to adjust the critical values~\citep{storey2002,storeyTaylorSiegmund2004}.
When the theoretical null distribution is in doubt, empirical-null methods estimate it from the test statistics~\citep{efron2004}; the method of \citet{jinCai2007}, based on the empirical characteristic function, also estimates the non-null proportion.
Dependence makes $\pi_0$ harder to estimate.
Under factor-model dependence, \citet{friguetCauseur2011} derived the bias and variance of standard estimators of $\pi_0$ and proposed factor-adjusted estimation, while \citet{baiJeng2025} used principal factor approximation with a known covariance matrix to improve estimation of the non-null proportion.

The bias of bounded-score factor estimators and the conservativeness of the BH procedure both arise when non-null hypotheses form a non-negligible proportion.
Factor adjustment and estimation of $\pi_0$ are also connected, because $\pi_0$ is estimated from the factor-adjusted statistics, which depend on the estimated common component.
Non-null signals that distort the factor estimate can therefore also distort the estimate of $\pi_0$ and the adaptive threshold.
Several existing procedures perform the two tasks in sequence, using separate criteria: they first estimate the factor realization and then estimate $\pi_0$ from the factor-adjusted $p$-values~\citep{friguetEtAl2009,friguetCauseur2011,lanDu2019,duWu2020}.
MOUTHWASH performs the two tasks jointly by penalized marginal likelihood, assuming a unimodal effect distribution with its mode at zero, whose point mass at zero corresponds to $\pi_0$~\citep{gerardStephens2020}.

We propose density power factor adjustment (DPFA), an adaptive procedure for multiple testing of means that estimates the factor realization and $\pi_0$ jointly from a single criterion, without modeling the distribution of non-null effects or assuming sparsity.
The criterion applies the scoring rule associated with density power divergence (DPD)~\citep{basuEtAl1998} to an unnormalized working model for the null component~\citep{kanamoriFujisawa2015}.
The resulting density power weight decreases to zero as the absolute residual increases.
Its derivative gives a redescending score for the factor realization.
Its average over hypotheses is the fitted multiplicative coefficient of the working model and estimates $\pi_0$.
Strongly separated signals thus have negligible influence on both estimates, without being identified individually.
For finite samples, an additive correction to the estimate of $\pi_0$ gives the testing denominator, and when the loadings and residual scales are estimated, a Student $t$ approximation with a scale adjustment motivated by an oracle calculation reduces the miscalibration of residual $p$-values.

Our main contributions are as follows.
\begin{enumerate}
 \item We derive a profile criterion and an IRLS algorithm for joint estimation of the factor realization and $\pi_0$, together with the corrected testing denominator and the Student calibration for estimated loadings and residual scales.
 \item For the procedure based on the standard normal density with known loadings and residual scales, we show under weakly dependent Gaussian errors and strong signal separation that the factor realization and $\pi_0$ estimators are jointly consistent and that the FDP and FDR converge to $\min(q,\pi_0)$.
 This limit is the nominal level when $q<\pi_0$, whereas the fixed denominator $m$ gives $\pi_0q$.
 \item In simulations, we examine the theoretical results in finite samples with known loadings and residual scales, and compare DPFA with existing procedures when the loadings and residual scales are estimated.
\end{enumerate}

The remainder of the paper is organized as follows.
Section~\ref{sec:factor-adjusted-multiple-testing} introduces the factor model and the multiple testing framework, and Section~\ref{sec:density-power-factor-adjustment} presents the estimation criterion, the computational procedure, and the testing rule.
Section~\ref{sec:theory} presents the theoretical results, Section~\ref{sec:numerical-studies} reports the numerical studies, and Section~\ref{sec:discussion} discusses the results and possible extensions.
Proofs and additional computational and simulation details are given in the appendices.

\section{Factor-adjusted multiple testing}
\label{sec:factor-adjusted-multiple-testing}

\subsection{Factor model and contamination by non-null signals}
\label{sec:models}

We consider multiple testing of means under an individual-level factor model.
For individual $i=1,\ldots,n$ and variable $j=1,\ldots,m$, let
\[
 V_{ij}=\theta_j+b_j^\mathsf T f_i+u_{ij},
\]
where $\theta_j$ is the mean of variable $j$, $f_i\in\R^K$ is the vector of common factors for individual $i$, $b_j\in\R^K$ is the loading vector of variable $j$, and $u_i=(u_{i1},\ldots,u_{im})^\mathsf T$ is the residual vector for individual $i$.
The factor vectors $f_1,\ldots,f_n$ are independent and identically distributed (i.i.d.) with mean zero and covariance matrix $I_K$, without loss of generality.
The residual vectors $u_1,\ldots,u_n$, which are independent of the factor vectors, are also i.i.d.\ with mean zero and finite variances.
Let $s_j=\sqrt{\Var(u_{ij})}>0$ denote the residual scale of variable $j$.
A bar denotes a sample mean over the $n$ individuals; for example, $\overline V_j=n^{-1}\sum_{i=1}^nV_{ij}$.
We treat the number of factors $K$ as known, as in \citet{wangEtAl2017}.
In applications, $K$ is typically selected by eigenvalue-ratio~\citep{ahnHorenstein2013} or information criteria~\citep{baiNg2002}, as in related factor-adjusted testing procedures~\citep{fanHan2017,lanDu2019,duWu2020}.

For each variable $j$, define
\begin{align}
 Y_j&=\sqrt n\,\overline V_j/s_j,\quad x_j=b_j/s_j,\quad W^\star=\sqrt n\,\overline f,
 \notag\\
 \delta_{jn}&=\sqrt n\,\theta_j/s_j,\quad
 \varepsilon_j=\sqrt n\,\overline u_j/s_j.
 \label{eq:fixed-alternative}
\end{align}
By the central limit theorem, $W^\star$ converges in distribution to $N_K(0,I_K)$ as $n\to\infty$, so the factor realization does not vanish even though the factors have mean zero.
We formulate the testing problem with the following factor model for the $m$ standardized sample means:
\begin{equation}
 Y=XW^\star+\delta_n+\varepsilon,\qquad
 \E(\varepsilon\mid X,W^\star,\delta_n)=0,\qquad
 \Cov(\varepsilon\mid X,W^\star,\delta_n)=C,\quad C_{jj}=1.
 \label{eq:standard-sequence}
\end{equation}
Here $X=(x_1,\ldots,x_m)^\mathsf T\in\R^{m\times K}$ is the standardized loading matrix.
We write $W^\star\in\R^K$ for the true factor realization; it determines the common component $XW^\star$ of the observed dataset on the scale of the test statistics.
The vector $\delta_n$ contains the standardized signals, and $C$ is the correlation matrix of the errors.
Unless otherwise stated, expectations and covariances are evaluated with $X,W^\star,\delta_n$ held fixed.
The guarantees in Section~\ref{sec:consistency-fdr} specialize this model to jointly Gaussian errors with weak residual dependence.
Appendix~\ref{app:model-derivations} gives the derivation from individual-level data and describes estimation of the loadings and residual scales.

For a candidate value $W\in\R^K$, define the factor-adjusted residual by
\begin{equation}
 R_j(W)=Y_j-x_j^\mathsf T W.
 \label{eq:residual}
\end{equation}
At the true factor realization, $R_j(W^\star)=\delta_{jn}+\varepsilon_j$, which equals the standardized error $\varepsilon_j$ under the null hypothesis $\delta_{jn}=0$.
If $X$ has full column rank, the least squares (LS) estimator $\wh W_{\mathrm{LS}}=(X^\mathsf TX)^{-1}X^\mathsf TY$ satisfies
\begin{equation}
 \E(\wh W_{\mathrm{LS}})-W^\star
 =(X^\mathsf TX)^{-1}\sum_{j=1}^m\delta_{jn}x_j.
 \label{eq:ls-bias}
\end{equation}
Equivalently, the bias of the estimated common component $X\wh W_{\mathrm{LS}}$ is the projection of $\delta_n$ onto the column space of $X$.
This bias is large when $\delta_n$ has a large component along a column of $X$, that is, when the signals are aligned with a loading coordinate.

By \eqref{eq:fixed-alternative}, if $\theta_j\ne0$ and $s_j>0$ are fixed, then $|\delta_{jn}|\to\infty$ as $n\to\infty$, whereas under local alternatives $\theta_{jn}=d_js_j/\sqrt n$ with fixed $d_j\in\mathbb R\setminus\{0\}$, the standardized signal $\delta_{jn}=d_j$ remains bounded as $n\to\infty$.
We mainly consider diverging signals: the theory in Section~\ref{sec:consistency-fdr} requires the smallest absolute non-null signal to diverge as the number of hypotheses increases.

\subsection{False discovery rate and adaptive step-up testing}
\label{sec:stepup-preliminaries}

For each $j=1,\ldots,m$, we test $H_{0j}:\theta_j=0$ against $\theta_j\ne0$, equivalently $H_{0j}:\delta_{jn}=0$ against $\delta_{jn}\ne0$.
Let $\Hnull$ and $\Halt$ denote the index sets of true null and non-null hypotheses, respectively:
\begin{equation}
 \Hnull=\{j\in\{1,\ldots,m\}:\delta_{jn}=0\},\qquad
 \Halt=\{1,\ldots,m\}\setminus\Hnull.
 \label{eq:null-sets}
\end{equation}
Writing $|\cdot|$ for the number of elements in a set, define the numbers of null and non-null hypotheses by
\[
 m_0=|\Hnull|,\qquad m_1=|\Halt|,
\]
so that $m_0+m_1=m$.
The null proportion is $\pi_{0m}=m_0/m$; in the asymptotic results of Section~\ref{sec:consistency-fdr}, $\pi_0$ denotes its limit.
For a set $\mathcal R$ of rejected hypotheses, define
\begin{equation}
 \FDP=\frac{|\mathcal R\cap\Hnull|}{\max(|\mathcal R|,1)},\qquad
 \FDR=\E(\FDP),\qquad
 \Power=\frac1{m_1}\sum_{j\in\Halt}\Pp(j\in\mathcal R)\quad(m_1>0).
 \label{eq:fdp-fdr-definition}
\end{equation}

Let $P_j\in[0,1]$ denote the $p$-value for $H_{0j}$, and let $P_{(1)}\le\cdots\le P_{(m)}$ denote the ordered $p$-values.
A null $p$-value is valid, or super-uniform, if $\Pp(P_j\le t)\le t$ for every $t\in[0,1]$.
For a prespecified level $q\in(0,1)$ and a positive denominator $D$, the rejection rank of the linear step-up procedure is
\begin{equation}
 \wh r(D)=\max\left(\left\{r\in\{1,\ldots,m\}:P_{(r)}\le rq/D\right\}\cup\{0\}\right).
 \label{eq:general-stepup}
\end{equation}
The rejection set is empty if $\wh r=0$; otherwise, hypotheses with $P_j\le P_{(\wh r)}$ are rejected.
The ordinary BH procedure uses $D=m$.
If each null $p$-value is valid and independent of all other $p$-values, the FDR of the BH procedure is at most $q\pi_{0m}$, with equality when the null $p$-values are uniform~\citep{benjaminiHochberg1995,benjaminiYekutieli2001}.
Adaptive procedures replace $m$ with an estimate of $m_0$, the number of true null hypotheses~\citep{storey2002,storeyTaylorSiegmund2004}.
The Storey-type estimator uses the $p$-values above a fixed $\lambda\in[0,1)$, which come mostly from null hypotheses because non-null $p$-values tend to be small, and divides their number by $1-\lambda$.

Underestimating $m_0$ enlarges the critical values $rq/D$ and can inflate the FDP.
A standard remedy adds one to the numerator of the Storey-type estimator~\citep{storeyTaylorSiegmund2004}, giving
\begin{equation}
 D_{\mathrm{St}}^{+}
 =\frac{1+\sum_{j=1}^m I(P_j>\lambda)}{1-\lambda},
 \label{eq:storey-corrected-denominator}
\end{equation}
where $I(\cdot)$ is the indicator function.
If the $p$-values are independent and the null $p$-values are valid, the step-up procedure with this denominator controls the FDR at level $q$ in finite samples~\citep{blanchardRoquain2009}.

\section{Factor adjustment using a density power criterion}
\label{sec:density-power-factor-adjustment}

\subsection{Unnormalized model and profile criterion}
\label{sec:dp-profile-criterion}

Our method, DPFA, uses either the standard normal density $\phi$ or the Student $t$ density $f_\nu$, with $\nu>0$ degrees of freedom, as its working null density for the factor-adjusted residuals.
We write $f_0$ for either choice.
For quantities indexed by the working density, the subscripts $0$, $\phi$, and $\nu$ denote the common notation, the normal choice, and the Student choice, respectively.
The normal choice gives DPFA-n. DPFA-t combines the Student choice with a scale adjustment for estimated loadings and residual scales, as described in Section~\ref{sec:dpfa-n-t}.

For a coefficient $c>0$, we use $c f_0$ as an unnormalized working model for the null component.
The total mass of this model is $c$, and the fitted coefficient is used as an estimator of the null proportion.
For fixed $\gamma>0$, define $J_{\gamma,0}:=\int_{\mathbb R} f_0(r)^{1+\gamma}\,dr$, which is finite and positive for both choices.
Applying the scoring rule associated with DPD to this unnormalized model gives the empirical criterion~\citep{kanamoriFujisawa2015}
\begin{equation}
 L_{\gamma,0}(c,W)
 =J_{\gamma,0}c^{1+\gamma}
 -\frac{1+\gamma}{\gamma}c^\gamma
  \frac1m\sum_{j=1}^m f_0\{R_j(W)\}^\gamma.
 \label{eq:unnormalized-dpd}
\end{equation}
Here $R_j(W)$ is the factor-adjusted residual in~\eqref{eq:residual}.
\begin{proposition}[Profiling the coefficient of the null model]
\label{prop:profile-equivalence}
For fixed $W$, the unique minimizer of \eqref{eq:unnormalized-dpd} over $c>0$ is
\begin{equation}
 \wh c_{\gamma,0}(W)
 =\frac1{mJ_{\gamma,0}}\sum_{j=1}^m f_0\{R_j(W)\}^{\gamma}.
 \label{eq:profile-c}
\end{equation}
Substituting this minimizer gives
$L_{\gamma,0}\{\wh c_{\gamma,0}(W),W\}
 =-J_{\gamma,0}\wh c_{\gamma,0}(W)^{1+\gamma}/\gamma$.
Hence, minimizing $L_{\gamma,0}\{\wh c_{\gamma,0}(W),W\}$ over $W$ is equivalent to maximizing $\wh c_{\gamma,0}(W)$.
If $\wh W$ is a local maximizer of $\wh c_{\gamma,0}$, then $(\wh c_{\gamma,0}(\wh W),\wh W)$ is a local minimizer of $L_{\gamma,0}$ over $(c,W)$.
\end{proposition}

The proof of Proposition~\ref{prop:profile-equivalence} is given in Appendix~\ref{app:proofs}.
Because $c$ is not restricted to $(0,1]$, the null proportion estimate can exceed one in finite samples.

The profiled coefficient~\eqref{eq:profile-c} is an average of weights.
Define the density power weight
\begin{equation}
 w_{\gamma,0}(r)=\frac{f_0(r)^\gamma}{J_{\gamma,0}}.
 \label{eq:density-power-weight}
\end{equation}
For $R\sim f_0$, $\E\{f_0(R)^\gamma\}=J_{\gamma,0}$, so $\E\{w_{\gamma,0}(R)\}=1$.
We call $\wh c_{\gamma,0}$ the profile criterion and write
\begin{equation}
 Q_{\gamma,0,m}(W)
 :=\wh c_{\gamma,0}(W)
 =\frac1m\sum_{j=1}^m w_{\gamma,0}\{R_j(W)\},
 \label{eq:family-profile}
\end{equation}
which is maximized to estimate the factor realization.
If the null residuals have density $f_0$ and the non-null residuals are well separated from zero, $\E Q_{\gamma,0,m}(W^\star)$ is close to $\pi_{0m}$, because large residuals receive weights close to zero.

With $f_0=\phi$, the normalizing constant and weight are
\begin{equation}
 J_{\gamma,\phi}=\frac{(2\pi)^{-\gamma/2}}{\sqrt{1+\gamma}},
 \qquad
 w_{\gamma,\phi}(r)=\sqrt{1+\gamma}\exp\left(-\frac{\gamma r^2}{2}\right).
 \label{eq:normal-kernel}
\end{equation}
The corresponding profile criterion is therefore
\begin{equation}
 Q_{\gamma,\phi,m}(W)
 =\frac{\sqrt{1+\gamma}}{m}\sum_{j=1}^m
 \exp\left[-\frac{\gamma}{2}\{Y_j-x_j^\mathsf TW\}^2\right].
 \label{eq:normalized-objective}
\end{equation}
Residuals near zero receive weights close to the maximum $\sqrt{1+\gamma}$, and the weight decreases as $|r|$ increases, more rapidly for larger $\gamma$.
Choosing $\gamma$ thus trades robustness to non-null signals against efficiency when the model holds~\citep{basuEtAl1998}.
Maximizing~\eqref{eq:normalized-objective} is equivalent to minimizing $\sum_{j=1}^m\rho_\gamma\{R_j(W)\}$ with Welsch's loss $\rho_\gamma(r)=\gamma^{-1}\{1-\exp(-\gamma r^2/2)\}$ at unit scale~\citep{hollandWelsch1977}.

\subsection{Factor estimation and computation}
\label{sec:factor-estimation}

The criterion $Q_{\gamma,0,m}$ is not concave and has no closed-form maximizer.
We define the score function associated with the density power weight $w_{\gamma,0}$ and write the gradient of the criterion as
\begin{equation}
 \begin{aligned}
  \psi_{\gamma,0}(r)&:=-w_{\gamma,0}'(r),\\
  \nabla_W Q_{\gamma,0,m}(W)
  &=\frac1m\sum_{j=1}^m x_j\psi_{\gamma,0}\{R_j(W)\}.
 \end{aligned}
 \label{eq:dp-score}
\end{equation}
Every local maximizer over $\R^K$ solves the estimating equation $\nabla_W Q_{\gamma,0,m}(W)=0$.
Define the associated iteratively reweighted least squares (IRLS) weights by
\begin{equation}
 \omega_{\gamma,0}(r):=\frac{\psi_{\gamma,0}(r)}{r},\qquad r\ne0.
 \label{eq:irls-weight}
\end{equation}
For either choice of $f_0$, the weights extend continuously to $r=0$ and are finite and positive.
Fixing the weights at the current residuals turns the estimating equation into a weighted least squares problem, giving the IRLS updates~\citep{hollandWelsch1977} in Algorithm~\ref{alg:mm-irls}.
Because the criterion may have several local maxima, the result can depend on the initial estimate.
In this paper, we use a regression M-estimate with Huber's loss~\citep{huber1964} as the default initialization.

\begin{algorithm}[H]
\setlength{\abovedisplayskip}{6pt}
\setlength{\belowdisplayskip}{6pt}
\setlength{\abovedisplayshortskip}{3pt}
\setlength{\belowdisplayshortskip}{3pt}
\caption{IRLS for a fixed working null density}
\label{alg:mm-irls}
\textbf{Input:} $(Y,X)$, fixed $f_0\in\{\phi,f_\nu\}$ and $\gamma>0$, a finite initial estimate $W^{(0)}\in\R^K$, tolerance $\epsilon>0$, and iteration limit $T_{\max}\in\{1,2,\ldots\}$.\\
\textbf{Output:} Factor estimate $\wh W_{\gamma,0}$, criterion value $Q_{\gamma,0,m}(\wh W_{\gamma,0})$, and termination status.
\begin{enumerate}[label=\arabic*.,leftmargin=2em,itemsep=2pt,topsep=4pt]
 \item Set $t=0$.
 \item Compute the residuals and weights:
 \[
  r_j^{(t)}=Y_j-x_j^\mathsf T W^{(t)},\qquad
  \omega_j^{(t)}=\omega_{\gamma,0}(r_j^{(t)}).
 \]
 \item Solve the weighted least squares problem:
 \begin{equation}
  W^{(t+1)}\in\argmin_{v\in\R^K}
  \sum_{j=1}^m\omega_j^{(t)}(Y_j-x_j^\mathsf T v)^2.
  \label{eq:mm-irls-update}
 \end{equation}
 \item Recompute the criterion. If
 \[
  \frac{|Q_{\gamma,0,m}(W^{(t+1)})-Q_{\gamma,0,m}(W^{(t)})|}
       {\max\{1,|Q_{\gamma,0,m}(W^{(t)})|\}}\le\epsilon
 \]
 holds, return $\wh W_{\gamma,0}=W^{(t+1)}$ with status \emph{converged}.
 \item If $t+1=T_{\max}$, return $\wh W_{\gamma,0}=W^{(t+1)}$ with status \emph{not converged}.
 Otherwise, set $t\leftarrow t+1$ and return to step 2.
\end{enumerate}
\end{algorithm}

For the normal and Student choices, differentiating the density power weights gives
\[
 \begin{aligned}
  \psi_{\gamma,\phi}(r)
  &\propto r\exp(-\gamma r^2/2),\\
  \psi_{\gamma,\nu}(r)
  &\propto r(1+r^2/\nu)^{-\gamma(\nu+1)/2-1},
 \end{aligned}
\]
where the proportionality constants are positive and independent of $r$.
For fixed $\gamma>0$ and $\nu>0$, exponential decay dominates the linear factor in the normal score, while the absolute Student score is of order $|r|^{-\gamma(\nu+1)-1}$ as $|r|\to\infty$.
Both scores are therefore \emph{redescending}, meaning that $\psi_{\gamma,0}(r)\to0$ as $|r|\to\infty$.
For a fixed loading $x_j$, the contribution $x_j\psi_{\gamma,0}\{R_j(W)\}$ to the estimating equation in~\eqref{eq:dp-score} consequently tends to zero as the absolute residual grows.
This property limits the effect of large non-null residuals on factor estimation.

\begin{proposition}[MM characterization and monotonicity]
\label{prop:mm-monotonicity}
Fix data $(Y,X)$, $\gamma>0$, and either choice of $f_0$. Starting from any $W^{(0)}\in\R^K$, apply the exact updates in~\eqref{eq:mm-irls-update}.
Each update maximizes a quadratic minorant of $Q_{\gamma,0,m}$ that agrees with the criterion at the current iterate.
The updates therefore form a minorization--maximization (MM) algorithm~\citep{hunterLange2004}.
Consequently, at every iteration,
\begin{align}
 Q_{\gamma,0,m}(W^{(t+1)})&\ge Q_{\gamma,0,m}(W^{(t)}),
 \label{eq:mm-profile-increase}\\
 L_{\gamma,0}\{\wh c_{\gamma,0}(W^{(t+1)}),W^{(t+1)}\}
 &\le L_{\gamma,0}\{\wh c_{\gamma,0}(W^{(t)}),W^{(t)}\}.
 \label{eq:mm-profile-decrease}
\end{align}
\end{proposition}

Appendix~\ref{app:mm-monotonicity-proof} proves Proposition~\ref{prop:mm-monotonicity}, and Appendix~\ref{app:computation} gives implementation details.

\subsection{Null proportion estimation and step-up testing}
\label{sec:dpd-stepup}

Define the estimated residuals and the density power estimate of the null proportion by
\begin{align}
 \wh R_j&=Y_j-x_j^\mathsf T\wh W_{\gamma,0},
 \label{eq:estimated-residual}\\
 \wh c_{\gamma,0,\mathrm{raw}}
 &=Q_{\gamma,0,m}(\wh W_{\gamma,0})
 =\frac1m\sum_jw_{\gamma,0}(\wh R_j).
 \label{eq:raw-null-mass}
\end{align}
Within this subsection, write $\wh c_{\mathrm{raw}}=\wh c_{\gamma,0,\mathrm{raw}}$.

We now apply the $+1$ correction of Section~\ref{sec:stepup-preliminaries} to the density power weights.
Let their upper bound be
\[
 M_{\gamma,0}=\sup_r w_{\gamma,0}(r)
 =\frac{f_0(0)^\gamma}{J_{\gamma,0}}.
\]
Since $\E\{w_{\gamma,0}(R)\}=1$ for $R\sim f_0$ and $f_0$ is bounded, $1\le M_{\gamma,0}<\infty$.
The rescaled weights $w_{\gamma,0}(r)/M_{\gamma,0}$ lie in $[0,1]$ and have expectation $1/M_{\gamma,0}$ when $R\sim f_0$; they play the role of the indicators $I(P_j>\lambda)$ in~\eqref{eq:storey-corrected-denominator}.
As in that denominator, we add one, the largest possible value of a single rescaled weight, to their sum and divide by their expectation.
This gives the testing denominator
\begin{gather}
 \wh m_0^+
 =m\wh c_{\mathrm{raw}}+M_{\gamma,0}
 =M_{\gamma,0}\left\{1+\sum_{j=1}^m
      \frac{w_{\gamma,0}(\wh R_j)}{M_{\gamma,0}}\right\}.
 \label{eq:safe-null-count}
\end{gather}
On the original weight scale, the correction adds $M_{\gamma,0}$, the largest possible weight of a single residual.
We do not truncate $\wh c_{\mathrm{raw}}$ at one or $\wh m_0^+$ at $m$.

Let $F_0$ be the distribution function of $f_0$.
The two-sided $p$-values are
\begin{equation}
 P_j=2\{1-F_0(|\wh R_j|)\}.
 \label{eq:reference-pvalue}
\end{equation}
We apply the step-up procedure~\eqref{eq:general-stepup} with denominator $\wh m_0^+$, giving the rejection rank $\wh r=\wh r(\wh m_0^+)$.

\begin{definition}[Density power factor adjustment with a fixed working null density]
\label{def:proposed-procedure}
Fix $q$, $\gamma$, $f_0$, and a factor estimation rule, such as Algorithm~\ref{alg:mm-irls}, before observing the data.
Apply the rule to $(Y,X)$ to obtain $\wh W_{\gamma,0}$.
From the same data, compute the residuals, the null proportion estimate, the denominator, and the $p$-values in~\eqref{eq:estimated-residual}--\eqref{eq:reference-pvalue}.
Then form the rejection set from the rejection rank $\wh r$, as described in Section~\ref{sec:stepup-preliminaries}.
\end{definition}

\begin{remark}[Role of the correction]
The correction is a heuristic aimed at finite-sample performance, and it is asymptotically negligible.
With $f_0=\phi$, $\wh m_0^+/m=\wh c_{\mathrm{raw}}+M_{\gamma,\phi}/m$, where $M_{\gamma,\phi}=\sqrt{1+\gamma}$; for fixed $\gamma$, the second term vanishes as $m\to\infty$, so the uncorrected denominator $m\wh c_{\mathrm{raw}}$ leads to the same asymptotic conclusions under the conditions of Theorem~\ref{thm:joint-fdr-known-x}.
We do not establish finite-sample FDR control for DPFA.
\end{remark}

\subsection{DPFA-n and DPFA-t}
\label{sec:dpfa-n-t}

The same working null density is used in all three steps: factor estimation, null proportion estimation, and $p$-value calculation.
With $f_0=\phi$, Definition~\ref{def:proposed-procedure} gives \emph{DPFA-n}.
Section~\ref{sec:consistency-fdr} studies this procedure when the loadings and residual scales are known and the errors are jointly Gaussian with weak residual dependence.

When the loadings and residual scales are estimated from individual-level data, we use \emph{DPFA-t}, which combines a Student $t$ working density with a scale adjustment for the error in the estimated loadings.
Let $Z=\sqrt n\,\overline V$ with $\overline V=(\overline V_1,\ldots,\overline V_m)^\mathsf T$.
Let $\wh B$ be the estimated loading matrix and $\wh S$ the diagonal matrix of estimated residual scales, both obtained by principal component analysis (PCA) as described in Appendix~\ref{app:model-derivations}.
We apply the procedure to $\wh Y=\wh S^{-1}Z$ and $\wh X=\wh S^{-1}\wh B$.
The $n\times K$ matrix $\wh G$ of estimated factor scores is normalized so that $\wh G^\mathsf T\wh G=nI_K$; the scale adjustment below is expressed in this normalization.

The scale adjustment is motivated by an idealized (oracle) calculation.
Suppose that the individual-level residuals are Gaussian, that the loadings are estimated by regressing each variable on the true centered factors, and that the factor realization is set to its true value.
Estimating the loadings then increases the variance of the factor-adjusted sample mean by a factor that depends on the factor realization.
Under a null hypothesis, dividing this mean by the estimated residual scale and by the square root of this factor gives a statistic that, conditionally on the factors, has exactly the $t_{n-K-1}$ distribution (Appendix~\ref{app:oracle-studentization}).
This calculation does not account for PCA estimation of the factor space or for estimation of the factor realization from the same test statistics, so the Student $t$ distribution is an approximation to the null residual distribution in DPFA-t.

For DPFA-t, set $\nu=n-K-1>0$ and let $F_\nu$ be the distribution function corresponding to $f_\nu$.
DPFA-t consists of the following steps.
\begin{enumerate}[label=(\roman*),leftmargin=2em]
 \item Apply Algorithm~\ref{alg:mm-irls} to $(\wh Y,\wh X)$ with working null density $f_0=f_\nu$ to obtain a pilot estimate $\wh W^{\mathrm{pil}}$.
 \item Compute the scale factor
 \begin{equation}
  \wh a=\left(1+\frac{\|\wh W^{\mathrm{pil}}\|_2^2}{n}\right)^{1/2}
  \label{eq:dpfa-loading-scale}
 \end{equation}
 and keep it fixed.
 Apply Algorithm~\ref{alg:mm-irls} again to $(\wh Y/\wh a,\wh X/\wh a)$ with working null density $f_0=f_\nu$, using $\wh W^{\mathrm{pil}}$ as the initial value. Denote the resulting estimate by $\wh W^{\mathrm t}$.
 \item Calculate
 \begin{equation}
  \begin{gathered}
  r_j^{\mathrm t}=\frac{\wh Y_j-\wh x_j^\mathsf T\wh W^{\mathrm t}}{\wh a},\qquad
  \wh c_{\mathrm{t,raw}}=\frac1m\sum_j w_{\gamma,\nu}(r_j^{\mathrm t}),
  \qquad
  P_j^{\mathrm t}=2\{1-F_\nu(|r_j^{\mathrm t}|)\},
  \end{gathered}
  \label{eq:dpfa-t-output}
 \end{equation}
 where $w_{\gamma,\nu}=f_\nu^\gamma/J_{\gamma,\nu}$ and $J_{\gamma,\nu}=\int f_\nu^{1+\gamma}$.
 Apply the step-up rule~\eqref{eq:general-stepup} to $P_j^{\mathrm t}$ with denominator $m\wh c_{\mathrm{t,raw}}+M_{\gamma,\nu}$, where $M_{\gamma,\nu}=\sup_r w_{\gamma,\nu}(r)$.
\end{enumerate}
Dividing $\wh Y$ and $\wh X$ by $\wh a$ is equivalent to fitting $\wh Y$ and $\wh X$ with the scaled working null density $f_{\nu,\wh a}(r)=\wh a^{-1}f_\nu(r/\wh a)$, whose normalized weight $w_{\gamma,\nu}(r/\wh a)$ has the same upper bound $M_{\gamma,\nu}$; hence the denominator correction is unchanged (Appendix~\ref{app:fixed-scale-refit}).
\section{Theoretical properties}
\label{sec:theory}

We first study the population weights and scores for the normal and Student working null densities, allowing a general non-null distribution.
We then establish joint consistency and asymptotic FDP and FDR limits for DPFA-n with known loadings and residual scales under weakly dependent Gaussian errors.
The consistency and testing guarantees allow estimation and testing to use the same data.
Proofs are presented in Appendix~\ref{app:proofs}.

\subsection{Population targets and mean scores}

Fix $\gamma>0$ and $f_0\in\{\phi,f_\nu\}$, with fixed $\nu>0$ for the Student choice.
For these population calculations, hold $X$ and $W^\star$ fixed and specify the residual laws directly on the scale used in the criterion.
Let $F_j$ denote the distribution of $R_j(W^\star)$, with $F_j=F_0$ for $j\in\Hnull$, where $F_0$ has density $f_0$.
For $m_1>0$, the average marginal distribution across hypotheses is
\begin{equation}
 G_m=\frac1m\sum_{j=1}^m F_j
 =\pi_{0m}F_0+(1-\pi_{0m})F_{1m},
 \label{eq:population-mixture}
\end{equation}
where $F_{1m}=m_1^{-1}\sum_{j\in\Halt}F_j$ is the average non-null marginal distribution.
We use the density power weight $w_{\gamma,0}$ in~\eqref{eq:density-power-weight} and its score $\psi_{\gamma,0}$ in~\eqref{eq:dp-score}.

\begin{proposition}[Population targets and attenuation under location shifts]
\label{prop:population-targets}
The oracle population target of the null proportion estimator and the expected gradient at the true factor realization satisfy
\begin{align}
 c_{\gamma,0,m}^{\mathrm{or}}
 :=\E Q_{\gamma,0,m}(W^\star)
 =\int_{\mathbb R}w_{\gamma,0}(r)\,dG_m(r)
 &=\pi_{0m}+\frac{1-\pi_{0m}}{J_{\gamma,0}}
       \int_{\mathbb R}f_0(r)^\gamma\,dF_{1m}(r),
 \label{eq:population-null-target}\\
 \E\{\nabla_W Q_{\gamma,0,m}(W^\star)\}
 &=\frac1m\sum_{j\in\Halt}x_j
       \int_{\mathbb R}\psi_{\gamma,0}(r)\,dF_j(r).
 \label{eq:population-score-target}
\end{align}
Let $H_\mu$ denote the distribution of $\mu+U$, where the distribution of the real-valued random variable $U$ does not depend on $\mu$.
For either choice of $f_0$, as $|\mu|\to\infty$,
\begin{equation}
 \E\{w_{\gamma,0}(\mu+U)\}\longrightarrow0,\qquad
 \E\{|\psi_{\gamma,0}(\mu+U)|\}\longrightarrow0.
 \label{eq:population-attenuation}
\end{equation}
\end{proposition}

The excess of $c_{\gamma,0,m}^{\mathrm{or}}$ over $\pi_{0m}$ is the overlap of the non-null distribution with the density power weight.
The location-shift result makes this overlap and the mean absolute score contribution vanish as the non-null distribution moves away from zero.
For non-null marginal distributions, we have
$F_{1m}=m_1^{-1}\sum_{j\in\Halt}H_{\mu_j}$.
If $\min_{j\in\Halt}|\mu_j|\to\infty$, the convergence in~\eqref{eq:population-attenuation} is uniform over these shifts, so $c_{\gamma,0,m}^{\mathrm{or}}-\pi_{0m}\to0$.
Moreover,
\[
 \bigl\|\E\{\nabla_WQ_{\gamma,0,m}(W^\star)\}\bigr\|_2
 \le(1-\pi_{0m})\max_j\|x_j\|_2
      \max_{j\in\Halt}\int_{\mathbb R}|\psi_{\gamma,0}(r)|\,dF_j(r).
\]
Thus, if the loadings are uniformly bounded, the non-null contribution to the estimating equation vanishes regardless of signal alignment.

Under normal shifts $R=\mu+\varepsilon$, with $\varepsilon\sim N(0,1)$, the expected weight and mean score decay exponentially in $\mu^2$ for the normal working density.
For the Student working density with fixed $\nu$, they decay at polynomial rates $|\mu|^{-\gamma(\nu+1)}$ and $|\mu|^{-\gamma(\nu+1)-1}$, respectively.
Appendix~\ref{app:normal-shift-proof} gives the precise formulas and their derivations.

For comparison, take standard normal null residuals and non-null residuals $\mu+\varepsilon$, with $\varepsilon\sim N(0,1)$, at unit residual scale.
The non-null mean score $\E\{\psi(\mu+\varepsilon)\}$ equals $\mu$ for LS and $2\Phi(\mu)-1$ for LAD.
For Huber regression with fixed tuning constant $\kappa>0$, it is $\kappa\operatorname{sign}(\mu)+o(1)$ as $|\mu|\to\infty$, whereas Tukey's bisquare mean score tends to zero.
For each of these regression M-estimators, the expected estimating function at $W^\star$ is the loading-weighted sum of the non-null mean scores, as in~\eqref{eq:population-score-target}.
With aligned signals, LS contributions can grow with signal strength, and LAD and Huber contributions can remain nonzero; for uniformly bounded loadings, Tukey and density power contributions vanish under the separation condition above.
Appendix~\ref{app:normal-shift-proof} verifies these comparisons.
A non-negligible non-null proportion causes two distortions.
The non-null term in the expected estimating function is $m_1/m$ times an average of the non-null contributions, and the denominator $m$ of the BH procedure exceeds $m_0$ by $m_1$.
Tukey's bisquare makes the first vanish under separation, but it does not estimate $\pi_{0m}$ and so leaves the second.
In DPFA, the weights whose derivative gives the score also satisfy $c_{\gamma,0,m}^{\mathrm{or}}-\pi_{0m}\to0$, so both distortions vanish under separation.

The unit expected null weight in~\eqref{eq:population-null-target} uses the matching null density $f_0$.
For normal null residuals, a Student working density instead gives an expected null weight greater than one, as shown in Appendix~\ref{app:student-population-targets}.

\subsection{Joint consistency and FDP control}
\label{sec:consistency-fdr}

We now study DPFA-n in a factor model with Gaussian errors and known loadings and residual scales.
Within this subsection, we omit the normal-density subscript $\phi$: for example, $w_\gamma=w_{\gamma,\phi}$, $M_\gamma=M_{\gamma,\phi}$, and $Q_{\gamma,m}=Q_{\gamma,\phi,m}$.
The individual-level definition $W^\star=\sqrt n\,\overline f$ in~\eqref{eq:fixed-alternative} involves the sample size $n$, which may increase with $m$ along an asymptotic design $n=n_m$.
Throughout this subsection and the proofs of its results, $Y,X,\delta,\varepsilon,C$, and $W^\star$ refer to the model at the current $m$; their dependence on $m$ is suppressed in the notation.

Writing $\delta_j=\delta_{jn}$ and $\delta=(\delta_1,\ldots,\delta_m)^\mathsf T$, we consider model~\eqref{eq:standard-sequence} with jointly Gaussian errors:
\begin{equation}
 Y_j=x_j^\mathsf T W^\star+\delta_j+\varepsilon_j,\qquad
 \varepsilon\sim N_m(0,C),\quad C_{jj}=1.
 \label{eq:theory-gaussian-sequence}
\end{equation}
Here $X$, $\delta$, and $C$ are deterministic.
The factor realization $W^\star$ may be deterministic or random; in the latter case, it is independent of $\varepsilon$.
The quantities $K$, $\gamma>0$, and $q\in(0,1)$ are fixed.
Probabilities and expectations in this subsection and the proofs of its results are taken under~\eqref{eq:theory-gaussian-sequence}, including the randomness of $W^\star$ when present, and $O_p$ and $o_p$ refer to $m\to\infty$.

With $\beta_\gamma=\gamma/\{2(1+\gamma)\}$, Proposition~\ref{prop:population-targets} and Corollary~\ref{cor:normal-shift-contributions} in Appendix~\ref{app:normal-shift-proof} give the oracle population target
\begin{equation}
 c_{\gamma,m}^{\mathrm{or}}:=c_{\gamma,\phi,m}^{\mathrm{or}}
 =\E Q_{\gamma,m}(W^\star)
 =\pi_{0m}+\frac1m\sum_{j\in\Halt}e^{-\beta_\gamma\delta_j^2}.
 \label{eq:oracle-null-target}
\end{equation}

\begin{assumption}[Loadings, signal separation, and weak dependence]
\label{assump:strong-dense}
As $m\to\infty$, the following conditions hold.
\begin{enumerate}[label=(\roman*)]
 \item $\pi_{0m}=m_0/m\to\pi_0\in(0,1)$.
 \item For some constant $L<\infty$, $\max_j\|x_j\|_2\le L$.
 \item $\Delta_m:=\min_{j\in\Halt}|\delta_j|\to\infty$.
 \item For some constant $g_0>0$ and all sufficiently large $m$,
 \[
  \Gamma_{0m}:=\frac1m\sum_{j\in\Hnull}x_jx_j^\mathsf T,
  \qquad \lambda_{\min}(\Gamma_{0m})\ge g_0,
 \]
 where $\lambda_{\min}$ denotes the smallest eigenvalue.
 \item The residual correlation matrix satisfies
 \begin{equation}
  \alpha_m:=\frac1{m^2}\sum_{j,k=1}^m|C_{jk}|\longrightarrow0.
  \label{eq:weak-residual-dependence}
 \end{equation}
\end{enumerate}
\end{assumption}

In the mean-testing model~\eqref{eq:fixed-alternative} with $n=n_m\to\infty$, $\Delta_m=\sqrt{n_m}\min_{j\in\Halt}|\theta_j|/s_j$, so condition~(iii) holds when the standardized non-null effects $|\theta_j|/s_j$ are bounded below by a positive constant.
The asymptotic results are formulated in $m$, with increasing $n_m$ providing one interpretation of signal separation.
Condition~(iv) ensures that the loadings of the null hypotheses identify every factor direction.
Condition~(v) follows the definition of weak dependence for Gaussian variables in \citet{fanHanGu2012}, applied to the standardized errors.
It permits residual correlation while ensuring concentration of averages.

Condition~(iii) and~\eqref{eq:oracle-null-target} give
\begin{equation}
 0\le c_{\gamma,m}^{\mathrm{or}}-\pi_{0m}
 \le(1-\pi_{0m})e^{-\beta_\gamma\Delta_m^2}\longrightarrow0.
 \label{eq:overlap-vanishing}
\end{equation}

For the estimating equation, use the rescaled score
$\widetilde\psi_\gamma(r)=\widetilde\psi_{\gamma,\phi}(r):=\psi_{\gamma,\phi}(r)/(\gamma M_\gamma)=r\exp(-\gamma r^2/2)$, so that $\widetilde\psi_\gamma'(0)=1$.
Define the normalized estimating function
\begin{equation}
 \Psi_{\gamma,m}(W)
 :=\frac1m\sum_{j=1}^m x_j\widetilde\psi_\gamma(Y_j-x_j^\mathsf T W)
 =\frac{\nabla_W Q_{\gamma,m}(W)}{\gamma M_\gamma}.
 \label{eq:normalized-factor-score}
\end{equation}

\begin{assumption}[Localization and estimating equation]
\label{assump:compact-solution}
There is a fixed compact set $\mathcal U\subset\R^K$ with zero in its interior.
The factor estimator $\wh W_\gamma:=\wh W_{\gamma,\phi}$, computed from the same data $(Y,X)$, is an $\R^K$-valued measurable function of the data and satisfies
\begin{equation}
 \Psi_{\gamma,m}(\wh W_\gamma)=0,\qquad
 \Pp(\wh W_\gamma-W^\star\in\mathcal U)\longrightarrow1.
 \label{eq:compact-solution-conditions}
\end{equation}
\end{assumption}

The localization condition requires the selected stationary solution to lie in the bounded neighborhood $W^\star+\mathcal U$ with probability tending to one.

\begin{proposition}[Joint consistency and plug-in approximation]
\label{prop:joint-consistency}
Under \eqref{eq:theory-gaussian-sequence} and Assumptions~\ref{assump:strong-dense} and~\ref{assump:compact-solution}, let $\wh P_j$ be the $p$-values in~\eqref{eq:reference-pvalue} with $f_0=\phi$ and factor estimate $\wh W_\gamma$, and define
\[
 \wh c_{\mathrm{raw}}:=\wh c_{\gamma,\phi,\mathrm{raw}}=Q_{\gamma,m}(\wh W_\gamma),\qquad
 P_j^{\mathrm{or}}=2\Phi(-|\delta_j+\varepsilon_j|).
\]
Then
\begin{align}
 \|\wh W_\gamma-W^\star\|_2&=o_p(1),\qquad |\wh c_{\mathrm{raw}}-\pi_{0m}|=o_p(1),
 \label{eq:joint-estimator-consistency}\\
 \max_j|\wh P_j-P_j^{\mathrm{or}}|&=o_p(1).
 \label{eq:uniform-pvalue-approximation}
\end{align}
\end{proposition}

Writing $W=W^\star+u$, condition~(iii) makes the non-null part of the mean score vanish uniformly over $u\in\mathcal U$, condition~(iv) makes $u=0$ the only zero of the remaining null part, and condition~(v) gives uniform approximation of the empirical score.
The profile identity $\wh c_{\mathrm{raw}}=Q_{\gamma,m}(\wh W_\gamma)$ then transfers consistency to the null proportion estimator.

\begin{theorem}[Asymptotic FDP and FDR limits]
\label{thm:joint-fdr-known-x}
Suppose that \eqref{eq:theory-gaussian-sequence} and Assumptions~\ref{assump:strong-dense} and~\ref{assump:compact-solution} hold, with known loadings and residual scales.
Apply the step-up procedure~\eqref{eq:general-stepup} to the $p$-values $\wh P_j$ in Proposition~\ref{prop:joint-consistency} with denominator $D_m=\wh m_0^+=m\wh c_{\mathrm{raw}}+M_\gamma$.
Let $\mathcal R_m$ denote the rejection set, and define $\FDP_m$, $\FDR_m$, and $\Power_m$ as in~\eqref{eq:fdp-fdr-definition}, with $\mathcal R=\mathcal R_m$.
Then
\begin{align}
 D_m/m&\to_p\pi_0,\notag\\
 \FDP_m&\to_p\min(q,\pi_0),
 &\FDR_m&\to\min(q,\pi_0),
 \label{eq:known-asymptotic-fdr}\\
 \frac{|\mathcal R_m\cap\Halt|}{m_1}&\to_p1,
 &\Power_m&\to1.
 \label{eq:known-power}
\end{align}
\end{theorem}

Since $\min(q,\pi_0)\le q$, for every fixed $\epsilon>0$ we have $\Pp(\FDP_m>q+\epsilon)\to0$, and the procedure asymptotically controls the FDR.
When $q>\pi_0$, it rejects all hypotheses with probability tending to one.
With the same $p$-values and the fixed denominator $D_m=m$, the proof in Appendix~\ref{app:same-data-fdr-proof} gives $\FDP_m\to_p\pi_0q$ and $\FDR_m\to\pi_0q$.
When $q<\pi_0$, the density power denominator thus raises the limiting FDR from $\pi_0q$ to $q$.

The key step in the proof is that a positive fraction of strongly separated non-null signals keeps the step-up threshold above a fixed positive level with probability tending to one.
A uniform bound on the null empirical distribution function then identifies the FDP limit, although the threshold and the $p$-values are computed from the same data.

\section{Numerical studies}
\label{sec:numerical-studies}

We conduct four experiments.
E1 examines how non-null signals affect factor estimators with unbounded (LS), bounded (LAD and Huber), and redescending (DPFA-n and Tukey) scores, particularly when the signals are aligned with the loadings.
E2 compares the density power denominator with the Storey-type denominator as signal separation increases.
E3 examines weak signals that violate the strong separation condition of Section~\ref{sec:consistency-fdr}.
E1--E3 use the independent-error case of the Gaussian model in Section~\ref{sec:consistency-fdr}, with known loadings and residual scales.
E4 compares complete procedures using estimated loadings and residual scales from individual-level data and examines how residual calibration affects different factor estimators.
Unless stated otherwise, we use $\gamma=1$, $q=.10$, and 1000 replicates per condition, and all methods are applied to the same simulated datasets.
All factor-adjusted methods are given the true number of factors, $K=3$, so that differences between methods do not reflect errors in selecting $K$.
Appendix~\ref{app:simulation-protocol} gives the experimental settings, computational procedures, and evaluation measures, and Appendix~\ref{app:additional-results} provides detailed results, including results at $q=.05$.

\subsection{Simulation design}
\label{sec:simulation}

Write $\pi_1$ for the non-null proportion and $\pi_s,\pi_w$ for strong- and weak-signal proportions among all hypotheses.
E1--E3 use $Y=XW^\star+\delta+\varepsilon$, with $W^\star=(1,0,0)^\mathsf T$, independent standard normal errors, and loading rows drawn uniformly from the unit sphere.
Non-null hypotheses are selected at random, independently of the loadings, and have $|\delta_j|=d$ in E1, $d_m$ in E2, and $d_s$ or $d_w$ for strong or weak signals in E3.
Loadings and signal allocations are held fixed across replicates.
In the random allocation, signal signs are independent and equiprobable; in the aligned allocation, they follow $\operatorname{sign}(x_{j1})$.

\begin{description}[style=nextline]
 \item[E1: Factor estimation under non-null contamination.]
 With $m=2000$, we vary $\pi_1=.1,.3$, $d=2,4,6$, and random/aligned allocation.
 \item[E2: Denominator estimation with increasing separation.]
 We use $m=500,2000,8000$ with $d_m=\sqrt{1.6\log m}\approx3.2,3.5,3.8$, $\pi_1=.1,.3$, and both allocations.
 The magnitude $d_m$ increases slowly with $m$, so that condition~(iii) of Assumption~\ref{assump:strong-dense} holds asymptotically while the signals remain moderate.
 \item[E3: Strong--weak mixtures.]
 With $m=2000$, aligned strong signals have proportion $\pi_s=.1$ and magnitude $d_s=6$.
 Weak signals have proportions $\pi_w=.1,.3$, magnitudes $d_w=1,2$, and random/aligned allocation.
 Weak signals of these magnitudes do not satisfy strong separation and overlap with the null distribution.
 We compare factor estimators with denominator $m$ and examine DPFA-n at $\gamma=.5,1,2$ with fixed and estimated denominators.
 The $\gamma$ comparison also includes a strong-signal control with the same strong signals and $\pi_w=0$.
 \item[E4: Estimated loadings and residual scales.]
 Gaussian individual-level factor models use $m=1000$, $\pi_1=.1$, and $n=100,200,500$.
 The loadings combine overlapping groups with common or mixed signs and a third factor acting on all variables (Appendix~\ref{app:e4-design}).
 Random and aligned signal allocations give six conditions across the three sample sizes.
 Since $|\theta_j|/s_j=.16$ is fixed, the standardized signal magnitude $.16\sqrt n$ is about 1.6, 2.3, and 3.6 at $n=100,200,500$; increasing $n$ thus improves both signal separation and the estimation of loadings and residual scales.
\end{description}

\subsection{Methods and evaluation measures}
\label{sec:competing-methods}

E1 and E3 compare five factor estimators with denominator $m$: LS, LAD regression, Huber regression, Tukey's bisquare regression, and DPFA-n.
Huber and Tukey regression use residual scale 1, and all these estimators use normal residual $p$-values.
The main E1 and E3 comparisons use Tukey constant $2.522$, chosen so that its asymptotic efficiency relative to LS under normality equals that of DPFA-n with $\gamma=1$, about $.65$.
The E3 sensitivity plots in Appendix~\ref{app:e3-gamma} also include constant $4.685$, commonly used in robust estimation to achieve approximately 95\% efficiency under normality.
To compare denominators, we use the same DPFA-n estimates and $p$-values with $m$, Storey+ (St+) at $\lambda=.5$, or the corrected density power denominator~\eqref{eq:safe-null-count}, labeled DPFA-n / $m$, DPFA-n / St+, and DPFA-n+, respectively.
The analogous labels apply to DPFA-t.

The E4 calibration comparison applies LS, LAD, Huber regression, density power estimation, and Tukey's bisquare regression to the same $(\wh Y,\wh X)$ of Section~\ref{sec:dpfa-n-t}.
Both Tukey constants, $4.685$ and $2.522$, are included.
For LS, LAD, Huber, and both Tukey settings, we compare normal residual $p$-values with calibrated $p$-values.
The calibration follows DPFA-t: the original factor estimate determines the scale adjustment, the estimator is refitted at that fixed scale, and Student $t$ tail probabilities with $n-K-1$ degrees of freedom are applied to the scaled residuals.
For density power estimation, the corresponding pair is DPFA-n / $m$ and DPFA-t / $m$; DPFA-t also uses the Student $t$ density for estimation.
All six pairs use denominator $m$, separating this comparison from null proportion estimation.
Appendix~\ref{app:e4-common-calibration-protocol} gives the construction.

The E4 competitors represent unadjusted testing (one-sample $t$-tests with BH and BY), sequential estimation of the factor realization and the null proportion (FAMT~\citep{friguetEtAl2009,causeurEtAl2011FAMT} and AdaFAT~\citep{duWu2020}), and robust factor adjustment (an independent implementation of FARM-H~\citep{fanEtAl2019} with denominators $m$ and St+).
Supplementary comparisons on 100 datasets per condition at $n=200$ use the public implementations of MOUTHWASH~\citep{gerardStephens2020} and FarmTest 2.2.0~\citep{boseEtAl2021}.
The official FarmTest package differs from the procedure of \citet{fanEtAl2019} in its covariance estimation and tuning rules.

The main measures are FDR, power, and common-component root mean squared error (CC RMSE).
FDR is estimated by the average FDP across replicates, and power by the average proportion of non-null hypotheses rejected.
Weak-signal power uses the weak-signal group as its denominator.
CC RMSE averages the within-replicate root mean squared error of the estimated common component, standardized by the true residual scales.
We report Monte Carlo standard errors (MCSEs) and examine null proportion estimates, null $p$-value calibration, and the distribution of FDP in Appendix~\ref{app:additional-results}.

\subsection{Results with known loadings and residual scales}
\label{sec:simulation-results}

\begin{figure}[tbp]
 \centering
 \includegraphics[width=\linewidth]{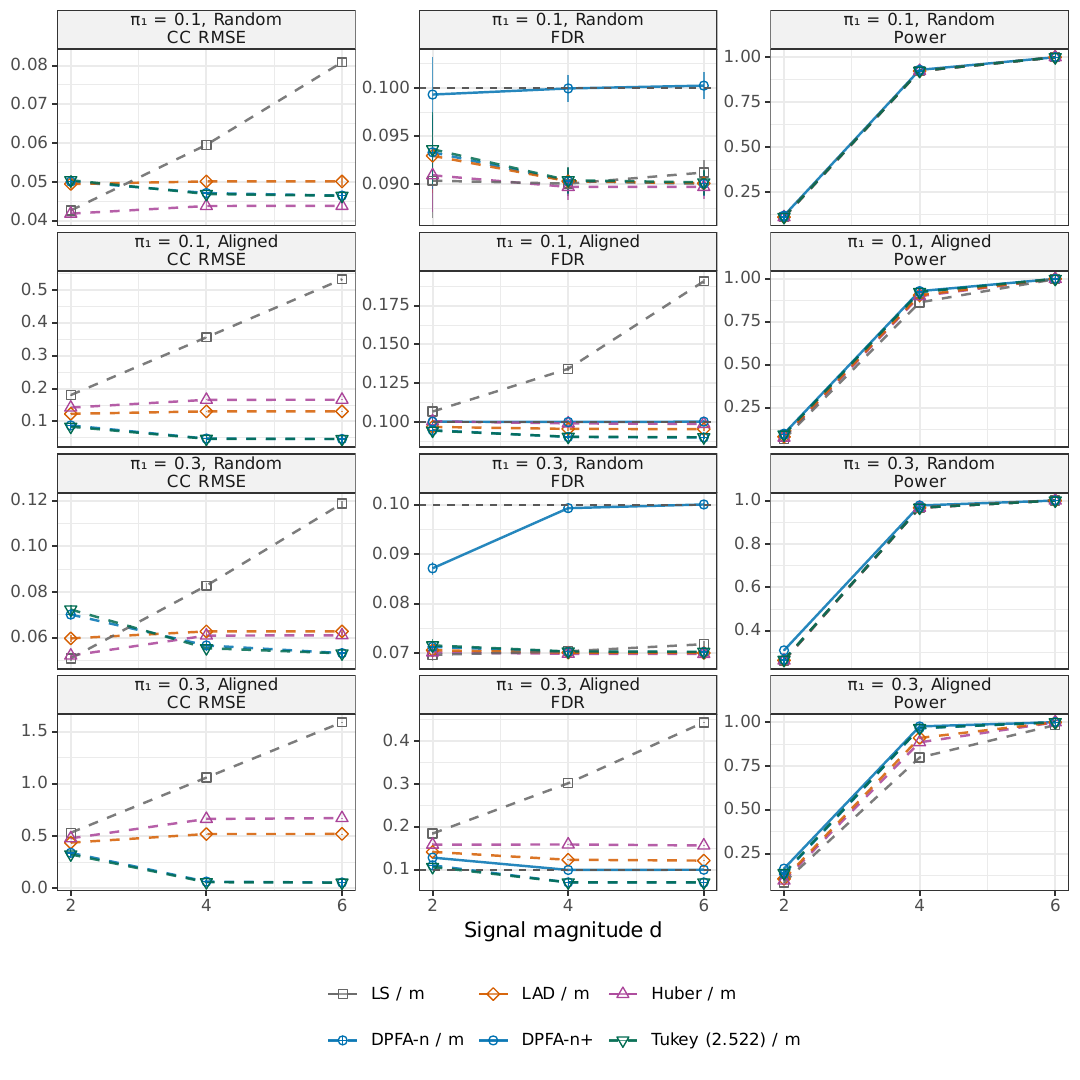}
 \caption{Factor estimation and testing in E1 at $q=.10$. Rows distinguish $\pi_1=.1,.3$ and random/aligned signals; columns show CC RMSE, FDR, and power against $d=2,4,6$. All methods use denominator $m$ except DPFA-n+. The two DPFA-n procedures share CC RMSE, plotted with the DPFA-n / $m$ style. Points and bars show means and $\pm1.96$ MCSE; dashed lines mark $q$.}
 \label{fig:first-e1}
\end{figure}

In E1, differences between factor estimators appeared mainly under aligned allocation (Figure~\ref{fig:first-e1}).
Under random allocation, all factor estimators with denominator $m$ had small CC RMSE and similar FDR and power.
Under aligned allocation, as $d$ increased, the CC RMSE of LS increased, that of LAD and Huber regression leveled off, at about $.5$--$.7$ when $\pi_1=.3$, and those of DPFA-n and Tukey regression decreased to levels close to those under random allocation, in line with their redescending scores.
For $d\ge4$ under aligned allocation, both redescending estimators with denominator $m$ had FDR close to $\pi_{0m}q$, whereas LS, LAD, and Huber regression exceeded $q$ at $\pi_1=.3$.
At $\pi_1=.3$ and $d=4$, for example, LS had FDR $.3022$, and DPFA-n and Tukey regression both had FDR $.0704$, with similar powers of $.9652$ and $.9662$.
Both the bias of the bounded-score estimators and the conservativeness of denominator $m$ grew with the non-null proportion.
Under aligned allocation at $d=4$, increasing $\pi_1$ from $.1$ to $.3$ raised the CC RMSE of LAD and Huber regression from $.1307$ and $.1658$ to $.5194$ and $.6642$, and their FDR from $.0956$ and $.0991$ to $.1233$ and $.1590$.
Over the same change, the FDR of DPFA-n / $m$ fell from $.0904$ to $.0704$, following $\pi_{0m}q$.
Replacing $m$ with the density power denominator $\wh m_0^+$ raised the FDR of DPFA-n to about $q$ and increased power; at $\pi_1=.3$ and $d=4$, DPFA-n+ had FDR $.0995$ and power $.9759$.
At $d=2$, however, DPFA-n / $m$ and DPFA-n+ had FDRs of $.1102$ and $.1283$, both above $q$.
Since the excess occurred even with denominator $m$, it indicates that the separation was insufficient for factor estimation, not only for the denominator.

At $m=2000$ in E2, both estimated denominators increased power relative to $m$ and gave similar FDR and power (Table~\ref{tab:first-e2-main}).
The density power denominator had lower standard deviation (SD) but greater positive bias than St+, and a smaller RMSE in all four conditions.
Across $m=500,2000,8000$, the estimated denominators became more accurate and power increased (Table~\ref{tab:first-e2-denominator}).
For both adaptive procedures, FDR was close to $.10$ at larger $m$, consistent with Theorem~\ref{thm:joint-fdr-known-x} for DPFA-n+; small exceedances remained in some conditions at $m=500$.

\begin{table}[!htbp]
\centering
\small
\setlength{\tabcolsep}{3pt}
\caption{Denominator estimation and testing in E2 at $m=2000$, $\pi_1=.1,.3$, and $q=.10$. Bias, SD, and RMSE summarize $D/m-\pi_{0m}$; parentheses give MCSEs for FDR and power. For the fixed denominator $m$, SD and RMSE are omitted. All procedures share DPFA-n estimates and $p$-values. All values of $m$ are in Table~\ref{tab:first-e2-denominator}.}
\label{tab:first-e2-main}
\begin{tabular}{llrrrrr}
\toprule
\multicolumn{1}{l}{Allocation} & \multicolumn{1}{c}{Procedure} &
\multicolumn{1}{c}{Bias} & \multicolumn{1}{c}{SD} &
\multicolumn{1}{c}{RMSE} & \multicolumn{1}{c}{FDR} &
\multicolumn{1}{c}{Power} \\
\midrule
\multicolumn{7}{@{}l}{\textit{$\pi_1=\mathit{.1}$}} \\
\hspace{.6em}Random & DPFA-n / $m$ & .1000 & - & - & .0913 (.0007) & .8076 (.0010) \\
 & DPFA-n / St+ & .0038 & .0214 & .0218 & .1009 (.0007) & .8191 (.0009) \\
 & DPFA-n+ & .0063 & .0083 & .0104 & .1006 (.0007) & .8189 (.0010) \\
\hspace{.6em}Aligned & DPFA-n / $m$ & .1000 & - & - & .0913 (.0007) & .8033 (.0011) \\
 & DPFA-n / St+ & .0036 & .0216 & .0219 & .1010 (.0007) & .8151 (.0010) \\
 & DPFA-n+ & .0064 & .0083 & .0105 & .1008 (.0007) & .8147 (.0010) \\
\midrule
\multicolumn{7}{@{}l}{\textit{$\pi_1=\mathit{.3}$}} \\
\hspace{.6em}Random & DPFA-n / $m$ & .3000 & - & - & .0704 (.0003) & .9032 (.0004) \\
 & DPFA-n / St+ & .0050 & .0194 & .0200 & .0999 (.0004) & .9293 (.0004) \\
 & DPFA-n+ & .0159 & .0075 & .0176 & .0984 (.0004) & .9283 (.0004) \\
\hspace{.6em}Aligned & DPFA-n / $m$ & .3000 & - & - & .0716 (.0003) & .8907 (.0005) \\
 & DPFA-n / St+ & .0036 & .0193 & .0196 & .1012 (.0004) & .9190 (.0004) \\
 & DPFA-n+ & .0167 & .0075 & .0184 & .0993 (.0004) & .9175 (.0004) \\
\bottomrule
\end{tabular}
\end{table}

\begin{figure}[tbp]
 \centering
 \includegraphics[width=\linewidth]{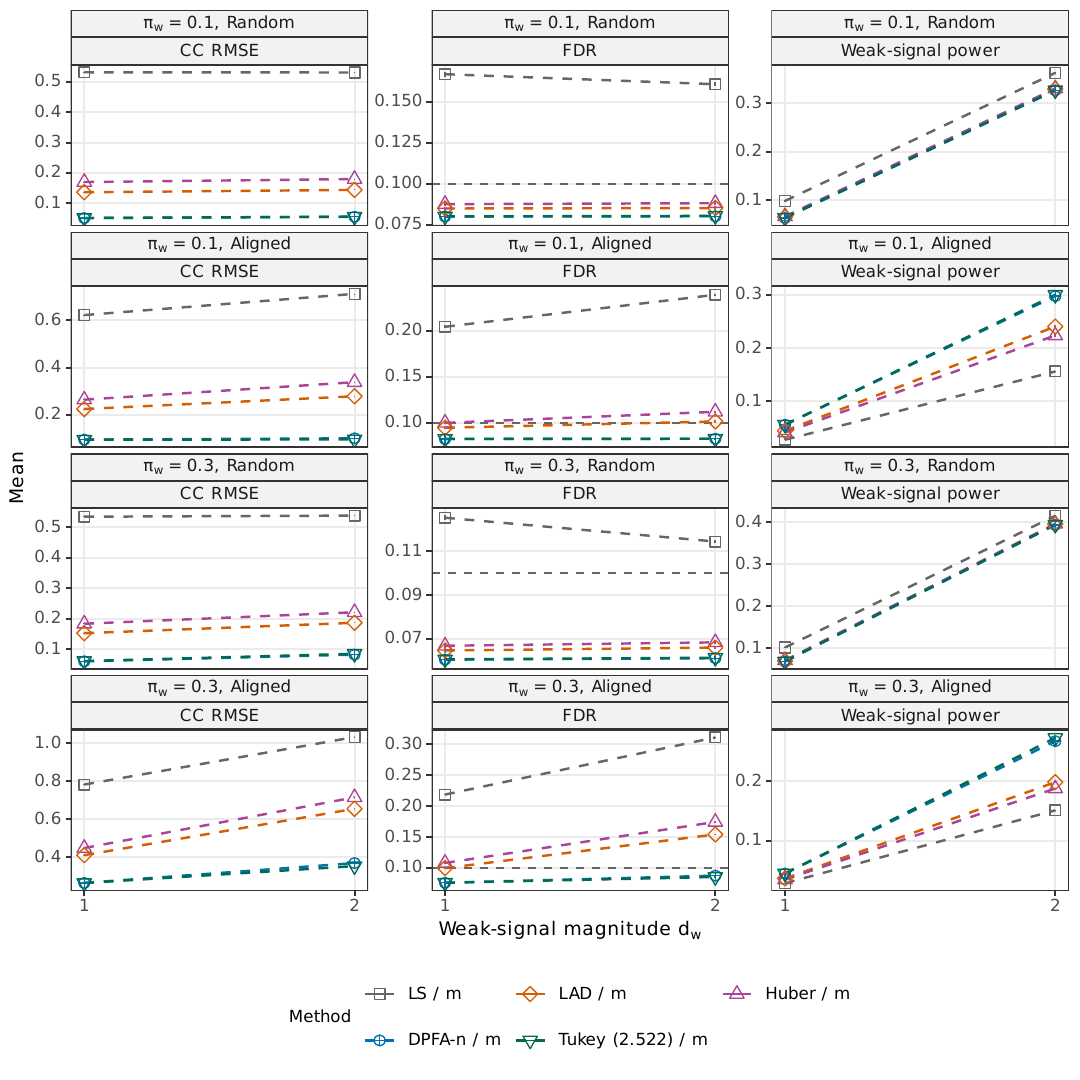}
 \caption{Factor estimators with denominator $m$ in E3 at $q=.10$. Rows distinguish $\pi_w=.1,.3$ and random/aligned weak signals; columns show CC RMSE, FDR, and weak-signal power against $d_w=1,2$. Points and bars show means and $\pm1.96$ MCSE; dashed lines mark $q$.}
 \label{fig:first-e3}
\end{figure}

E3 shows the effects of weak signals that violate strong separation.
Aligned weak signals affected all factor estimators, but DPFA-n and Tukey regression had smaller CC RMSE than LS, LAD, and Huber regression (Figure~\ref{fig:first-e3}).
At $\pi_w=.3$ and $d_w=2$, their CC RMSEs under aligned allocation were $.3686$ and $.3527$, compared with $.0815$ and $.0843$ under random allocation.
In this aligned condition with denominator $m$, DPFA-n and Tukey regression had FDRs of $.0876$ and $.0854$, above $\pi_{0m}q=.06$ but below $q$, whereas LS, LAD, and Huber regression had FDRs of $.1541$--$.3107$.

Figure~\ref{fig:first-e3-gamma} and Table~\ref{tab:first-e3-diagnostics} give supplementary results for $\gamma=.5,1,2$.
In the same condition at $\gamma=1$, replacing $m$ with $\wh m_0^+$ raised the FDR of DPFA-n from $.0876$ to $.1145$ even though the null proportion was overestimated ($.7275$ on average against $.6$); the excess reflects too many small null $p$-values.
Increasing $\gamma$ reduced CC RMSE and FDR inflation in this condition, although DPFA-n+ still had FDR $.1078$ at $\gamma=2$ (MCSE $.0006$).
CC RMSE increased with $\gamma$ under the corresponding random allocation and in the strong-signal control, illustrating a robustness--efficiency trade-off.

\subsection{Results with estimated loadings and residual scales}

\begin{figure}[p]
 \centering
 \includegraphics[width=.97\linewidth]{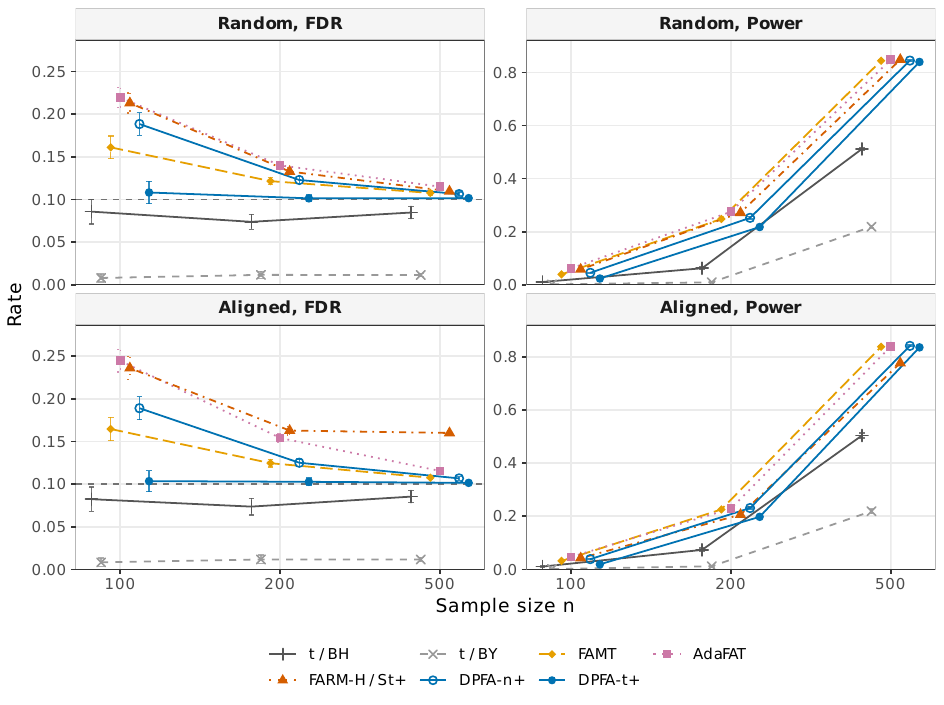}
 \caption{Complete procedures under the E4 design (Section~\ref{sec:simulation}) at $q=.10$. Rows distinguish random and aligned signals; columns show FDR and power against $n=100,200,500$, displayed at equal spacing with methods offset horizontally. Colors, symbols, and line types identify the seven procedures. Points and intervals show means and $\pm1.96$ MCSE; dashed lines mark $q$.}
 \label{fig:first-e4}
\end{figure}

Figure~\ref{fig:first-e4} compares complete procedures across sample sizes and signal allocations.
Ranges reported below are over the two signal allocations unless stated otherwise.
At $n=100$, DPFA-t+ had FDR $.1035$--$.1081$, versus $.1610$--$.2446$ across the other factor-adjusted procedures.
Its intervals of $\pm1.96$ MCSE included $.10$ in all six conditions.
Power increased with $n$; at $n=500$, DPFA-t+ power was $.8368$--$.8395$, versus $.5047$--$.5117$ for unadjusted BH and $.2185$--$.2193$ for BY.
BH had FDR below $.10$ throughout, but at $n=500$ under random allocation, the 95th percentile of its FDP was $.3059$, versus $.1596$ for DPFA-t+ (Table~\ref{tab:e4-fdp}).

Alignment affected some competitors even at $n=500$: FARM-H / St+ FDR increased from $.1095$ under random allocation to $.1600$ under aligned allocation, while power fell from $.8480$ to $.7775$.
DPFA-t+ had FDR $.1015$ under both allocations.
The excess FDR of FAMT and AdaFAT decreased as $n$ increased; at $n=500$, FAMT had FDR $.1075$--$.1076$ and power close to DPFA-t+.

The diagnostics in Table~\ref{tab:e4-diagnostics} showed similar CC RMSE for DPFA-n and DPFA-t, which share the PCA estimates, but better null $p$-value calibration for DPFA-t.
Figure~\ref{fig:e4-ablation} decomposes the change from DPFA-n+ to DPFA-t+; most of the FDR reduction came from using Student $t$ tail probabilities and adjusting the residual scale in the $p$-value calculation.

\begin{figure}[p]
 \centering
 \includegraphics[width=\linewidth]{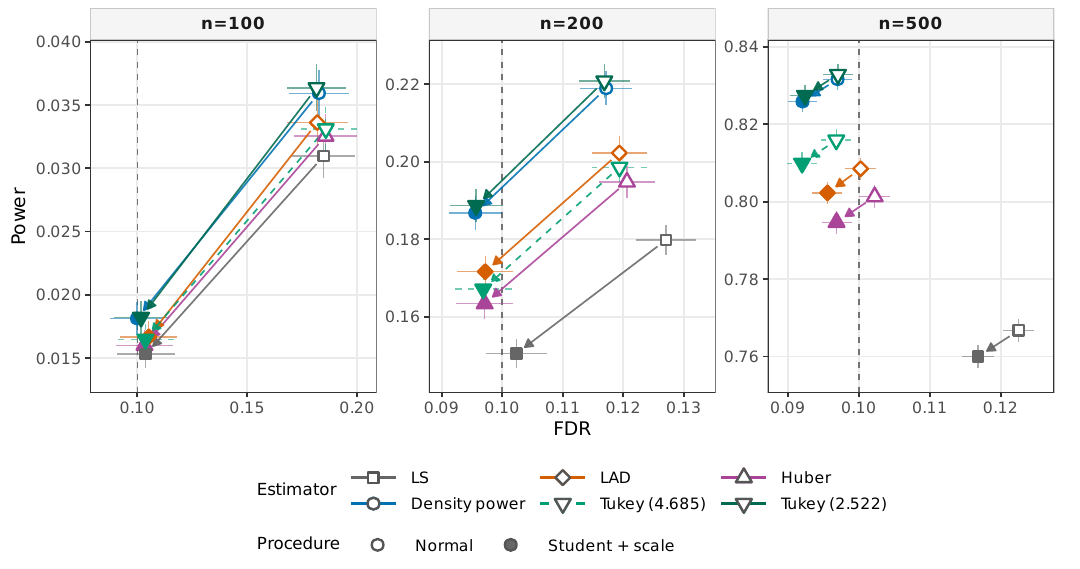}
 \caption{Calibration across factor estimators under aligned signals in E4 at $q=.10$, with denominator $m$. Panels give $n=100,200,500$. Open points use normal residual $p$-values, and filled points (Student + scale) use the calibrated $p$-values of Appendix~\ref{app:e4-common-calibration-protocol}. Arrows point from normal to calibrated results. The density power endpoints are DPFA-n / $m$ and DPFA-t / $m$. Points show mean FDR and power; horizontal and vertical bars show $\pm1.96$ MCSE. Dashed vertical lines mark $q$; axis ranges vary across panels.}
 \label{fig:e4-common-calibration}
\end{figure}

Figure~\ref{fig:e4-common-calibration} compares six factor-estimator settings before and after calibration, using common PCA estimates and denominator $m$ under aligned signals.
At $n=100$, FDR across the six settings fell from $.1815$--$.1858$ to $.0999$--$.1052$, while power decreased.
Differences between factor estimators persisted at $n=500$: calibrated LS still exceeded $q$, with FDR $.1168$, and had the lowest power, $.7600$.
DPFA-t / $m$ and efficiency-matched Tukey regression (constant $2.522$) achieved the highest power among the calibrated settings, with FDRs of $.0921$ and $.0924$ and powers of $.8258$ and $.8274$, respectively.
Under random allocation, performance was similar across the calibrated settings (Figure~\ref{fig:e4-common-calibration-random}).

In the supplementary package comparison (Table~\ref{tab:e4-official}), official FarmTest had power comparable to DPFA-t+ and slightly higher FDR, but required substantially more computing time.
MOUTHWASH was conservative and had lower power.

\section{Discussion}
\label{sec:discussion}

When non-null hypotheses form a non-negligible proportion, factor-adjusted testing faces two problems: aligned signals bias factor estimators with bounded scores, and the fixed denominator $m$ makes testing conservative.
DPFA addresses both through one density power weight.
Its derivative gives a redescending score, which attenuates contributions from strongly separated non-null signals, including those aligned with the loadings.
Its average over the fitted residuals is the profiled null proportion estimate; after an additive correction, this estimate gives the adaptive testing denominator.
In E1, both problems grew with the non-null proportion, and DPFA-n+ avoided both when signals were well separated.
Tukey regression, also redescending, was competitive as a factor estimator when asymptotic efficiencies under normality, testing denominators, and calibration were matched, but by itself it addresses only the first problem because it provides no null proportion estimate.

For DPFA-n with known loadings and residual scales, Section~\ref{sec:consistency-fdr} establishes joint consistency and shows that the FDP converges in probability and the FDR converges to $\min(q,\pi_0)$, while power converges to one.
These results hold even though factor estimation, null proportion estimation, and testing use the same data.
They require weakly dependent Gaussian errors, positive limiting null and non-null proportions, and strong separation of all non-null signals, together with conditions on the loadings and the selected solution of the estimating equation.

Weak signals illustrate why null proportion estimation and null $p$-value calibration must be assessed together.
Overlap with the null raises the oracle population target above $\pi_{0m}$, but bias in the estimated factor realization can produce too many small null $p$-values.
An overestimated null proportion therefore need not make testing conservative.
Sensitivity to $\gamma$ reflects a robustness--efficiency trade-off.
We used $\gamma=1$ except in the E3 sensitivity analysis.
Because Definition~\ref{def:proposed-procedure} fixes $\gamma$ before observing the data, the theory does not cover a data-adaptive choice of $\gamma$.

In E4, most of the FDR reduction from DPFA-n+ to DPFA-t+ came from using Student $t$ tail probabilities and adjusting the residual scale in the $p$-values.
Calibration also reduced FDR inflation for the other factor estimators considered, indicating relevance beyond density power estimation.
It did not, however, remove the effect of aligned signals on LS, so robust factor estimation and residual calibration address different sources of error.
The importance of residual calibration is consistent with the role of covariance and marginal variance estimation in the FDP approximation of \citet{fanHan2017}.
DPFA-t is motivated by an exact calculation that assumes observed factors and Gaussian individual-level residuals.
With PCA-based loadings and residual scales and an estimated factor realization, its calibration is evaluated only empirically.

The simulations use Gaussian models with independent residuals and the true number of factors.
Two extensions are particularly important.
For estimated loadings and residual scales, incorporating a sparse residual covariance estimate from POET~\citep{fanLiaoMincheva2013} could extend the calibration to account for dependence remaining after factor removal.
For heavy-tailed observations, robust individual-level estimation, as in \citet{fanEtAl2019} and the $\gamma$-divergence procedure of \citet{hung2019}, could complement DPFA's robustness to non-null signals.
The $p$-values and density power weights would then need a working null distribution appropriate to these estimators.

\section*{Declaration of the use of generative AI and AI-assisted technologies}
During the preparation of this work the author used Claude Code (Anthropic) and Codex (OpenAI) in order to assist with drafting and revising the text, checking mathematical derivations, and implementing and reviewing the simulation code.
After using these tools/services the author reviewed and edited the content as necessary and takes full responsibility for the content of the publication.

\par
\nolinenumbers
\clearpage
\begingroup
\widowpenalty=10000
\clubpenalty=10000
\bibliographystyle{plainnat}
\bibliography{references}
\endgroup

\appendix
\renewcommand{\thesection}{\Alph{section}}
\setcounter{figure}{0}
\setcounter{table}{0}
\renewcommand{\thefigure}{A\arabic{figure}}
\renewcommand{\thetable}{A\arabic{table}}
\renewcommand{\theHfigure}{appendix.\arabic{figure}}
\renewcommand{\theHtable}{appendix.\arabic{table}}
\section{Individual-level factor models and estimation of loadings and residual scales}
\label{app:model-derivations}

\subsection{Individual-level factor model with Gaussian residuals}

For individual $i=1,\ldots,n$, let
\begin{equation}
 \begin{gathered}
 V_i=\theta+Bf_i+u_i,\\
 \E(f_i)=0,\quad \Cov(f_i)=I_K,\quad
 u_i\sim N_m(0,A),\quad f_i\perp u_i.
 \end{gathered}
 \label{eq:individual-model}
\end{equation}
Here $V_i=(V_{i1},\ldots,V_{im})^\mathsf T\in\R^m$ is the observation vector, $\theta=(\theta_1,\ldots,\theta_m)^\mathsf T\in\R^m$ is the mean vector, and $B=(b_1,\ldots,b_m)^\mathsf T\in\R^{m\times K}$ has $j$th row $b_j^\mathsf T$.
The pairs $(f_i,u_i)$ are independent and identically distributed across individuals.
With $s_j=\sqrt{A_{jj}}>0$ and $S=\operatorname{diag}(s_1,\ldots,s_m)$, define
\[
 \begin{aligned}
 Z&=\sqrt n\,\overline V=\sqrt n\,\theta+BW^\star+\sqrt n\,\overline u,&
 W^\star&=\sqrt n\,\overline f,\\
 Y&=S^{-1}Z,\quad X=S^{-1}B,&
 \delta_n&=\sqrt n\,S^{-1}\theta,\quad \varepsilon=\sqrt n\,S^{-1}\overline u.
 \end{aligned}
\]
These quantities satisfy~\eqref{eq:standard-sequence}, with error correlation matrix $C=S^{-1}AS^{-1}$.
The error vector is $N_m(0,C)$ and independent of $W^\star$.
Section~\ref{sec:consistency-fdr} treats known loadings and residual scales when $C$ satisfies the weak-dependence condition~\eqref{eq:weak-residual-dependence}; its probabilities include the randomness of $W^\star$ when present.

\subsection{Estimation of loadings and residual scales}

From individual-level data, we estimate the loading matrix by principal component analysis (PCA) of the centered data matrix
\[
 \mathcal V_c=(V_{ij}-\overline V_j)_{i,j}\in\R^{n\times m},
 \qquad \overline V_j=\frac1n\sum_{i=1}^n V_{ij}.
\]
Let $U_K\in\R^{n\times K}$ contain the left singular vectors of $\mathcal V_c$ for its $K$ largest singular values, where $K\le\min(n-1,m)$ is specified.
The estimated factor scores and loadings are
\[
 \wh G=\sqrt n\,U_K,\qquad
 \wh B=\frac{\mathcal V_c^\mathsf T U_K}{\sqrt n},
\]
so that $\wh G^\mathsf T\wh G=nI_K$ and $\wh G\wh B^\mathsf T=U_KU_K^\mathsf T\mathcal V_c$ is the rank-$K$ approximation of $\mathcal V_c$.
Writing $\mathcal V_{c,\cdot j}\in\R^n$ for column $j$ of $\mathcal V_c$, define the residual sum of squares for variable $j$ by
\[
 \mathrm{RSS}_j=\bigl\|(I_n-U_KU_K^\mathsf T)\mathcal V_{c,\cdot j}\bigr\|_2^2.
\]
For $n>K+1$, we use
\begin{equation}
 \widetilde A_{jj}=\frac{\mathrm{RSS}_j}{n-K-1},\qquad
 \wh A_{jj}=\max\{\widetilde A_{jj},A_{\min}\},\quad A_{\min}>0.
 \label{eq:pca-residual-scale}
\end{equation}
The estimated scale matrix and the resulting standardized quantities are
\begin{equation}
 \wh S=\operatorname{diag}(\sqrt{\wh A_{11}},\ldots,\sqrt{\wh A_{mm}}),
 \qquad \wh Y=\wh S^{-1}Z,\quad \wh X=\wh S^{-1}\wh B.
 \label{eq:feasible-standardization}
\end{equation}
PCA uses centered data, so the common contribution to the sample mean must be estimated separately.
DPFA estimates the corresponding factor realization in the coordinates of $\wh B$ from $\wh Y$ and $\wh X$.
Appendix~\ref{app:e4-student-calibration} reports whether the variance floor is active, and Table~\ref{tab:e4-diagnostics} reports the resulting common-component error.

\subsection{Oracle Studentization with estimated loadings}
\label{app:oracle-studentization}

The following calculation motivates the scale adjustment in DPFA-t.
Let $F=(f_1,\ldots,f_n)^\mathsf T\in\R^{n\times K}$, $\mathbf 1\in\R^n$ be the vector of ones, $M_1=I_n-\mathbf1\mathbf1^\mathsf T/n$, and $F_c=M_1F$.
Assume $F_c$ has rank $K$ and $n>K+1$, and write $\Omega_F=F_c^\mathsf TF_c$.
Suppose that $F$ is observed, and estimate the loading vector of each variable $j$ by least squares regression of $V_{\cdot j}=(V_{1j},\ldots,V_{nj})^\mathsf T$ on an intercept and $F$.
With $u_{\cdot j}=(u_{1j},\ldots,u_{nj})^\mathsf T$, the resulting oracle loading estimate and the projection onto the residual space are
\[
 \wh b_j^{\mathrm{or}}=b_j+\Omega_F^{-1}F_c^\mathsf Tu_{\cdot j},\qquad
 M_F=M_1-F_c\Omega_F^{-1}F_c^\mathsf T.
\]
The oracle residual variance estimate is
$(\wh s_j^{\mathrm{or}})^2=u_{\cdot j}^\mathsf TM_Fu_{\cdot j}/\nu$, with $\nu=n-K-1$ and no variance floor.
Under $H_{0j}:\theta_j=0$, the factor-adjusted statistic computed with this loading estimate and the true factor realization satisfies
\begin{align}
 Z_j-(\wh b_j^{\mathrm{or}})^\mathsf TW^\star
 &=h_F^\mathsf Tu_{\cdot j},&
 h_F&=\frac{\mathbf1}{\sqrt n}-F_c\Omega_F^{-1}W^\star,\notag\\
 \|h_F\|_2^2&=1+(W^\star)^\mathsf T\Omega_F^{-1}W^\star=:a_F^2,&
 M_Fh_F&=0.
 \label{eq:oracle-loading-variance}
\end{align}
Conditional on $F$, the vector $u_{\cdot j}$ is $N_n(0,s_j^2I_n)$.
Because $M_F$ is an orthogonal projection of rank $\nu$ and $M_Fh_F=0$, the following two quantities are independent:
\[
 \frac{h_F^\mathsf Tu_{\cdot j}}{s_ja_F}\sim N(0,1),\qquad
 \frac{u_{\cdot j}^\mathsf TM_Fu_{\cdot j}}{s_j^2}\sim\chi_\nu^2.
\]
Consequently,
\begin{equation}
 \frac{Z_j-(\wh b_j^{\mathrm{or}})^\mathsf TW^\star}{\wh s_j^{\mathrm{or}}a_F}\,\bigg|\,F
 \sim t_\nu,\qquad \nu=n-K-1.
 \label{eq:oracle-loading-student}
\end{equation}
This is the usual Studentization of the intercept in regression on the uncentered factor matrix $F$, expressed on the $\sqrt n$ scale.
The additional variance term accounts for estimating the loadings in the subtracted common component.

To express the result in the normalization used by PCA, let $\Omega_F^{1/2}$ be the symmetric positive-definite square root and define
\[
 G_F=\sqrt n\,F_c\Omega_F^{-1/2},\qquad
 B_F=B\Omega_F^{1/2}/\sqrt n,\qquad
 W_F^\star=\sqrt n\,\Omega_F^{-1/2}W^\star.
\]
Then $G_F^\mathsf TG_F=nI_K$, $B_FW_F^\star=BW^\star$, and
\[
 a_F^2=1+\frac{\|W_F^\star\|_2^2}{n}.
\]
DPFA-t substitutes the pilot estimate in the PCA coordinates into this last expression.
Under Gaussian factors, $W^\star$ is independent of $F_c$ and $\E(a_F^2-1)=K/(n-K-2)$ when $n>K+2$, so the adjustment is of order $K/n$.

Conditional on $F$, $Z$ is independent of the centered data and hence of the PCA estimates $\wh B$ and $\wh S$.
However, the projection estimated by PCA does not give the exact oracle chi-square law for the residual sum of squares, and the fitted factor realization also enters the final residuals.
Equation~\eqref{eq:oracle-loading-student} thus motivates the Student $t$ approximation used in DPFA-t.

\section{Proofs}
\label{app:proofs}

\subsection{Proof of Proposition~\ref{prop:profile-equivalence}}

Differentiating~\eqref{eq:unnormalized-dpd} with respect to $c$ gives
\[
 \partial_cL_{\gamma,0}(c,W)
 =(1+\gamma)c^{\gamma-1}
 \left\{J_{\gamma,0}c-\frac1m\sum_{j=1}^m
 f_0\{R_j(W)\}^\gamma\right\}.
\]
Thus, the interior solution is given by~\eqref{eq:profile-c}.
The derivative is negative for $c<\wh c_{\gamma,0}(W)$ and positive for $c>\wh c_{\gamma,0}(W)$, so this is the unique global minimizer.
After substituting the interior solution, the objective is a negative constant multiple of $\wh c_{\gamma,0}(W)^{1+\gamma}$. It therefore suffices to maximize $\wh c_{\gamma,0}(W)$ over $W$.
Moreover, since $L_{\gamma,0}(c,W)\ge L_{\gamma,0}\{\wh c_{\gamma,0}(W),W\}$, a local minimizer of the profile objective, together with the corresponding fitted coefficient $c$, is a joint local minimizer of the original criterion.

For $f_0=\phi$, $J_{\gamma,\phi}=\int_{\mathbb R}\phi(r)^{1+\gamma}\,dr=(2\pi)^{-\gamma/2}(1+\gamma)^{-1/2}$, which gives~\eqref{eq:normal-kernel} and~\eqref{eq:normalized-objective}.

\subsection{Proof of Proposition~\ref{prop:mm-monotonicity}}
\label{app:mm-monotonicity-proof}

Write $h_\gamma(u)=f_0(\sqrt u)^\gamma$ for $u\ge0$, so that $w_{\gamma,0}(r)=h_\gamma(r^2)/J_{\gamma,0}$.
With $\eta=\gamma(\nu+1)/2$, the two choices of working null density give
\begin{equation}
 \begin{array}{c|cc}
 &\text{Normal}&\text{Student}\\[2pt]\hline
 h_\gamma(u)&(2\pi)^{-\gamma/2}e^{-\gamma u/2}
             &f_\nu(0)^\gamma(1+u/\nu)^{-\eta}\\[3pt]
 -h'_\gamma(u)&(\gamma/2)h_\gamma(u)
             &\{\eta/(\nu+u)\}h_\gamma(u)\\[3pt]
 h''_\gamma(u)&(\gamma/2)^2h_\gamma(u)
             &\{\eta(\eta+1)/(\nu+u)^2\}h_\gamma(u).
 \end{array}
\end{equation}
Both functions are strictly decreasing, convex, and continuously differentiable on $[0,\infty)$, with a finite right derivative at zero.

The weights in~\eqref{eq:irls-weight} satisfy
\begin{equation}
 \omega_{\gamma,0}(r)=-\frac{2h'_\gamma(r^2)}{J_{\gamma,0}}.
 \label{eq:app-irls-weight}
\end{equation}
For both choices, $h'_\gamma$ is finite, continuous, and strictly negative, so the weights are finite and positive, including their continuous extension at $r=0$.
Weighted least squares has a finite minimum-norm solution, even for a rank-deficient design, obtained by projecting the weighted response onto the column space of the weighted design.
Thus, the weighted least squares update always has at least one finite solution.

The tangent inequality $h_\gamma(u_1)-h_\gamma(u_0)\ge h'_\gamma(u_0)(u_1-u_0)$ for the convex function $h_\gamma$, with $u_0=R_j(W^{(t)})^2$ and $u_1=R_j(W)^2$, gives, after division by $J_{\gamma,0}$ and averaging over $j=1,\ldots,m$,
\[
 Q_{\gamma,0,m}(W)
 \ge Q_{\gamma,0,m}(W^{(t)})
 +\frac1{2m}\sum_{j=1}^m
  \omega_j^{(t)}\{R_j(W^{(t)})^2-R_j(W)^2\}
 \qquad(W\in\R^K).
\]
The right-hand side is a quadratic function of $W$ that equals $Q_{\gamma,0,m}$ at $W=W^{(t)}$, that is, a minorant of the criterion.
Maximizing this minorant is equivalent to the weighted least squares update~\eqref{eq:mm-irls-update}, establishing the MM characterization.
At $W^{(t+1)}$, the criterion is at least the minorant, whose value is at least its value at $W^{(t)}$.
The latter equals $Q_{\gamma,0,m}(W^{(t)})$, which proves~\eqref{eq:mm-profile-increase}.

By Proposition~\ref{prop:profile-equivalence},
\[
 L_{\gamma,0}\{\wh c_{\gamma,0}(W),W\}
 =-\frac{J_{\gamma,0}}{\gamma}Q_{\gamma,0,m}(W)^{1+\gamma}.
\]
Since $Q_{\gamma,0,m}(W)>0$, the right-hand side is a decreasing function of $Q_{\gamma,0,m}(W)$. Equation~\eqref{eq:mm-profile-decrease} follows.

\subsection{Proof of Proposition~\ref{prop:population-targets}}
\label{app:population-targets-proof}

The normalization and symmetry give
\[
 \int_{\mathbb R}w_{\gamma,0}(r)f_0(r)\,dr
 =\frac1{J_{\gamma,0}}\int_{\mathbb R}f_0(r)^{1+\gamma}\,dr=1,
 \qquad
 \int_{\mathbb R}\psi_{\gamma,0}(r)f_0(r)\,dr=0.
\]
The second identity follows because the score is odd and bounded and $f_0$ is symmetric.
By the profile identity~\eqref{eq:family-profile},
\[
 \E Q_{\gamma,0,m}(W^\star)
 =\frac1m\sum_{j=1}^m\int_{\mathbb R}w_{\gamma,0}(r)\,dF_j(r)
 =\int_{\mathbb R}w_{\gamma,0}(r)\,dG_m(r).
\]
Integrating against the mixture~\eqref{eq:population-mixture} proves~\eqref{eq:population-null-target}.
The loadings are fixed, so taking expectations in~\eqref{eq:dp-score} gives
\[
 \E\{\nabla_W Q_{\gamma,0,m}(W^\star)\}
 =\frac1m\sum_{j=1}^m x_j
       \int_{\mathbb R}\psi_{\gamma,0}(r)\,dF_j(r).
\]
The null terms vanish by symmetry, which proves~\eqref{eq:population-score-target}.

For either working density, $w_{\gamma,0}$ and $|\psi_{\gamma,0}|$ are bounded and tend to zero at both ends of the real line.
For every fixed value of $U$, they therefore tend to zero at $\mu+U$ as $|\mu|\to\infty$.
Dominated convergence with respect to the distribution of $U$ proves~\eqref{eq:population-attenuation}.

For the collection of non-null shifts, write $\Delta_m=\min_{j\in\Halt}|\mu_j|$.
If $\Delta_m\to\infty$, the limit just proved gives
\[
 0\le c_{\gamma,0,m}^{\mathrm{or}}-\pi_{0m}
 \le(1-\pi_{0m})\sup_{|\mu|\ge\Delta_m}
       \E\{w_{\gamma,0}(\mu+U)\}\longrightarrow0.
\]
The same supremum bound applies to the mean absolute score contributions.
In particular, if $\max_j\|x_j\|_2\le L$ for a fixed $L<\infty$, the triangle inequality gives
\[
 \bigl\|\E\{\nabla_W Q_{\gamma,0,m}(W^\star)\}\bigr\|_2
 \le L(1-\pi_{0m})\sup_{|\mu|\ge\Delta_m}
       \E|\psi_{\gamma,0}(\mu+U)|\longrightarrow0.
\]
Since the mixture is an average of marginal distributions, these expectation identities do not depend on the joint distribution of the residuals.

\subsection{Normal-shift contributions and score comparisons}
\label{app:normal-shift-proof}

Fix $\gamma>0$ and write $\beta_\gamma=\gamma/\{2(1+\gamma)\}$.
For the normal working density, $M_{\gamma,\phi}=\sqrt{1+\gamma}$.
For the Student choice, fix $\nu>0$ and write $w_{\gamma,\nu}=f_\nu^\gamma/J_{\gamma,\nu}$, $M_{\gamma,\nu}=f_\nu(0)^\gamma/J_{\gamma,\nu}$, and $\eta=\gamma(\nu+1)/2$, as in Appendix~\ref{app:student-t-computation}.

\begin{corollary}[Non-null contributions under normal shifts]
\label{cor:normal-shift-contributions}
Let $\varepsilon\sim N(0,1)$.
For the normal working density and every $\mu\in\mathbb R$,
\begin{align}
 \E\{\psi_{\gamma,\phi}(\mu+\varepsilon)\}
 &=\frac{\gamma\mu}{1+\gamma}e^{-\beta_\gamma\mu^2},
 \label{eq:expected-dpd-score}\\
 \E\{w_{\gamma,\phi}(\mu+\varepsilon)\}
 &=e^{-\beta_\gamma\mu^2}.
 \label{eq:expected-dpd-mass}
\end{align}
For the Student working density with fixed $\nu>0$, as $|\mu|\to\infty$,
\begin{align}
 \E\{w_{\gamma,\nu}(\mu+\varepsilon)\}
 &\sim M_{\gamma,\nu}\nu^\eta|\mu|^{-2\eta},
 \label{eq:student-shift-weight}\\
 \E\{\psi_{\gamma,\nu}(\mu+\varepsilon)\}
 &\sim 2\eta M_{\gamma,\nu}\nu^\eta
       \operatorname{sign}(\mu)|\mu|^{-2\eta-1}.
 \label{eq:student-shift-score}
\end{align}
\end{corollary}

\begin{proof}
\noindent\textit{Normal formulas.}
Let $\varepsilon\sim N(0,1)$ and $\mu\in\R$.
For the normal integral, completing the square gives
\[
 (z-\mu)^2+\gamma z^2
 =(1+\gamma)\left(z-\frac{\mu}{1+\gamma}\right)^2
  +\frac{\gamma\mu^2}{1+\gamma}.
\]
Hence,
\begin{equation}
 \E\{e^{-\gamma(\mu+\varepsilon)^2/2}\}
 =(1+\gamma)^{-1/2}e^{-\beta_\gamma\mu^2}.
 \label{eq:app-normal-laplace}
\end{equation}
Since $w_{\gamma,\phi}(r)=M_{\gamma,\phi} e^{-\gamma r^2/2}$ and $M_{\gamma,\phi}=\sqrt{1+\gamma}$, this is~\eqref{eq:expected-dpd-mass}.
Since $w_{\gamma,\phi}'=-\psi_{\gamma,\phi}$ and $\sup_r|w_{\gamma,\phi}'(r)|=M_{\gamma,\phi}\sqrt{\gamma/e}$, differentiation and expectation can be interchanged.
Differentiating~\eqref{eq:expected-dpd-mass} with respect to $\mu$ therefore gives
\[
 -\E\{\psi_{\gamma,\phi}(\mu+\varepsilon)\}
 =-2\beta_\gamma\mu e^{-\beta_\gamma\mu^2},
\]
which is~\eqref{eq:expected-dpd-score} because $2\beta_\gamma=\gamma/(1+\gamma)$.
For standard normal null residuals and $N(\delta_j,1)$ non-null residuals, averaging~\eqref{eq:expected-dpd-mass} gives~\eqref{eq:oracle-null-target}.

\noindent\textit{Student decay rates.}
Fix $\nu,\gamma>0$ and let $\eta=\gamma(\nu+1)/2$ and $M=M_{\gamma,\nu}$.
The formulas in Appendix~\ref{app:student-t-computation} give
\[
 w_{\gamma,\nu}(r)=M(1+r^2/\nu)^{-\eta},
 \qquad
 \psi_{\gamma,\nu}(r)=\frac{2\eta M}{\nu}
 r(1+r^2/\nu)^{-\eta-1}.
\]
For $\mu>0$, set $A_\mu=\{|\varepsilon|\le\mu/2\}$ and
$v_\mu(z)=\mu^2/\{\nu+(\mu+z)^2\}$.
Then
\[
 \begin{aligned}
 \frac{w_{\gamma,\nu}(\mu+z)}{M\nu^\eta\mu^{-2\eta}}
 &=v_\mu(z)^\eta\to1,\\
 \frac{\psi_{\gamma,\nu}(\mu+z)}{2\eta M\nu^\eta\mu^{-2\eta-1}}
 &=\left(1+\frac z\mu\right)v_\mu(z)^{\eta+1}\to1.
 \end{aligned}
\]
On $A_\mu$, the two ratios are bounded in absolute value by $4^\eta$ and $(3/2)4^{\eta+1}$, respectively.
Dominated convergence therefore makes each normalized expectation over $A_\mu$ tend to one.
On its complement, boundedness of the weight and score and
$\Pp(A_\mu^c)\le2e^{-\mu^2/8}$ make both normalized contributions vanish.
This proves~\eqref{eq:student-shift-weight} and~\eqref{eq:student-shift-score} for $\mu\to+\infty$.
Symmetry of $\varepsilon$, evenness of the weight, and oddness of the score give the claims for $\mu\to-\infty$.

\end{proof}

\paragraph{Comparison of mean scores.}
Let $\varepsilon\sim N(0,1)$.
The LS and LAD mean scores are $\E(\mu+\varepsilon)=\mu$ and $\E\{\operatorname{sign}(\mu+\varepsilon)\}=2\Phi(\mu)-1$.
The unit-scale Huber score is bounded by $\kappa$ and tends to $\kappa\operatorname{sign}(\mu)$ at each fixed $\varepsilon$ as $\mu\to\pm\infty$.
Dominated convergence yields its stated limit.

For Tukey's bisquare score with any fixed $\kappa_{\mathrm T}>0$,
\[
 \psi_{\kappa_{\mathrm T}}(r)
 =r\left(1-\frac{r^2}{\kappa_{\mathrm T}^2}\right)^2
   \mathbf1\{|r|<\kappa_{\mathrm T}\},
\]
boundedness and $\psi_{\kappa_{\mathrm T}}(\mu+\varepsilon)\to0$ almost surely give
$\E\{\psi_{\kappa_{\mathrm T}}(\mu+\varepsilon)\}\to0$.
The normal and Student density power scores are also bounded and vanish at infinity, so the same dominated-convergence argument applies to their means under normal shifts.

Each comparison score has mean zero under standard normal null residuals.
Taking expectations of its regression estimating function therefore gives the loading-weighted sum of non-null mean scores, as in~\eqref{eq:population-score-target}.

\subsection{Population targets for a Student \texorpdfstring{$t$}{t} working density}
\label{app:student-population-targets}

Fix $\nu,\gamma>0$ and use the Student density from Appendix~\ref{app:student-t-computation}.
Write $\eta=\gamma(\nu+1)/2$ and $w=w_{\gamma,\nu}$ as defined in~\eqref{eq:t-dpd-weight}.
We calculate the population quantities when the residuals are normal and the working density is Student.

For $\varepsilon\sim N(0,1)$, Corollary~\ref{cor:normal-shift-contributions} gives the decay of the non-null contributions.
We evaluate the null contribution here.

The expected null weight under normal errors satisfies
\[
 b_{\gamma,\nu}:=\E\{w(\varepsilon)\},\qquad 1<b_{\gamma,\nu}<M_{\gamma,\nu}.
\]
For the lower bound, let $V\sim\chi_\nu^2/\nu$ be independent of $\varepsilon$, so that $T=\varepsilon/\sqrt V\sim t_\nu$.
For every $x>0$, the function $g_x(v)=2\Phi(x\sqrt v)-1$ has
\[
 g_x''(v)=-\frac{x\phi(x\sqrt v)(1+x^2v)}{2v^{3/2}}<0.
\]
Since $\E V=1$, strict Jensen's inequality gives
$\Pp(|T|\le x)=\E g_x(V)<g_x(1)=\Pp(|\varepsilon|\le x)$.
The weight $w$ is strictly decreasing in absolute residual, hence
\[
 \E\{w(\varepsilon)\}>\E\{w(T)\}
 =J_{\gamma,\nu}^{-1}\int f_\nu(r)^{1+\gamma}\,dr=1.
\]
The upper bound follows from $\varepsilon\ne0$ almost surely and $w(r)<M_{\gamma,\nu}$ for $r\ne0$.

Under the normal-error model~\eqref{eq:theory-gaussian-sequence}, the expected profile criterion at $W^\star$ is
\[
 \E Q_{\gamma,\nu,m}(W^\star)
 =\pi_{0m}b_{\gamma,\nu}
  +\frac1m\sum_{j\in\Halt}\E\{w(\delta_j+\varepsilon)\}.
\]
If $\pi_{0m}\to\pi_0$ and $\Delta_m=\min_{j\in\Halt}|\delta_j|\to\infty$, \eqref{eq:student-shift-weight} bounds the second term by
$O\{(1-\pi_{0m})\Delta_m^{-2\eta}\}=o(1)$.
Thus $\E Q_{\gamma,\nu,m}(W^\star)\to\pi_0b_{\gamma,\nu}$: separation removes the non-null contribution, while the mismatch between normal errors and the Student $t$ working density leaves an upward shift.

For residuals with density $f_\nu$, the expected null weight is one by the normalization used in Proposition~\ref{prop:population-targets}.

\subsection{Proof of Proposition~\ref{prop:joint-consistency}}
\label{app:plugin-proof}

\begin{proof}
We use the local notation of Section~\ref{sec:consistency-fdr}, with the normal-density subscript $\phi$ omitted.
We use identification and uniform approximation of the estimating equation in a bounded neighborhood of the true factor realization, as in standard Z-estimation arguments \citep[Chapter~5]{vanDerVaart1998}.
Write $u_m=\wh W_\gamma-W^\star$ and fix $R_U=1+\sup_{u\in\mathcal U}\|u\|_2$.
Let $\Omega_m=\{u_m\in\mathcal U\}$. Assumption~\ref{assump:compact-solution} gives $\Pp(\Omega_m)\to1$, and $\|u_m\|_2\le R_U$ on $\Omega_m$.
For $u\in\R^K$, set
\[
 \Psi_m(u):=\Psi_{\gamma,m}(W^\star+u)
 =\frac1m\sum_{j=1}^m x_j\widetilde\psi_\gamma(\delta_j+\varepsilon_j-x_j^\mathsf T u).
\]
The expression on the right depends only on $\varepsilon$, so the distribution of $W^\star$ does not enter the following bounds.
Let $\overline\Psi_{0m}(u)$ denote the expectation of the part of this sum over $j\in\Hnull$.
Dividing~\eqref{eq:expected-dpd-score} by $\gamma M_\gamma$ gives
\[
 \overline\Psi_{0m}(u)
 =-\frac{1}{m(1+\gamma)^{3/2}}
   \sum_{j\in\Hnull}x_j(x_j^\mathsf T u)e^{-\beta_\gamma(x_j^\mathsf T u)^2}.
\]
For this fixed $R_U$, bounded loadings and the lower bound on $\lambda_{\min}(\Gamma_{0m})$ give, for all sufficiently large $m$,
\begin{align}
 -u^\mathsf T\overline\Psi_{0m}(u)
 &\ge C_U\|u\|_2^2\quad(\|u\|_2\le R_U),\notag\\
 C_U&:=\frac{g_0}{(1+\gamma)^{3/2}}e^{-\beta_\gamma L^2R_U^2}>0.
 \label{eq:app-local-score-identification}
\end{align}
Indeed, $|x_j^\mathsf T u|\le LR_U$, so the exponential weight in each summand is at least $e^{-\beta_\gamma L^2R_U^2}$, and
$m^{-1}\sum_{j\in\Hnull}(x_j^\mathsf T u)^2=u^\mathsf T \Gamma_{0m}u\ge g_0\|u\|_2^2$.

We next approximate the empirical score uniformly on this ball.
The score $\widetilde\psi_\gamma$ satisfies
\[
 \sup_r|\widetilde\psi_\gamma(r)|=(\gamma e)^{-1/2},\qquad
 \sup_r|\widetilde\psi_\gamma'(r)|\le1.
\]
For measurable functions $g,h$ with finite second moments under the standard normal distribution, the Gaussian covariance bound \citep{lancaster1957} gives
\begin{equation}
 |\Cov\{g(\varepsilon_j),h(\varepsilon_k)\}|
 \le |C_{jk}|\sqrt{\Var\{g(\varepsilon_j)\}\Var\{h(\varepsilon_k)\}}.
 \label{eq:app-gaussian-covariance-bound}
\end{equation}
For each fixed $u$, \eqref{eq:app-gaussian-covariance-bound} and $\|x_j\|_2\le L$ therefore give
\[
 \E\|\Psi_m(u)-\E \Psi_m(u)\|_2^2
 \le\frac{L^2}{\gamma e m^2}\sum_{j,k=1}^m|C_{jk}|
 =\frac{L^2}{\gamma e}\alpha_m\longrightarrow0.
\]
The maps $\Psi_m$ and $\E \Psi_m$ are both Lipschitz with constant $L^2$.
For a fixed mesh size $\varrho>0$, cover $\{u:\|u\|_2\le R_U\}$ by a finite $\varrho$-net $\mathcal N_{U,\varrho}$, whose size is independent of $m$ because $K$ is fixed.
Then
\[
 \sup_{\|u\|_2\le R_U}\|\Psi_m(u)-\E \Psi_m(u)\|_2
 \le\max_{v\in\mathcal N_{U,\varrho}}\|\Psi_m(v)-\E \Psi_m(v)\|_2+2L^2\varrho.
\]
Chebyshev's inequality and a union bound make the finite maximum $o_p(1)$.
Taking $m\to\infty$ and then $\varrho\downarrow0$ proves that the supremum is $o_p(1)$.

The non-null part of the mean score is also uniformly small.
For all sufficiently large $m$, $|\delta_j-x_j^\mathsf T u|\ge\Delta_m-LR_U>0$ for $j\in\Halt$ and $\|u\|_2\le R_U$.
Using the same rescaling of~\eqref{eq:expected-dpd-score} yields
\[
 \sup_{\|u\|_2\le R_U}\|\E \Psi_m(u)-\overline\Psi_{0m}(u)\|_2
 \le\frac{L}{(1+\gamma)^{3/2}}
       \sup_{|t|\ge\Delta_m-LR_U}|t|e^{-\beta_\gamma t^2}
 \longrightarrow0.
\]
Consequently,
\begin{equation}
 b_{m,U}:=\sup_{\|u\|_2\le R_U}\|\Psi_m(u)-\overline\Psi_{0m}(u)\|_2=o_p(1).
 \label{eq:app-uniform-local-score}
\end{equation}

By Assumption~\ref{assump:compact-solution}, $\Psi_m(u_m)=0$.
On $\Omega_m$, \eqref{eq:app-local-score-identification} and the Cauchy--Schwarz inequality therefore give
\[
 \begin{aligned}
 C_U\|u_m\|_2^2
 &\le-u_m^\mathsf T\overline\Psi_{0m}(u_m)\\
 &=u_m^\mathsf T\{\Psi_m(u_m)-\overline\Psi_{0m}(u_m)\}
 \le\|u_m\|_2b_{m,U}.
 \end{aligned}
\]
Dividing by $\|u_m\|_2$ when it is positive, with the zero case immediate, yields $\|u_m\|_2\le b_{m,U}/C_U$ on $\Omega_m$.
Hence, for every $\epsilon>0$,
\[
 \Pp(\|u_m\|_2>\epsilon)
 \le\Pp(\Omega_m^c)+\Pp(b_{m,U}>C_U\epsilon)
 \longrightarrow0.
\]

To prove consistency of the null proportion estimator, write $Q_m=Q_{\gamma,m}$ and use the exact profile identity $\wh c_{\mathrm{raw}}=Q_m(\wh W_\gamma)$.
Since $w_\gamma'(r)=-\gamma M_\gamma r e^{-\gamma r^2/2}$,
\[
 \sup_r|w_\gamma'(r)|=M_\gamma\sqrt{\gamma/e}.
\]
The mean value theorem and boundedness of the loadings yield the pathwise bound
\begin{align}
 |Q_m(\wh W_\gamma)-Q_m(W^\star)|
 &\le\frac{M_\gamma}{m}\sqrt{\gamma/e}
       \sum_j|x_j^\mathsf T u_m|\notag\\
 &\le M_\gamma L\sqrt{\gamma/e}\,\|u_m\|_2=o_p(1).
 \label{eq:app-mass-lipschitz}
\end{align}
This inequality holds even when $\wh W_\gamma$ depends on the same data.

The oracle quantities $w_\gamma(\delta_j+\varepsilon_j)$ take values in $[0,M_\gamma]$.
Each therefore has variance at most $M_\gamma^2/4$, and~\eqref{eq:app-gaussian-covariance-bound} gives
\[
 \Var\{Q_m(W^\star)\}\le\frac{M_\gamma^2\alpha_m}{4},\qquad
 Q_m(W^\star)-c_{\gamma,m}^{\mathrm{or}}=O_p(\sqrt{\alpha_m})=o_p(1).
\]
Combining these bounds with~\eqref{eq:overlap-vanishing} gives
\[
 \begin{split}
 |\wh c_{\mathrm{raw}}-\pi_{0m}|
 &\le M_\gamma L\sqrt{\gamma/e}\,\|u_m\|_2
       +|Q_m(W^\star)-c_{\gamma,m}^{\mathrm{or}}|\\
 &\quad +(1-\pi_{0m})e^{-\beta_\gamma\Delta_m^2}
 =o_p(1).
 \end{split}
\]
Finally, $p(r)=2\Phi(-|r|)$ is globally Lipschitz with constant $2\phi(0)$.
Therefore,
\[
 \max_j|\wh P_j-P_j^{\mathrm{or}}|
 \le 2\phi(0)\max_j|x_j^\mathsf T u_m|
 \le 2\phi(0)L\|u_m\|_2=o_p(1).
\]
Together with $u_m=o_p(1)$, these bounds prove the joint consistency and uniform $p$-value approximation.
\end{proof}

\subsection{Proof of Theorem~\ref{thm:joint-fdr-known-x}}
\label{app:same-data-fdr-proof}

\begin{proof}
We use the local notation of Section~\ref{sec:consistency-fdr}, with the normal-density subscript $\phi$ omitted.
We follow the empirical-distribution argument in the proofs of Theorems 4 and 6 of \citet{storeyTaylorSiegmund2004}, working with the present estimators and convergence in probability.
We first establish a uniform approximation for the null empirical distribution and a positive lower bound for the step-up threshold, then use these properties to identify the FDP limit.

Proposition~\ref{prop:joint-consistency} gives
\begin{equation}
 e_m:=\max_j|\wh P_j-P_j^{\mathrm{or}}|=o_p(1),\qquad
 \wh c_m^{+}:=\frac{D_m}{m}=\wh c_{\mathrm{raw}}+\frac{M_\gamma}{m}\to_p\pi_0.
 \label{eq:app-fdr-transfer-assumptions}
\end{equation}
Here $\wh c_{\mathrm{raw}}=Q_{\gamma,m}(\wh W_\gamma)\ge0$ and $M_\gamma>0$, so $D_m\ge M_\gamma>0$.
These approximations hold jointly for the estimators computed from the same data.

First, let $H_0(t)=\min\{\max(t,0),1\}$ be the distribution function of an oracle null $p$-value under the present model, and set $H_{0,m}(t)=\pi_{0m}H_0(t)$.
The corresponding empirical cumulative proportions, normalized by $m$, are
\[
 \wh H_{0,m}^{\mathrm{or}}(t)=\frac1m\sum_{j\in\Hnull}I(P_j^{\mathrm{or}}\le t),\qquad
 \wh H_{0,m}(t)=\frac1m\sum_{j\in\Hnull}I(\wh P_j\le t).
\]
Both have total mass $\pi_{0m}$.
Each oracle null $p$-value is uniformly distributed, so $\E \wh H_{0,m}^{\mathrm{or}}(t)=H_{0,m}(t)=\pi_{0m}t$ for $t\in[0,1]$.
Applying~\eqref{eq:app-gaussian-covariance-bound} to the indicator functions gives
\[
 \Var\{\wh H_{0,m}^{\mathrm{or}}(t)\}
 \le\frac1{4m^2}\sum_{j,k\in\Hnull}|C_{jk}|
 \le\frac{\alpha_m}{4}\longrightarrow0.
\]
For a fixed integer $J\ge1$, Chebyshev's inequality and a union bound imply
\[
 \max_{0\le\ell\le J}
 |\wh H_{0,m}^{\mathrm{or}}(\ell/J)-\pi_{0m}\ell/J|=o_p(1).
\]
For $t\in[\ell/J,(\ell+1)/J]$, monotonicity bounds $\wh H_{0,m}^{\mathrm{or}}(t)$ by its values at the two endpoints, while the corresponding change in $\pi_{0m}t$ is at most $1/J$.
Consequently,
\[
 \xi_m^{\mathrm{or}}:=\sup_{0\le t\le1}|\wh H_{0,m}^{\mathrm{or}}(t)-H_{0,m}(t)|
 \le\max_{0\le\ell\le J}
 |\wh H_{0,m}^{\mathrm{or}}(\ell/J)-\pi_{0m}\ell/J|+\frac1J.
\]
Taking $m\to\infty$ and then $J\to\infty$ gives $\xi_m^{\mathrm{or}}=o_p(1)$.

Both empirical cumulative proportions equal zero below 0 and $\pi_{0m}$ above 1.
Hence $\sup_{t\in\R}|\wh H_{0,m}^{\mathrm{or}}(t)-H_{0,m}(t)|=\xi_m^{\mathrm{or}}$.
The definition of $e_m$ gives, for every sample and every $t\in\R$,
\[
 \wh H_{0,m}^{\mathrm{or}}(t-e_m)\le\wh H_{0,m}(t)\le \wh H_{0,m}^{\mathrm{or}}(t+e_m).
\]
For example, $\wh P_j\le t$ implies $P_j^{\mathrm{or}}\le t+e_m$; the lower bound follows in the same way.
Since $H_0$ is Lipschitz with constant 1 and agrees with $t$ on $[0,1]$, these bounds yield
\begin{equation}
 \xi_m:=\sup_{0\le t\le1}|\wh H_{0,m}(t)-H_{0,m}(t)|
 \le\xi_m^{\mathrm{or}}+\pi_{0m}e_m=o_p(1).
 \label{eq:app-null-ecdf-transfer}
\end{equation}
This bound holds for every sample, so it does not require $\wh W_\gamma$ to be independent of the $p$-values.

Next, for fixed $t\in(0,1)$, let $z_t=\Phi^{-1}(1-t/2)$ and define the oracle missed non-null proportion
\[
 \wh A_m^{\mathrm{or}}(t):=\frac1{m_1}\sum_{j\in\Halt}I(P_j^{\mathrm{or}}>t).
\]
For each non-null hypothesis, $P_j^{\mathrm{or}}>t$ implies $|\delta_j+\varepsilon_j|<z_t$, and hence $|\varepsilon_j|\ge|\delta_j|-z_t$.
Strong separation therefore gives, for all sufficiently large $m$,
\begin{equation}
 \E \wh A_m^{\mathrm{or}}(t)\le2\{1-\Phi(\Delta_m-z_t)\}\longrightarrow0.
 \label{eq:app-signal-missed-fraction}
\end{equation}
For every $\epsilon>0$, Markov's inequality gives
$\Pp\{\wh A_m^{\mathrm{or}}(t)>\epsilon\}\le\E \wh A_m^{\mathrm{or}}(t)/\epsilon\to0$, so $\wh A_m^{\mathrm{or}}(t)=o_p(1)$.
On the event $e_m\le t/2$, $\wh P_j>t$ implies $P_j^{\mathrm{or}}>t/2$.
Consequently,
\[
 \wh A_m(t):=\frac1{m_1}\sum_{j\in\Halt}I(\wh P_j>t)
 \le \wh A_m^{\mathrm{or}}(t/2)+I(e_m>t/2)=o_p(1).
\]
The first term is $o_p(1)$ by the preceding argument at $t/2$, and the second is $o_p(1)$ because $e_m=o_p(1)$.
Combining this result with~\eqref{eq:app-null-ecdf-transfer}, the empirical distribution of all $m$ $p$-values satisfies
\begin{equation}
 \begin{aligned}
  \wh H_m(t)&:=\frac1m\sum_{j=1}^m I(\wh P_j\le t)\\
  &=\wh H_{0,m}(t)+(1-\pi_{0m})\{1-\wh A_m(t)\}\\
  &\to_p H(t):=\pi_0t+1-\pi_0
 \end{aligned}
 \label{eq:app-full-ecdf-limit}
\end{equation}
for each fixed $t\in(0,1)$.

Let $r_m=\wh r$ denote the rank selected by the step-up procedure~\eqref{eq:general-stepup} with denominator $D_m$, and define
\[
 \tau_m=
 \begin{cases}
  0,&r_m=0,\\
  \min(qr_m/D_m,1),&r_m>0.
 \end{cases}
\]
For $r_m>0$, exactly $r_m$ $p$-values are at most $\tau_m$.
Indeed, the step-up inequality ensures that at least $r_m$ satisfy this bound.
If $k>r_m$ $p$-values satisfied it, then
$\wh P_{(k)}\le\tau_m\le qk/D_m$, contradicting the maximality of $r_m$.
Thus, including ties, the rejection set is
$\mathcal R_m=\{j:\wh P_j\le\wh P_{(r_m)}\}=\{j:\wh P_j\le\tau_m\}$,
and its size is $r_m$ whenever $r_m>0$.

Choose a fixed $t_0$ satisfying
\[
 0<t_0<\min\left\{1,\frac{q(1-\pi_0)}{(1-q)\pi_0}\right\}.
\]
By~\eqref{eq:app-fdr-transfer-assumptions} and~\eqref{eq:app-full-ecdf-limit},
\[
 q\wh H_m(t_0)-\wh c_m^{+}t_0
 \to_p q(1-\pi_0)-(1-q)\pi_0t_0>0.
\]
Hence the event $E_m:=\{q\wh H_m(t_0)>\wh c_m^{+}t_0\}$ has probability tending to one.
On $E_m$, $k_m:=m\wh H_m(t_0)>0$ and
\[
 \wh P_{(k_m)}\le t_0<qk_m/D_m.
\]
Therefore $k_m$ satisfies the step-up condition, so $r_m\ge k_m$ and $\tau_m\ge t_0$.
In particular, all $p$-values at or below $t_0$ are rejected on $E_m$.

To identify the limit, write $\rho_m=r_m/m$.
On $E_m$, $\rho_m>0$, and the step-up rule gives the exact identity
\begin{equation}
 \frac{\tau_m}{\rho_m}=\min\left(\frac{q}{\wh c_m^{+}},1\right).
 \label{eq:app-threshold-rank-ratio}
\end{equation}
If $\wh c_m^{+}\ge q$, then $q\rho_m/\wh c_m^{+}\le1$ and $\tau_m=q\rho_m/\wh c_m^{+}$.
If $\wh c_m^{+}<q$, then $\wh P_{(m)}\le1<q/\wh c_m^{+}=qm/D_m$, so rank $m$ satisfies the step-up condition and $\rho_m=\tau_m=1$.
These two cases establish~\eqref{eq:app-threshold-rank-ratio}, including the boundary $\wh c_m^{+}=q$.

On $E_m$, the number of false rejections is $|\mathcal R_m\cap\Hnull|=m\wh H_{0,m}(\tau_m)$ and
$\rho_m\ge \wh c_m^{+}\tau_m/q\ge \wh c_m^{+}t_0/q>0$.
Applying~\eqref{eq:app-null-ecdf-transfer} at this random threshold yields
\begin{equation}
 \begin{aligned}
  \left|\FDP_m-\pi_{0m}\min\left(\frac{q}{\wh c_m^{+}},1\right)\right|
  &=\frac{|\wh H_{0,m}(\tau_m)-H_{0,m}(\tau_m)|}{\rho_m}\\
  &\le\frac{\xi_m}{\rho_m}
  \le\frac{q\xi_m}{\wh c_m^{+}t_0}=o_p(1).
 \end{aligned}
 \label{eq:app-random-threshold-fdp-bound}
\end{equation}
Since $\Pp(E_m^c)\to0$, the absolute difference on the left is $o_p(1)$ on the full sample space.
Moreover, $\wh c_m^{+}\to_p\pi_0>0$ and $\pi_{0m}\to\pi_0$ imply
\[
 \pi_{0m}\min\left(\frac{q}{\wh c_m^{+}},1\right)
 \to_p\pi_0\min\left(\frac{q}{\pi_0},1\right)
 =\min(q,\pi_0).
\]
Thus $\FDP_m\to_p\min(q,\pi_0)$ for every fixed $q\in(0,1)$, including $q=\pi_0$.

For convergence of the FDR, set $Z_m=|\FDP_m-\min(q,\pi_0)|$.
Then $Z_m\to_p0$ and $0\le Z_m\le1$, so for every $\epsilon>0$,
\[
 \E Z_m\le\epsilon+\Pp(Z_m>\epsilon).
\]
Taking the limit superior as $m\to\infty$ and then letting $\epsilon\downarrow0$ gives $\E Z_m\to0$.
Consequently,
\[
 |\FDR_m-\min(q,\pi_0)|\le\E Z_m\longrightarrow0.
\]

Finally, on $E_m$,
\[
 0\le1-\frac{|\mathcal R_m\cap\Halt|}{m_1}
 \le\wh A_m(t_0)=o_p(1).
\]
Together with $\Pp(E_m^c)\to0$, this proves that the non-null discovery proportion converges in probability to 1.
Applying the same boundedness argument to the missed non-null proportion yields $\Power_m\to1$.
\end{proof}

The proof uses the density power denominator only through $\wh c_m^{+}=D_m/m\to_p\pi_0$.
Consider instead a positive denominator with $D_m/m\to_p c$ for a constant $c>0$, and choose $t_0\in(0,1)$ with $(c-q\pi_0)t_0<q(1-\pi_0)$.
Then $q\wh H_m(t_0)-\wh c_m^{+}t_0\to_p q(1-\pi_0)-(c-q\pi_0)t_0>0$, and the remaining steps are unchanged.
They give $\FDP_m\to_p\pi_0\min(q/c,1)$, $\FDR_m\to\pi_0\min(q/c,1)$, and $\Power_m\to1$.
The fixed denominator $D_m=m$ gives $c=1$ and the limit $\pi_0q$.

\section{Computation and numerical diagnostics}
\label{app:computation}

\subsection{Huber initialization and IRLS updates}

The Huber initial estimate is computed with \texttt{MASS::rlm} using the settings in Appendix~\ref{app:simulation-protocol}.
Its score and scale update are
\[
 \psi_{\mathrm H}(u)=\max\{-1.345,\min(u,1.345)\},\qquad
 \wh\sigma_{\mathrm{MAD}}=\operatorname{median}|r_j|/0.6745.
\]
Here $r_j$ denotes a current Huber regression residual, and the score is evaluated at $r_j/\wh\sigma_{\mathrm{MAD}}$.
The DPFA-n fit and the Student pilot fit use unit residual scale, because the test statistics and loadings are already standardized.

By~\eqref{eq:app-irls-weight}, the IRLS weight for $f_0=\phi$ is $\omega_{\gamma,\phi}(r)=\gamma w_{\gamma,\phi}(r)$, and the score function in~\eqref{eq:dp-score} satisfies
$\psi_{\gamma,\phi}=\gamma M_{\gamma,\phi}\widetilde\psi_{\gamma,\phi}$, with the rescaled score defined in Section~\ref{sec:consistency-fdr}.

We solve the weighted least squares problem~\eqref{eq:mm-irls-update} by singular value decomposition, selecting the minimum-norm solution.
The numerical rank threshold is the largest singular value times $\max(m,K)$ and machine precision.
Multiplying all IRLS weights by a common positive constant does not change the weighted least squares solution, so we subtract the largest log weight before exponentiation for numerical stability.
The criterion and null proportion estimate use the density power weights $w_{\gamma,0}$, with their normalization retained.

\subsection{Finite-precision implementation}

In the finite-precision implementation, we reevaluate $Q_{\gamma,0,m}$ after every update.
If it decreases by more than the tolerance $10^{-12}$, we try one damped update with half the step length. If this does not restore the criterion to at least its value before the update, the computation is declared a failure.
Algorithm~\ref{alg:mm-irls} uses tolerance $\epsilon=10^{-10}$ and iteration limit $T_{\max}=200$.
Because a minimum-norm solution always exists (Appendix~\ref{app:mm-monotonicity-proof}), rank deficiency of the weighted design matrix during an IRLS update is recorded as a diagnostic rather than as a computational failure.
Termination due to a numerical anomaly is recorded separately from reaching the iteration limit with a finite endpoint.
LS is computed by the same least squares routine with all weights set to 1.

Section~\ref{sec:consistency-fdr} analyzes an exact solution of the estimating equation under Assumption~\ref{assump:compact-solution}, and Appendix~\ref{app:simulation-protocol} describes how computational failures are recorded.

\subsection{Student's \texorpdfstring{$t$}{t} density}
\label{app:student-t-computation}

For $\nu>0$, write $f_\nu(r)=f_\nu(0)(1+r^2/\nu)^{-(\nu+1)/2}$, where
$f_\nu(0)=\Gamma\{(\nu+1)/2\}/\{\sqrt{\nu\pi}\,\Gamma(\nu/2)\}$, and let $\eta=\gamma(\nu+1)/2$.
This density has variance $\nu/(\nu-2)$ for $\nu>2$; its variance is not finite for $\nu\le2$.
The density power normalizing constant, weight, and upper bound are
\begin{align}
 J_{\gamma,\nu}
 &=f_\nu(0)^{1+\gamma}\sqrt\nu\,
 \mathrm B\!\left\{\frac12,\frac{(\nu+1)(1+\gamma)-1}{2}\right\},
 \label{eq:t-dpd-normalizer}\\
 w_{\gamma,\nu}(r)
 &=\frac{f_\nu(0)^\gamma}{J_{\gamma,\nu}}
 \left(1+\frac{r^2}{\nu}\right)^{-\gamma(\nu+1)/2},
 \qquad M_{\gamma,\nu}=\frac{f_\nu(0)^\gamma}{J_{\gamma,\nu}}.
 \label{eq:t-dpd-weight}
\end{align}
Here $\mathrm B$ denotes the beta function.
The corresponding score in~\eqref{eq:dp-score} is
\begin{equation}
 \psi_{\gamma,\nu}(r)
 =\frac{2\eta M_{\gamma,\nu}}{\nu}\,
 r\left(1+\frac{r^2}{\nu}\right)^{-\eta-1}.
 \label{eq:t-dpd-score}
\end{equation}
The IRLS weights in Algorithm~\ref{alg:mm-irls} are proportional to
$\{1+R_j(W^{(t)})^2/\nu\}^{-\eta-1}$.
The density power weight $w_{\gamma,\nu}$ gives the null proportion estimate and denominator, while $p$-values use two-sided $t_\nu$ probabilities.

\subsection{Fixed-scale refitting for DPFA-t}
\label{app:fixed-scale-refit}

For a fixed $a>0$, define $f_{\nu,a}(r)=a^{-1}f_\nu(r/a)$.
A change of variables gives
\begin{equation}
 J_{\gamma,\nu,a}=a^{-\gamma}J_{\gamma,\nu},\qquad
 w_{\gamma,\nu,a}(r)=w_{\gamma,\nu}(r/a),\qquad
 M_{\gamma,\nu,a}=M_{\gamma,\nu}.
 \label{eq:scaled-student-identities}
\end{equation}
Thus, the scaled-density and scaled-input formulations of DPFA-t in Section~\ref{sec:dpfa-n-t} have the same profile criterion and denominator correction.

Write $\wh c_{\mathrm{pil}}$ for the Student weight average at $\wh W^{\mathrm{pil}}$ before scale adjustment, and let
$\wh c_{\mathrm{fixed}}=m^{-1}\sum_jw_{\gamma,\nu}\{(\wh Y_j-\wh x_j^\mathsf T\wh W^{\mathrm{pil}})/\wh a\}$.
Since $\wh a\ge1$ and $w_{\gamma,\nu}$ decreases in $|r|$, exact IRLS updates initialized at $\wh W^{\mathrm{pil}}$ on the scaled inputs give
\[
 \wh c_{\mathrm{t,raw}}\ge\wh c_{\mathrm{fixed}}\ge\wh c_{\mathrm{pil}}.
\]
This property concerns the fitted weight average. It does not imply a monotone change in FDP or improved accuracy relative to the true null proportion.

\section{Data-generating models and comparison procedures}
\label{app:simulation-protocol}

This appendix specifies all simulation settings so that it can be read independently of Section~\ref{sec:numerical-studies}.
E1 compares factor estimators with unbounded (LS), bounded non-redescending (LAD and Huber), and redescending (DPFA-n and Tukey) scores under random and aligned non-null signals.
E2 compares testing denominators as signal separation increases.
E3 examines weak signals that do not satisfy the strong separation condition of Section~\ref{sec:consistency-fdr}, together with sensitivity to $\gamma$.
E4 compares complete procedures when the loadings and residual scales are estimated from individual-level data.
E1--E3 are component comparisons: the methods use the same $(Y,X)$, computed with the true loadings and residual scales, and differ only in the factor estimator or the testing denominator.
The experiments use $K=3$ factors, tuning parameter $\gamma=1$ unless varied in E3, and testing levels $q=.10$ (main results) and $q=.05$ (Appendix~\ref{app:e4-q05}).
Each main condition uses 1000 matched replicates; the supplementary comparisons with MOUTHWASH and official FarmTest use 100 matched replicates per condition.
Write $\pi_1=m_1/m=1-\pi_{0m}$ for the non-null proportion and $\pi_s,\pi_w$ for the proportions of strong and weak signals among all $m$ hypotheses.
The absolute standardized signal magnitude $|\delta_j|$ of a non-null hypothesis is denoted by $d$ in E1, $d_m$ in E2, and $d_s$ or $d_w$ for strong or weak signals in E3.
Allocation refers to all non-null signals in E1, E2, and E4, and to weak signals in E3.
Random signs are independent and equiprobable; aligned signs follow $\operatorname{sign}(x_{j1})$ when $x_{j1}\ne0$ and retain their random values otherwise.

\subsection{Experiments with known loadings and residual scales}

For E1--E3, we generate $x_j=g_j/\|g_j\|_2$ from independent $g_j\sim N_K(0,I_K)$, so each loading row has norm 1.
The loadings and signal allocations are generated once and held fixed, whereas the errors are regenerated in each replicate.
Signal supports are determined by ranking independent uniform random variables and selecting the prescribed number of non-null hypotheses; strong- and weak-signal supports are disjoint.
Supports are selected independently of the loadings, and alignment is introduced only through the signs.
Comparisons across different values of $m$ use the first $m$ entries of common sequences of loadings, uniform priorities for support selection, and random signs; the priorities are ranked within each such subset.
The number of signals corresponding to a proportion $\pi$ is $\lfloor m\pi\rfloor$.

These experiments use $Y=XW^\star+\delta+\varepsilon$, with $X=(x_1,\ldots,x_m)^\mathsf T$, independent standard normal errors $\varepsilon\sim N_m(0,I_m)$, and the fixed factor realization $W^\star=(1,0,0)^\mathsf T$.
For a non-null hypothesis, $\delta_j$ equals its prescribed magnitude times its signal sign; for a null hypothesis, $\delta_j=0$.
The experimental conditions are as follows.
\begin{description}[style=nextline]
 \item[E1: Factor estimation under non-null contamination.]
 We set $m=2000$, $\pi_1=.1,.3$, and $d=2,4,6$.
 Crossing these settings with random and aligned signs gives 12 conditions.
 LS, LAD, Huber and Tukey regression, and DPFA-n use denominator $m$; DPFA-n+ applies the corrected density power denominator to the same DPFA-n estimates.
 \item[E2: Denominator estimation with increasing separation.]
 We set $m=500,2000,8000$, $\pi_1=.1,.3$, and $d_m=\sqrt{1.6\log m}$, with both sign allocations, giving 12 conditions.
 The magnitude $d_m$ increases slowly with $m$, so that condition~(iii) of Assumption~\ref{assump:strong-dense} holds asymptotically while the signals remain moderate.
 The three denominators are $m$, Storey+ (St+), and the corrected density power denominator, applied to the same DPFA-n factor estimates and $p$-values.
 We evaluate the accuracy of the normalized denominator $D/m$ relative to $\pi_{0m}$, together with FDR and power.
 \item[E3: Strong--weak mixtures.]
 We set $m=2000$, $\pi_s=.1$, and $d_s=6$, with aligned strong signals.
 Weak signals have $\pi_w=.1,.3$, $d_w=1,2$, and random or aligned signs, giving eight conditions.
 Weak signals with $d_w=1,2$ do not satisfy strong separation.
 The comparison of factor estimators (LS, LAD, Huber and Tukey regression, and DPFA-n) uses denominator $m$ and $\gamma=1$ for DPFA-n.
 The sensitivity comparison uses $\gamma=.5,1,2$ separately, with shared factor estimates and $p$-values for DPFA-n / $m$ and DPFA-n+ at each $\gamma$.
 An aligned strong-signal control has $\pi_s=.1$, $d_s=6$, and $\pi_w=0$.
 Error vectors and strong-signal supports are shared across values of $\gamma$, denominators, and weak-signal conditions, including the control.
\end{description}

\subsection{Individual-level models for E4}
\label{app:e4-design}

For $i=1,\ldots,n$ and $j=1,\ldots,m$, we generate
\begin{equation}
 \begin{gathered}
 V_{ij}=\theta_j+b_j^\mathsf T f_i+u_{ij},\qquad
 u_{ij}=s_j\epsilon_{ij},\qquad
 b_j=a_jb_j^\circ,\\
 f_i\sim N_3(0,I_3),\qquad \epsilon_{ij}\sim N(0,1).
 \end{gathered}
 \label{eq:e4-individual-design}
\end{equation}
The factors and errors are mutually independent, individuals are independent, and the errors are independent across variables.
We use $m=1000$, $n=100,200,500$, independent $a_j\sim\operatorname{Unif}(.6,.9)$, and residual standard deviations $s_j$ following the repeating sequence $.7,1,1.4$.
The unit vector $b_j^\circ$ determines the loading direction, while $a_j$ determines the loading magnitude independently of $s_j$.
The standardized loadings in the test-statistic model are $x_j=a_jb_j^\circ/s_j$, so $\operatorname{sign}(x_{j1})=\operatorname{sign}(b^\circ_{j1})$.

The loading directions are $b_j^\circ=g_j/\|g_j\|_2$.
A uniformly random partition of the variables defines sets $\mathcal A,\mathcal B$ with
$|\mathcal A|=m/2$, $|\mathcal B|=m/4$, and $|\mathcal A\cap\mathcal B|=m/8$.
Independently generated signs $\zeta_{2j},\zeta_{3j}$ take values $-1$ and $1$ with equal probability. We set
\begin{equation}
 g_j=\bigl(I(j\in\mathcal A),\,
       \zeta_{2j}I(j\in\mathcal B),\,.2\zeta_{3j}\bigr)^\mathsf T.
 \label{eq:e4-loading-directions}
\end{equation}
Thus, the first factor has positive loadings on $\mathcal A$, the second has loadings of both signs on $\mathcal B$, and the third acts on every variable.
Outside $\mathcal A\cup\mathcal B$, only the third factor acts.

The non-null support consists of 100 variables sampled uniformly without replacement, independently of the loadings and groups, so $\pi_1=.1$.
We set $\theta_j=0$ under the null and $\theta_j=.16s_j\xi_j$ under the alternative.
For random allocation, $\xi_j$ are independent equiprobable signs.
For aligned allocation, $\xi_j=\operatorname{sign}(x_{j1})$ if $x_{j1}\ne0$; otherwise, the sign from the random allocation is retained.
This convention preserves the same non-null support and effect magnitudes in both allocations.
Loadings, supports, and signal signs are drawn once; these quantities and the residual scales are held fixed across replicates and sample sizes.
For each $n$, the factors and errors are shared across signal allocations and methods within a replicate, and regenerated independently between replicates; hence the factor realization $W^\star=\sqrt n\,\overline f$ changes across replicates.
The two allocations and three sample sizes give six conditions.
Since $|\theta_j|/s_j=.16$ is fixed, the standardized non-null magnitude is $.16\sqrt n$, about 1.6, 2.3, and 3.6 at $n=100,200,500$.

\subsection{Component comparisons and comparisons of complete procedures}

Further details of the comparison methods are given in the cited references.
The simulation code, including our comparator implementations, is available from the author upon request.

\paragraph{Factor estimators and $p$-values.}
The factor-estimator comparisons in E1 and E3 apply LS, LAD, Huber and Tukey regression, and DPFA-n to the same $(Y,X)$, using the common denominator $m$.
LS minimizes the sum of squared residuals.
LAD fits median regression through the origin to all $m$ test statistics using \texttt{quantreg} 6.1 (\texttt{rq.fit}, \texttt{tau=0.5, method="br"}).
Huber regression uses residual scale 1, clipping constant 1.345, and LS initialization.
Its unconstrained IRLS updates stop when the norm of the coefficient change, divided by the larger of 1 and the updated coefficient norm, is at most $10^{-10}$, with a limit of 200 iterations.
All three methods use two-sided normal residual $p$-values.
Our LAD comparison uses all statistics; the procedure of \citet{fanHanGu2012} fits LAD to the 90\% with the smallest absolute values.

DPFA-n applies Definition~\ref{def:proposed-procedure} with the standard normal working density: it iteratively increases $Q_{\gamma,\phi,m}$ in~\eqref{eq:normalized-objective} by unconstrained IRLS (Algorithm~\ref{alg:mm-irls}), computes two-sided normal residual $p$-values, and uses the denominators below.
Its single Huber initial estimate uses \texttt{MASS::rlm} with \texttt{method="M"}, \texttt{init="ls"}, \texttt{k=1.345}, \texttt{scale.est="MAD"}, \texttt{acc=1e-4}, and \texttt{maxit=50}.
The DPFA iterations use a tolerance of $10^{-10}$ for relative changes in the criterion and a maximum of 200 iterations.
Appendix~\ref{app:computation} gives the IRLS weights, least squares solver, and finite-precision checks.

Tukey regression uses the bisquare score with residual scale 1 and tuning constants $4.685$ and $2.521523\ldots$, displayed as 4.685 and 2.522.
The smaller constant matches the asymptotic efficiency of DPFA-n at $\gamma=1$ under normal errors and fixed residual scale; $4.685$ gives approximately 95\% efficiency.
Its unconstrained IRLS uses the same MAD--Huber initialization as DPFA-n and the coefficient-update stopping rule above.
In E1 and E3, the resulting residuals give two-sided normal $p$-values.
The factor-estimator comparisons in E1 and E3 use the smaller constant; Figures~\ref{fig:first-e3-gamma} and~\ref{fig:first-e3-gamma-pw10} include both constants in E3. For these sensitivity plots, Tukey settings are placed at the DPFA-n values of $\gamma$ with the same asymptotic relative efficiency under normal errors and fixed residual scale: $\gamma=1$ for constant $2.522$ and $\gamma\simeq .225$ for constant $4.685$.

\paragraph{PCA estimation and DPFA-t.}
For E4, let $\overline V_j=n^{-1}\sum_i V_{ij}$, $\mathcal V_c=(V_{ij}-\overline V_j)\in\mathbb R^{n\times m}$, and let $U_K\in\mathbb R^{n\times K}$ contain its first $K=3$ left singular vectors.
The PCA estimates and the resulting standardized quantities are
\[
 \begin{aligned}
 \widehat B&=\mathcal V_c^\mathsf T U_K/\sqrt n,&
 \widehat s_j^2&=\max\left\{
 \frac{\|(I_n-U_KU_K^\mathsf T)\mathcal V_{c,\cdot j}\|_2^2}{n-K-1},.05\right\},\\
 \widehat Y_j&=\frac{\sqrt n\,\overline V_j}{\widehat s_j},&
 \widehat x_j&=\frac{\widehat b_j}{\widehat s_j}.
 \end{aligned}
\]
Here $\mathcal V_{c,\cdot j}$ is column $j$ of $\mathcal V_c$, $\widehat b_j^\mathsf T$ is row $j$ of $\widehat B$, and $\widehat s_j^2=\wh A_{jj}$ in~\eqref{eq:pca-residual-scale} with $A_{\min}=.05$.
LS, LAD, Huber and Tukey regression, DPFA-n, and DPFA-t share these quantities.
Activation of the variance floor is recorded.

DPFA-t uses a Student $t$ working density with $\nu=n-K-1$ degrees of freedom.
A preliminary Student fit starts from the same Huber estimate as DPFA-n and produces $\widehat W^{\mathrm{pil}}$.
We compute
\[
 \widehat a=\left(1+\frac{\|\widehat W^{\mathrm{pil}}\|_2^2}{n}\right)^{1/2},
\]
hold it fixed, and refit by IRLS on $(\widehat Y/\widehat a,\widehat X/\widehat a)$ from $\widehat W^{\mathrm{pil}}$; we denote the result by $\widehat W^{\mathrm t}$.
The pilot and refit use the same stopping tolerance and iteration limit as DPFA-n.
The final residuals $r_j=(\widehat Y_j-\widehat x_j^\mathsf T\widehat W^{\mathrm t})/\widehat a$ determine both the Student density power weights and the $p$-values $2\{1-F_\nu(|r_j|)\}$, where $F_\nu$ is the Student distribution function.

\paragraph{Calibration across factor estimators.}
\label{app:e4-common-calibration-protocol}
The calibration comparison uses the same E4 datasets and the PCA quantities defined above.

For each LS, LAD, Huber, or Tukey fit, we substitute its factor estimate for the pilot in~\eqref{eq:dpfa-loading-scale}.
We hold the resulting scale fixed and refit the same estimator to the response and loadings divided by that scale.
The LS and LAD coefficient estimates are invariant to this common rescaling.
Huber refitting uses residual scale 1, clipping constant 1.345, and LS initialization; Tukey refitting retains its tuning constant and starts from its own pilot estimate.
We compare two-sided normal probabilities for the original residuals with Student probabilities with $n-K-1$ degrees of freedom for the scaled residuals after refitting.

For density power estimation, the pair is DPFA-n / $m$ and DPFA-t / $m$, which also changes the working null density used for estimation from normal to Student.
All six settings, including the two Tukey constants, use denominator $m$.
Their paired comparisons measure the combined effects of scale adjustment, refitting, and Student tail probabilities, together with the change in working null density for DPFA.
Appendix~\ref{app:e4-student-calibration} separates these components for DPFA-t.

\paragraph{Testing denominators.}
For either choice of working null density $f_0$, write $\widehat c_{\mathrm{raw}}$ for the raw estimate within this subsection, omitting the tuning and density subscripts. Then
\[
 \begin{aligned}
 J_{\gamma,0}&=\int_{\mathbb R}f_0(r)^{1+\gamma}\,dr,&
 w_{\gamma,0}(r)&=\frac{f_0(r)^\gamma}{J_{\gamma,0}},\\
 M_{\gamma,0}&=\sup_r w_{\gamma,0}(r),&
 \widehat c_{\mathrm{raw}}&=\frac1m\sum_{j=1}^m w_{\gamma,0}(r_j).
 \end{aligned}
\]
The three denominators are
\[
 \begin{aligned}
 D_{\mathrm{fixed}}&=m,\qquad
 D_{\mathrm{DPFA}}=m\widehat c_{\mathrm{raw}}+M_{\gamma,0},\\
 D_{\mathrm{St}}^{+}&=
 \frac{1+\sum_{j=1}^m I(P_j>\lambda)}{1-\lambda},\qquad\lambda=.5.
 \end{aligned}
\]
These give the labels DPFA-n / $m$, DPFA-n+, and DPFA-n / St+, respectively, and the analogous DPFA-t labels; $D_{\mathrm{DPFA}}$ is the corrected denominator $\wh m_0^+$ in~\eqref{eq:safe-null-count}, and $D_{\mathrm{St}}^{+}$ is~\eqref{eq:storey-corrected-denominator} with $\lambda=.5$.
For $f_0=\phi$, $w_{\gamma,\phi}(r)=\sqrt{1+\gamma}\exp(-\gamma r^2/2)$ and $M_{\gamma,\phi}=\sqrt{1+\gamma}$; Student weights are given in~\eqref{eq:t-dpd-weight}.
St+ is computed separately from each procedure's $p$-values.
Given $D$, the step-up rule~\eqref{eq:general-stepup} chooses $\wh r(D)=\max\{r:P_{(r)}\le qr/D\}$ and rejects all $P_j\le P_{(\wh r)}$; the rejection set is empty when no rank satisfies the inequality.

\paragraph{Complete comparison procedures.}
External comparisons use the same individual-level data and include ordinary two-sided one-sample $t$-tests with BH and BY, FAMT, AdaFAT, and FARM-H.
The unadjusted tests use the ordinary sample standard deviations and $t_{n-1}$ probabilities; BY applies the harmonic correction to the BH critical values.

Our mean-testing implementation of FAMT~\citep{friguetEtAl2009,causeurEtAl2011FAMT} reuses the Gaussian factor-analysis EM routine, null proportion estimator, and adaptive step-up rule from FAMT 2.6.
We set $K=3$ and the EM tolerance to $.001$.
Our implementation reconstructs factor scores from uncentered candidate-null observations standardized by ordinary sample standard deviations, using the returned loadings and degrees-of-freedom-adjusted residual variances.
Two EM fits to the original observations use candidate nulls selected first by raw and then by adjusted $p$-values above $.05$.
At each stage, two-sided $t_{n-1}$ tests use the adjusted means and actual sample standard deviations of the adjusted observations.
The package's null proportion estimator uses a spline with three degrees of freedom on a threshold grid from 0 to $.9$ in steps of $.05$, evaluates it at $.9$, and truncates the result to $[0,1]$.
Its adaptive step-up rule uses this estimate times $m$, without an additional $+1$ correction.

AdaFAT~\citep{duWu2020} iteratively estimates the factor realization by least squares with an intercept over candidate nulls, recomputes normal $p$-values, and removes rejected hypotheses until the rejection set stabilizes.
Our implementation uses centered-data PCA, residual sums of squares divided by $n$, and an uncorrected Storey denominator with threshold $.5$.
We supply $K=3$ in place of the original information-criterion selection.
The initial candidate set comprises nonrejections from the same Storey rule applied to normal $p$-values for sample means divided by their ordinary standard errors.
Undefined regressions or residual variances are recorded as computational failures.

Our independent implementation of FARM-H~\citep{fanEtAl2019} uses Huber estimates of means, second moments, and cross-products, and extracts loadings from the resulting robust covariance estimate.
Huber regression through the origin of the arithmetic mean vector on the loadings estimates the common contribution. Subtracting it from the robust means, multiplying by $\sqrt n$, and dividing by the estimated residual standard deviations gives the test statistics.
Tuning follows the theoretical rates, using empirical standard deviations and fixed proportionality coefficient 2 in place of the original cross-validation procedure.
Second moments are constrained to give nonnegative residual variance estimates; zero variances are treated as undefined.
We use normal $p$-values with denominators $m$ and St+ at $\lambda=.5$, labeled FARM-H / $m$ and FARM-H / St+.
The latter adds the $+1$ correction to the original FARM-H Storey denominator.
Official FarmTest uses its own covariance estimation and tuning rules.

\paragraph{Public-package supplementary comparisons.}
The supplementary comparisons with MOUTHWASH and official FarmTest use 100 matched datasets under each of the two signal allocations at $n=200$, with $K=3$ and $|\theta_j|/s_j=.16$.
All six procedures in Table~\ref{tab:e4-official} use these same 100 datasets.
MOUTHWASH~\citep{gerardStephens2020} is fitted using \texttt{vicar} 0.1-11 (\href{https://github.com/dcgerard/vicar/tree/f7a8f4ee8a5492338369bdef57f424b22b1c5a6a}{revision \texttt{f7a8f4e}}) to the uncentered observations, with an intercept-only design and $K=3$.
We retain the default normal likelihood, zero-centered normal-mixture effect distribution, moderated residual variances, estimated variance multiplier, and null mixing-weight penalty of 10.
The package's posterior $q$-values, obtained by averaging ordered local false discovery rates, determine rejections at level $q$.
The comparison uses the default prior grid.\footnote{The default prior-grid implementation in this package version is not equivariant to a common rescaling of the observations. We use the units specified in~\eqref{eq:e4-individual-design}.}
Official FarmTest 2.2.0~\citep{boseEtAl2021} uses two-sided tests with normal $p$-values; we reject hypotheses whose package-adjusted $p$-values are at most $q$.

\subsection{Evaluation measures, replicates, and computational diagnostics}
\label{app:simulation-measures}

Let $\mathcal H_0$ and $\mathcal H_1$ be the true null and non-null sets, with $m_0=|\mathcal H_0|$ and $m_1=|\mathcal H_1|$.
For the rejection set $\mathcal R$ in each replicate, FDP is $|\mathcal R\cap\mathcal H_0|/\max(|\mathcal R|,1)$ and the non-null discovery proportion is $|\mathcal R\cap\mathcal H_1|/m_1$.
FDR and power are estimated by their averages across replicates.
Weak-signal power averages $|\mathcal R\cap\mathcal H_w|/|\mathcal H_w|$, where $\mathcal H_w$ is the weak-signal set.
For the common component, we compute
\[
 \operatorname{err}_{\mathrm{CC}}=\left[\frac1m\sum_{j=1}^m
 \left\{\frac{\widehat b_j^\mathsf T\widehat W-b_j^\mathsf T W^\star}{s_j}\right\}^2\right]^{1/2}
\]
in each replicate, using the true residual standard deviations $s_j$ as evaluation units.
With known loadings and residual scales, this reduces to $m^{-1/2}\|X(\widehat W-W^\star)\|_2$.
In E4, the true factor realization for evaluation is $W^\star=\sqrt n\,\overline f$.
CC RMSE is the average of $\operatorname{err}_{\mathrm{CC}}$ across replicates.
We also record rejection counts, raw null proportion estimates, corrected normalized denominators, and the null lower-tail frequency
\[
 \widehat H_0(t)=\frac1{m_0}\sum_{j\in\mathcal H_0}I(P_j\le t),
\]
particularly at $t=.01$, whose uniform reference value is $.01$.
Normalizing by $m$ instead gives $\wh H_{0,m}(t)=\pi_{0m}\wh H_0(t)$, as in Appendix~\ref{app:same-data-fdr-proof}.

All methods are compared on matched datasets. Unless otherwise specified, the MCSE of a mean over $N$ valid replicates is the sample standard deviation divided by $\sqrt N$; the same formula is applied to within-replicate paired differences.
True loadings and residual scales are supplied only in E1--E3; true factor realizations and null sets are used only for evaluation.
For E2 denominator estimation, we compute
$\operatorname{RMSE}=\{N^{-1}\sum_b e_b^2\}^{1/2}$ from $e_b=D_b/m-\pi_{0m}$ in replicate $b$.
Its MCSE is approximated by the delta-method expression $\widehat{\operatorname{sd}}(e_b^2)/(2\sqrt{N}\,\operatorname{RMSE})$.
Bias is $N^{-1}\sum_b e_b$, and SD is the sample standard deviation of $D_b/m$ across replicates.
Computational failures and nonconvergence are recorded separately.
In E4, failed evaluations are recorded as missing, while a valid calculation with no rejections has FDP and power equal to zero.
In the main comparison, all 1000 replicates per condition returned finite evaluations for every method, and all factor fits with an available convergence indicator converged.
FAMT returned finite results without warnings for all 6000 datasets; the reused EM routine provides neither a separate convergence indicator nor iteration counts.
The official FarmTest package returned finite evaluations without warnings for all 200 datasets in the supplementary comparison; its public output provides no convergence indicator, so computational diagnostics record finite output and running time.
MOUTHWASH returned finite results without warnings for all 200 datasets in the supplementary comparison; its public output provides neither a convergence indicator nor iteration counts.
We also record iteration counts, warnings, coefficient norms, the rank and condition number of the weighted design matrix, and activation of the PCA variance floor.
FDP exceedance probabilities are estimated by the fraction of replicates exceeding the specified threshold, including FDP equal to zero when there are no rejections.
For an estimated exceedance probability $\wh p$ based on $N$ valid replicates, the binomial plug-in MCSE is $\{\wh p(1-\wh p)/N\}^{1/2}$.
For an upper quantile at probability $p$, we use the smallest observed value whose empirical distribution function is at least $p$.

Figure intervals show estimates $\pm1.96$ MCSE; E4 FDR and power intervals are clipped to $[0,1]$.

\section{Detailed numerical results}
\label{app:additional-results}

This appendix provides detailed numerical results supporting Section~\ref{sec:numerical-studies}.
Appendix~\ref{app:simulation-protocol} defines the models, methods, and measures.
Unless stated otherwise, $K=3$, $\gamma=1$, $q=.10$, and each condition has 1000 matched replicates; parentheses in tables contain MCSEs.

\subsection{E1--E3 with known loadings and residual scales}
\label{app:e2-evidence}
\label{app:e3-evidence}
\label{app:e3-gamma}

\paragraph{Factor estimation and denominators.}
In E1 with aligned signals, $\pi_1=.3$, and $d=4$, the CC RMSEs of LS, LAD, Huber regression, DPFA-n, and Tukey regression with constant $2.522$ were $1.0611$, $.5194$, $.6642$, $.0628$, and $.0570$, compared with $.0554$--$.0828$ under random allocation (Figure~\ref{fig:first-e1}).

Table~\ref{tab:first-e2-denominator} reports the bias, SD, and RMSE of $D/m$ relative to $\pi_{0m}$, together with FDR and power, for all E2 conditions and the three denominators.
Table~\ref{tab:first-e2-main} presents the $m=2000$ subset.
The density power denominator generally had a smaller RMSE than St+; at $\pi_1=.3$ and $m=8000$, their RMSEs were nearly equal, ranging from $.0093$ to $.0096$.
The highest estimated FDR in E2, $.1054$ (MCSE $.0009$), occurred for DPFA-n / St+ under aligned allocation at $\pi_1=.3$ and $m=500$.

\begin{table}[!htbp]
\centering
\small
\setlength{\tabcolsep}{2pt}
\caption{Denominator estimation and testing in E2 at $m=500,2000,8000$, $\pi_1=.1,.3$, and $q=.10$. Bias, SD, and RMSE summarize $D/m-\pi_{0m}$; parentheses give MCSEs for Bias, RMSE, FDR, and power. For the fixed denominator $m$, SD and RMSE are omitted. All procedures share DPFA-n estimates and $p$-values.}
\label{tab:first-e2-denominator}
\begin{tabular}{@{}llrrrrr@{}}
\toprule
\multicolumn{1}{l}{Allocation} & \multicolumn{1}{c}{Procedure} &
\multicolumn{1}{c}{Bias} & \multicolumn{1}{c}{SD} &
\multicolumn{1}{c}{RMSE} & \multicolumn{1}{c}{FDR} &
\multicolumn{1}{c}{Power} \\
\midrule
\multicolumn{7}{@{}l}{\textit{$\pi_1=\mathit{.1},\;m=\mathit{500}$}} \\
\hspace{.6em}Random & DPFA-n / $m$ & .1000 & - & - & .0940 (.0016) & .6836 (.0024) \\
 & DPFA-n / St+ & .0137 (.0013) & .0426 & .0447 (.0010) & .1028 (.0016) & .6979 (.0024) \\
 & DPFA-n+ & .0143 (.0005) & .0168 & .0220 (.0004) & .1026 (.0016) & .6982 (.0024) \\
\hspace{.6em}Aligned & DPFA-n / $m$ & .1000 & - & - & .0942 (.0016) & .6757 (.0027) \\
 & DPFA-n / St+ & .0141 (.0013) & .0426 & .0449 (.0010) & .1031 (.0016) & .6903 (.0026) \\
 & DPFA-n+ & .0144 (.0005) & .0168 & .0221 (.0004) & .1030 (.0016) & .6904 (.0026) \\
\midrule
\multicolumn{7}{@{}l}{\textit{$\pi_1=\mathit{.1},\;m=\mathit{2000}$}} \\
\hspace{.6em}Random & DPFA-n / $m$ & .1000 & - & - & .0913 (.0007) & .8076 (.0010) \\
 & DPFA-n / St+ & .0038 (.0007) & .0214 & .0218 (.0005) & .1009 (.0007) & .8191 (.0009) \\
 & DPFA-n+ & .0063 (.0003) & .0083 & .0104 (.0002) & .1006 (.0007) & .8189 (.0010) \\
\hspace{.6em}Aligned & DPFA-n / $m$ & .1000 & - & - & .0913 (.0007) & .8033 (.0011) \\
 & DPFA-n / St+ & .0036 (.0007) & .0216 & .0219 (.0005) & .1010 (.0007) & .8151 (.0010) \\
 & DPFA-n+ & .0064 (.0003) & .0083 & .0105 (.0002) & .1008 (.0007) & .8147 (.0010) \\
\midrule
\multicolumn{7}{@{}l}{\textit{$\pi_1=\mathit{.1},\;m=\mathit{8000}$}} \\
\hspace{.6em}Random & DPFA-n / $m$ & .1000 & - & - & .0904 (.0003) & .8858 (.0004) \\
 & DPFA-n / St+ & .0007 (.0003) & .0109 & .0109 (.0003) & .1007 (.0004) & .8939 (.0004) \\
 & DPFA-n+ & .0030 (.0001) & .0042 & .0052 (.0001) & .1004 (.0004) & .8937 (.0004) \\
\hspace{.6em}Aligned & DPFA-n / $m$ & .1000 & - & - & .0905 (.0003) & .8839 (.0004) \\
 & DPFA-n / St+ & .0006 (.0003) & .0109 & .0109 (.0003) & .1006 (.0004) & .8921 (.0004) \\
 & DPFA-n+ & .0030 (.0001) & .0043 & .0052 (.0001) & .1003 (.0004) & .8919 (.0004) \\
\midrule
\multicolumn{7}{@{}l}{\textit{$\pi_1=\mathit{.3},\;m=\mathit{500}$}} \\
\hspace{.6em}Random & DPFA-n / $m$ & .3000 & - & - & .0725 (.0007) & .8202 (.0011) \\
 & DPFA-n / St+ & .0177 (.0012) & .0381 & .0420 (.0009) & .1008 (.0009) & .8596 (.0010) \\
 & DPFA-n+ & .0318 (.0005) & .0152 & .0353 (.0005) & .0985 (.0008) & .8575 (.0010) \\
\hspace{.6em}Aligned & DPFA-n / $m$ & .3000 & - & - & .0764 (.0008) & .7903 (.0016) \\
 & DPFA-n / St+ & .0157 (.0012) & .0370 & .0401 (.0009) & .1054 (.0009) & .8340 (.0014) \\
 & DPFA-n+ & .0339 (.0005) & .0153 & .0372 (.0005) & .1027 (.0009) & .8305 (.0015) \\
\midrule
\multicolumn{7}{@{}l}{\textit{$\pi_1=\mathit{.3},\;m=\mathit{2000}$}} \\
\hspace{.6em}Random & DPFA-n / $m$ & .3000 & - & - & .0704 (.0003) & .9032 (.0004) \\
 & DPFA-n / St+ & .0050 (.0006) & .0194 & .0200 (.0004) & .0999 (.0004) & .9293 (.0004) \\
 & DPFA-n+ & .0159 (.0002) & .0075 & .0176 (.0002) & .0984 (.0004) & .9283 (.0004) \\
\hspace{.6em}Aligned & DPFA-n / $m$ & .3000 & - & - & .0716 (.0003) & .8907 (.0005) \\
 & DPFA-n / St+ & .0036 (.0006) & .0193 & .0196 (.0004) & .1012 (.0004) & .9190 (.0004) \\
 & DPFA-n+ & .0167 (.0002) & .0075 & .0184 (.0002) & .0993 (.0004) & .9175 (.0004) \\
\midrule
\multicolumn{7}{@{}l}{\textit{$\pi_1=\mathit{.3},\;m=\mathit{8000}$}} \\
\hspace{.6em}Random & DPFA-n / $m$ & .3000 & - & - & .0701 (.0002) & .9483 (.0002) \\
 & DPFA-n / St+ & .0013 (.0003) & .0094 & .0095 (.0002) & .0999 (.0002) & .9635 (.0001) \\
 & DPFA-n+ & .0086 (.0001) & .0037 & .0093 (.0001) & .0989 (.0002) & .9630 (.0001) \\
\hspace{.6em}Aligned & DPFA-n / $m$ & .3000 & - & - & .0705 (.0002) & .9440 (.0002) \\
 & DPFA-n / St+ & .0008 (.0003) & .0096 & .0096 (.0002) & .1004 (.0002) & .9603 (.0001) \\
 & DPFA-n+ & .0089 (.0001) & .0037 & .0096 (.0001) & .0992 (.0002) & .9598 (.0001) \\
\bottomrule
\end{tabular}
\end{table}

\paragraph{Weak-signal contamination.}
For aligned weak signals with $\pi_w=.3$ and $d_w=2$ (Figure~\ref{fig:first-e3}), the CC RMSEs of LS, LAD, Huber regression, DPFA-n, and Tukey regression with constant $2.522$ were $1.0331$, $.6550$, $.7153$, $.3686$, and $.3527$; under random allocation, they were $.5388$, $.1863$, $.2209$, $.0815$, and $.0843$.
In this subsection, write $\wh c_{\mathrm{raw}}=\wh c_{\gamma,\phi,\mathrm{raw}}$.
Table~\ref{tab:first-e3-diagnostics} reports the raw estimate, the normalized corrected denominator $D/m=\wh c_{\mathrm{raw}}+\sqrt{1+\gamma}/m$, and $\wh H_0(.01)$ at $\pi_w=.3$ and in the strong-signal control ($\pi_w=0$).
With aligned weak signals, $\wh H_0(.01)$ exceeded its uniform reference $.01$ for every $\gamma$ ($.0128$--$.0186$), whereas it was $.0100$--$.0104$ with random weak signals and in the control.

\begin{table}[!htbp]
\centering
\caption{DPFA-n+ diagnostics in E3 for $\pi_w=.3$, $d_w=1,2$, and $\gamma=.5,1,2$, with random or aligned weak signals. The final block is the strong-signal control ($\pi_w=0$); the true null proportion is $.6$ with weak signals and $.9$ in the control. Entries are replicate means (MCSE).}\label{tab:first-e3-diagnostics}
\smallskip
\small
\begin{tabular}{rrrrr}
\toprule
\multicolumn{1}{l}{$\gamma$} & \multicolumn{1}{c}{CC RMSE} &
\multicolumn{1}{c}{$\widehat c_{\mathrm{raw}}$} &
\multicolumn{1}{c}{$D/m$} & \multicolumn{1}{c}{$\widehat H_0(.01)$} \\
\midrule
\multicolumn{5}{@{}l}{\textit{$d_w=1$, random weak signals}} \\
.5 & .0509 (.0007) & .8546 (.0002) & .8552 (.0002) & .0101 (.0001) \\
1 & .0595 (.0008) & .8343 (.0003) & .8350 (.0003) & .0102 (.0001) \\
2 & .0768 (.0010) & .8164 (.0004) & .8173 (.0004) & .0103 (.0001) \\
\addlinespace
\multicolumn{5}{@{}l}{\textit{$d_w=1$, aligned weak signals}} \\
.5 & .2727 (.0009) & .8640 (.0002) & .8646 (.0002) & .0130 (.0001) \\
1 & .2641 (.0011) & .8468 (.0003) & .8475 (.0003) & .0129 (.0001) \\
2 & .2593 (.0014) & .8310 (.0004) & .8318 (.0004) & .0128 (.0001) \\
\addlinespace
\multicolumn{5}{@{}l}{\textit{$d_w=2$, random weak signals}} \\
.5 & .0724 (.0009) & .7548 (.0002) & .7554 (.0002) & .0101 (.0001) \\
1 & .0815 (.0011) & .7113 (.0003) & .7120 (.0003) & .0102 (.0001) \\
2 & .0998 (.0013) & .6808 (.0004) & .6816 (.0004) & .0104 (.0001) \\
\addlinespace
\multicolumn{5}{@{}l}{\textit{$d_w=2$, aligned weak signals}} \\
.5 & .4498 (.0011) & .7738 (.0002) & .7744 (.0002) & .0186 (.0001) \\
1 & .3686 (.0015) & .7275 (.0003) & .7282 (.0003) & .0157 (.0001) \\
2 & .2923 (.0020) & .6925 (.0004) & .6933 (.0004) & .0137 (.0001) \\
\addlinespace
\multicolumn{5}{@{}l}{\textit{Control: no weak signals ($\pi_w=0$)}} \\
.5 & .0411 (.0006) & .9004 (.0002) & .9011 (.0002) & .0100 (.0001) \\
1 & .0465 (.0006) & .9004 (.0003) & .9011 (.0003) & .0100 (.0001) \\
2 & .0583 (.0008) & .9009 (.0004) & .9018 (.0004) & .0101 (.0001) \\
\bottomrule
\end{tabular}
\end{table}

\begin{figure}[tbp]
 \centering
 \includegraphics[width=\linewidth]{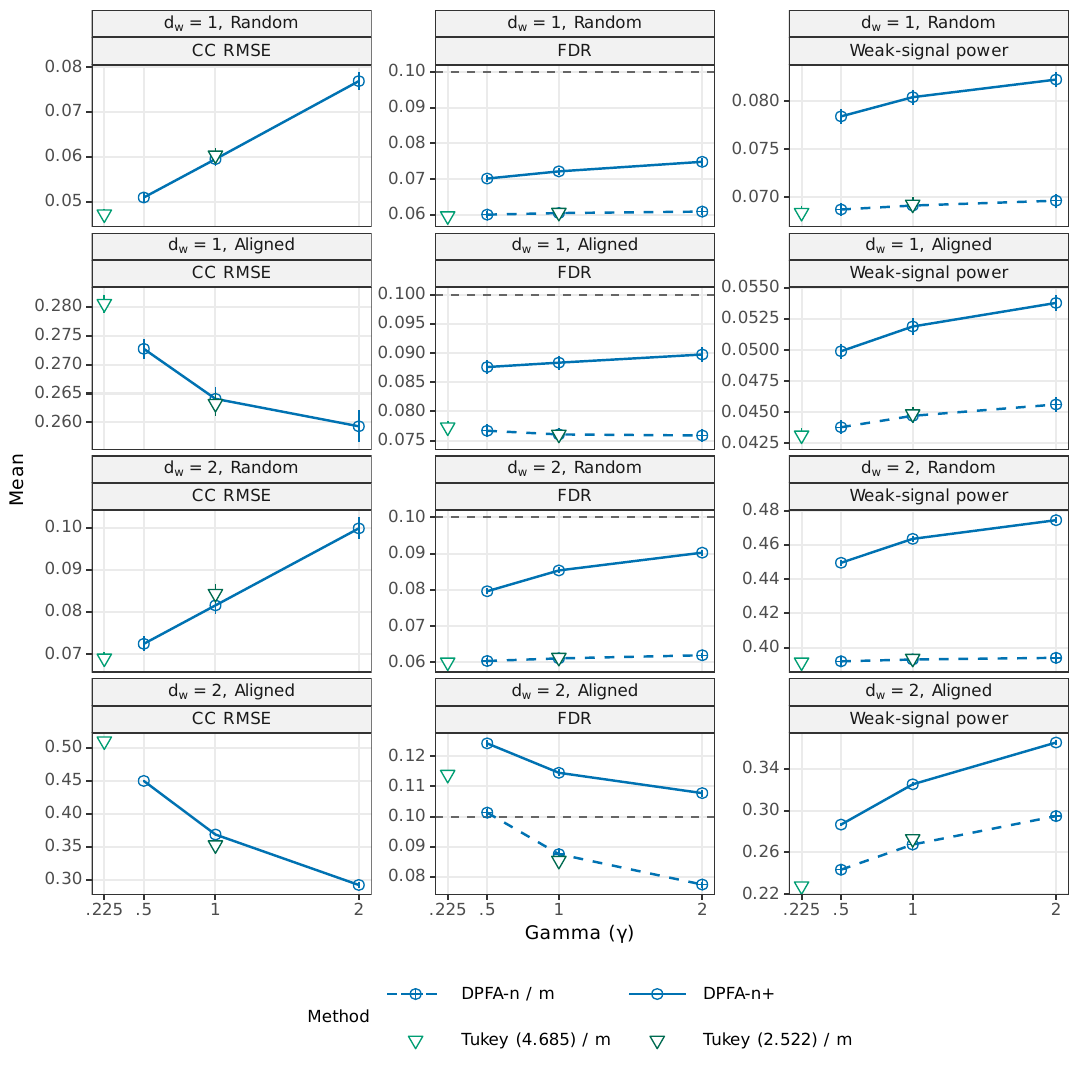}
 \caption{Tuning sensitivity and testing denominators in E3 at $\pi_w=.3$ and $q=.10$. Rows distinguish $d_w=1,2$ and random/aligned weak signals; columns show CC RMSE, FDR, and weak-signal power. DPFA-n uses $\gamma=.5,1,2$; Tukey constants $2.522$ and $4.685$ are placed at $\gamma=1$ and $\gamma\simeq .225$, respectively, by matching normal asymptotic relative efficiency at fixed residual scale. Tukey uses denominator $m$. DPFA-n / $m$ and DPFA-n+ share CC RMSE, plotted once with the DPFA-n+ style. Points and bars show means and $\pm1.96$ MCSE from matched datasets; horizontal dashed lines mark $q$.}
 \label{fig:first-e3-gamma}
\end{figure}

\begin{figure}[tbp]
 \centering
 \includegraphics[width=\linewidth]{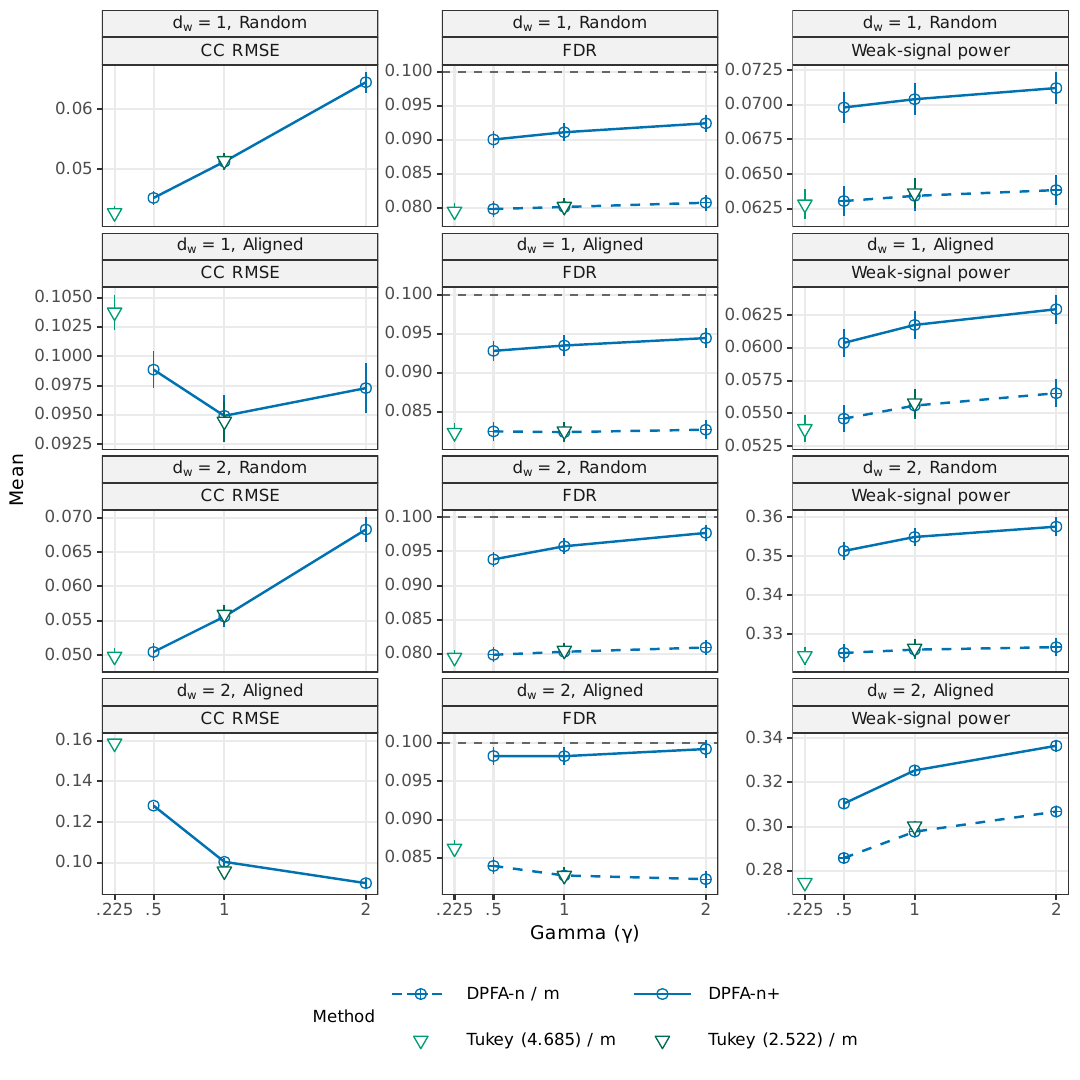}
 \caption{Tuning sensitivity and testing denominators in E3 at $\pi_w=.1$ and $q=.10$. The DPFA-n and Tukey settings and plotting conventions are as in Figure~\ref{fig:first-e3-gamma}.}
 \label{fig:first-e3-gamma-pw10}
\end{figure}

\paragraph{Sensitivity to $\gamma$.}
Figures~\ref{fig:first-e3-gamma} and~\ref{fig:first-e3-gamma-pw10} compare DPFA-n at $\gamma=.5,1,2$ with denominator $m$ or the corrected density power denominator, and Tukey regression with constants $2.522$ and $4.685$ and denominator $m$, at $\pi_w=.3$ and $.1$.
At $\pi_w=.3$, for aligned weak signals with $d_w=2$, increasing $\gamma$ from $.5$ to $2$ reduced the CC RMSE from $.4498$ to $.2923$ and the DPFA-n+ FDR from $.1243$ to $.1078$, and increased weak-signal power from $.2865$ to $.3652$.
With random weak signals and in the strong-signal control, CC RMSE instead increased with $\gamma$ (Table~\ref{tab:first-e3-diagnostics}).
Tukey with constant $2.522$ performed similarly to DPFA-n / $m$ at $\gamma=1$. Compared with constant $4.685$, it had lower CC RMSE and higher weak-signal power under aligned weak signals, whereas $4.685$ had lower CC RMSE under random weak signals.
For aligned weak signals with $\pi_w=.1$ and $d_w=2$, the DPFA-n+ FDRs were $.0983$, $.0983$, and $.0992$ at $\gamma=.5,1,2$, respectively, so the effect of $\gamma$ on calibration depends on the proportion and alignment of weak signals.

\subsection{E4: Testing at \texorpdfstring{$q=.05$}{q=.05}}
\label{app:e4-q05}

\begin{figure}[p]
 \centering
 \includegraphics[width=\linewidth]{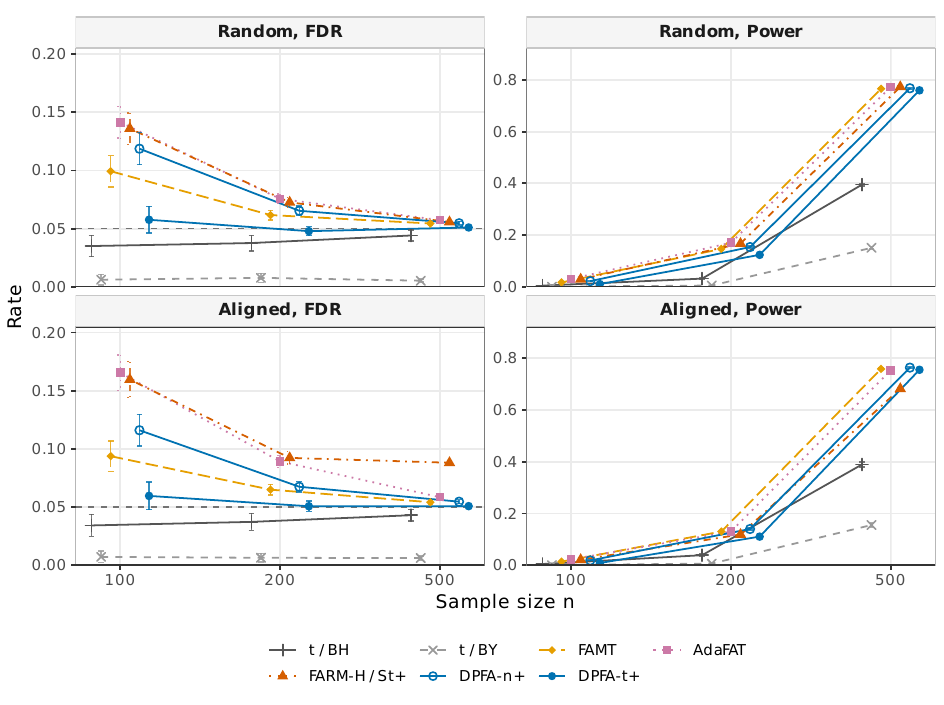}
 \caption{Complete procedures in E4 at $q=.05$. Rows distinguish random and aligned signals; columns show FDR and power against $n=100,200,500$. Procedures and plotting conventions are as in Figure~\ref{fig:first-e4}; dashed lines mark $q=.05$.}
 \label{fig:first-e4-q05}
\end{figure}

Figure~\ref{fig:first-e4-q05} compares the same seven procedures as Figure~\ref{fig:first-e4} at $q=.05$, using the same datasets.
At $q=.05$, the comparisons were qualitatively the same as at $q=.10$, but the small-sample FDR inflation of the procedures based on normal $p$-values was larger relative to the nominal level: at $n=100$, DPFA-n+, AdaFAT, and FARM-H / St+ had FDRs of $.1160$--$.1655$.
DPFA-t+ had FDR $.0576$--$.0596$ at $n=100$ (MCSEs $.0059$--$.0061$), and FAMT still exceeded the nominal level at $n=500$, with FDR $.0542$--$.0544$ (MCSE about $.0009$).

\FloatBarrier
\subsection{E4: Calibration across factor estimators}
\label{app:e4-common-calibration}

\begin{figure}[p]
 \centering
 \includegraphics[width=\linewidth]{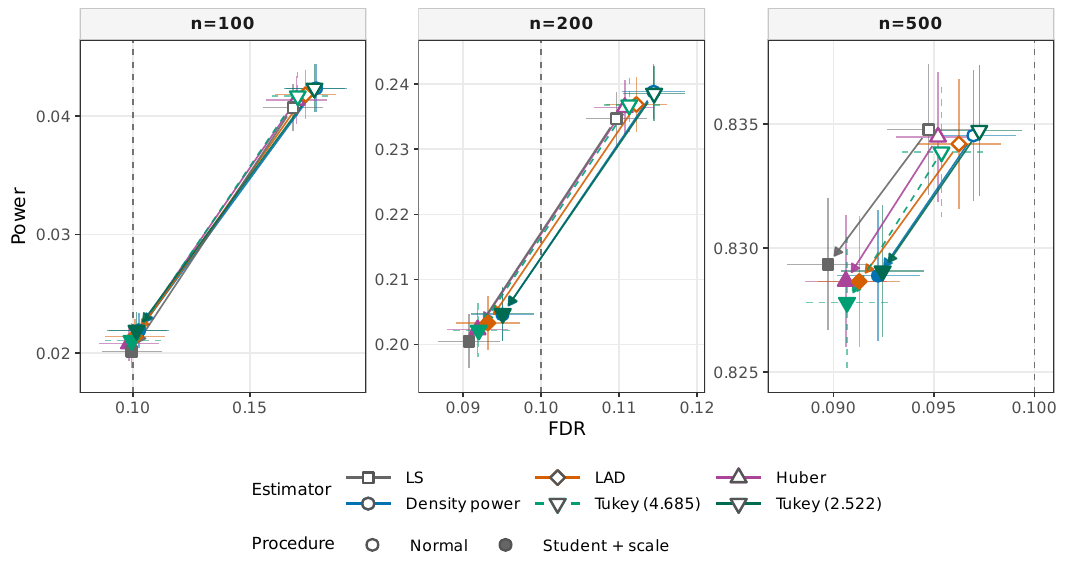}
 \caption{Calibration across factor estimators under random allocation in E4. All other settings and plotting conventions are as in Figure~\ref{fig:e4-common-calibration}.}
 \label{fig:e4-common-calibration-random}
\end{figure}

Figure~\ref{fig:e4-common-calibration-random} gives the calibration comparison under random allocation, complementing Figure~\ref{fig:e4-common-calibration} for aligned signals.
Under random allocation, all six calibrated settings gave similar results: at $n=500$, their FDRs were $.0897$--$.0924$ and powers $.8278$--$.8293$.
Mean pilot-based scales were $1.0136$--$1.0137$ at $n=100$ and $1.0030$--$1.0033$ at $n=500$ across estimators and both signal allocations.
All LS, LAD, Huber, and Tukey fits returned valid results without warnings, and all Huber and Tukey pilots and refits converged.
For Tukey constants 4.685 and 2.522, pilot fits required at most 20 and 55 iterations, respectively, and refits at most 16 and 44.

\subsection{E4: Calibration diagnostics and components of DPFA-t}
\label{app:e4-student-calibration}

Table~\ref{tab:e4-diagnostics} reports CC RMSE, raw null proportion estimates (denoted locally by $\wh c_{\mathrm{raw}}$ for each procedure), the pilot-based scale $\wh a$, and $\wh H_0(.01)$; the true null proportion is $.9$.
The CC RMSEs of DPFA-n and DPFA-t were nearly identical and decreased from $.1759$--$.1901$ at $n=100$ to $.1036$--$.1047$ at $n=500$.
At $n=100$, $\wh H_0(.01)$ averaged $.0132$--$.0134$ for DPFA-n and $.0104$--$.0106$ for DPFA-t, while both raw null proportion estimates exceeded $.9$ on average.
The FDR inflation of DPFA-n at small $n$ was thus accompanied by an excess of small null $p$-values, despite an average null proportion estimate above the true value.
All DPFA-n fits, Student pilots, and DPFA-t refits converged in at most 22 iterations, with no failures, warnings, or activation of the PCA variance floor.

\begin{table}[!htbp]
\centering
\small
\setlength{\tabcolsep}{3pt}
\caption{Calibration diagnostics for DPFA-n and DPFA-t in E4. Entries are replicate means (MCSE); CC RMSE is standardized by the true residual scales, and $\widehat H_0(.01)$ is the replicate-wise empirical null CDF at $.01$.}\label{tab:e4-diagnostics}
\smallskip
\noindent\textit{Panel A: CC RMSE and Student-pilot scale}\par\smallskip
\begin{tabular}{rrrr}
\toprule
 & \multicolumn{2}{c}{CC RMSE} & \\
\cmidrule(lr){2-3}
\multicolumn{1}{l}{$n$} & \multicolumn{1}{c}{DPFA-n} & \multicolumn{1}{c}{DPFA-t} & \multicolumn{1}{c}{$\widehat a$ (DPFA-t)} \\
\midrule
\multicolumn{4}{@{}l}{\textit{Random allocation}}\\
100 & .1761 (.0020) & .1759 (.0020) & 1.0137 (.0004) \\
200 & .1404 (.0014) & .1403 (.0014) & 1.0074 (.0002) \\
500 & .1037 (.0010) & .1036 (.0010) & 1.0030 (.0001) \\
\addlinespace
\multicolumn{4}{@{}l}{\textit{Aligned allocation}}\\
100 & .1901 (.0020) & .1901 (.0020) & 1.0137 (.0004) \\
200 & .1509 (.0014) & .1510 (.0014) & 1.0074 (.0002) \\
500 & .1047 (.0010) & .1046 (.0010) & 1.0030 (.0001) \\
\bottomrule
\end{tabular}
\par\bigskip
\noindent\textit{Panel B: Raw null-proportion estimates and null $p$-value rates}\par\smallskip
\begin{tabular}{rrrrr}
\toprule
 & \multicolumn{2}{c}{$\widehat c_{\mathrm{raw}}$} & \multicolumn{2}{c}{$\widehat H_0(.01)$} \\
\cmidrule(lr){2-3}\cmidrule(lr){4-5}
\multicolumn{1}{l}{$n$} & \multicolumn{1}{c}{DPFA-n} & \multicolumn{1}{c}{DPFA-t} & \multicolumn{1}{c}{DPFA-n} & \multicolumn{1}{c}{DPFA-t} \\
\midrule
\multicolumn{5}{@{}l}{\textit{Random allocation}}\\
100 & .9435 (.0004) & .9536 (.0004) & .0132 (.0001) & .0104 (.0001) \\
200 & .9239 (.0004) & .9291 (.0004) & .0117 (.0001) & .0104 (.0001) \\
500 & .9034 (.0004) & .9054 (.0004) & .0107 (.0001) & .0102 (.0001) \\
\addlinespace
\multicolumn{5}{@{}l}{\textit{Aligned allocation}}\\
100 & .9446 (.0004) & .9548 (.0004) & .0134 (.0001) & .0106 (.0001) \\
200 & .9245 (.0004) & .9298 (.0004) & .0119 (.0001) & .0105 (.0001) \\
500 & .9034 (.0004) & .9054 (.0004) & .0107 (.0001) & .0102 (.0001) \\
\bottomrule
\end{tabular}
\end{table}

\begin{figure}[p]
 \centering
 \includegraphics[width=\linewidth]{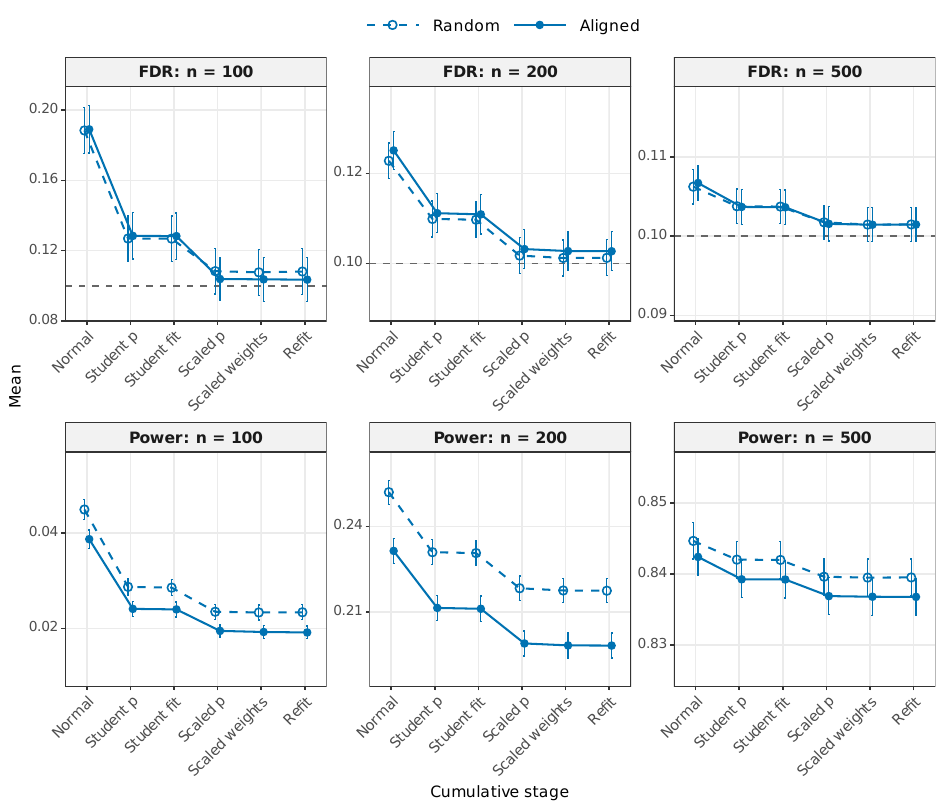}
 \caption{Cumulative component analysis in E4 at $q=.10$. Columns show $n=100,200,500$; rows show FDR and power. The six stages defined in this section run from Normal (DPFA-n+) to Refit (DPFA-t+). Open circles with dashed lines denote random allocation; filled circles with solid lines denote aligned allocation. Points and intervals show means and $\pm1.96$ MCSE over 1000 matched datasets per condition. Horizontal dashed lines mark $q$ in the FDR panels. Vertical scales vary by panel.}
 \label{fig:e4-ablation}
\end{figure}

To separate the components of DPFA-t, we compare six cumulative stages from DPFA-n+ to DPFA-t+ on the same 1000 datasets in each condition.
\begin{enumerate}[label=(\roman*),leftmargin=2em]
 \item Normal (DPFA-n+) uses the standard normal density for factor estimation, null proportion estimation, and $p$-values.
 \item Student $p$ retains the normal factor estimate and denominator and changes only the tail probabilities to $t_\nu$, $\nu=n-K-1$.
 \item Student fit also uses the $t_\nu$ density for factor estimation, null proportion estimation, and the denominator correction, without scale adjustment.
 \item Scaled $p$ retains this Student estimate and denominator but divides residuals by $\wh a$ for the $p$-values.
 \item The Scaled weights stage also evaluates the denominator weights at these scaled residuals, keeping the factor estimate fixed.
 \item Refit (DPFA-t+) additionally refits the factor realization at the fixed scale $\wh a$.
\end{enumerate}
All six stages use the corrected density power denominator, and stages (iv)--(vi) share the same pilot-based $\wh a$.
Figure~\ref{fig:e4-ablation} shows FDR and power across these stages for each sample size and signal allocation.
Adjacent-stage differences describe the incremental effects in this order.

At $n=100$, changing the tail probabilities and adjusting the residual scale reduced FDR by $.0606$--$.0615$ and $.0185$--$.0244$, respectively, while reducing power by $.0146$--$.0162$ and $.0045$--$.0051$.
Changing the density used for estimation, updating the denominator, and refitting had much smaller effects.
Across all six conditions, refitting changed FDR by at most $.0005$ and power by at most $.0001$ in absolute value.
Most of the calibration improvement thus occurred before the final refit, which makes factor estimation, null proportion estimation, and testing use the same scale-adjusted working null density.

\FloatBarrier
\subsection{E4: Upper tail of the false discovery proportion}
\label{app:e4-fdp}

Table~\ref{tab:e4-fdp} reports upper FDP quantiles and $\Pr(\mathrm{FDP}>.5)$ at $n=500$, counting zero FDP when no hypotheses are rejected.
BH had FDP above $.5$ in $1.7\%$ of replicates under random allocation and $1.5\%$ under aligned allocation; DPFA-t+ had no such replicate under either allocation.
Under aligned allocation, the 95th FDP percentiles were $.3019$ for BH and $.1604$ for DPFA-t+.

\begin{table}[!htbp]
\centering
\small
\setlength{\tabcolsep}{3pt}
\caption{FDR and the upper tail of FDP in E4 at $n=500$ and $q=.10$. Entries give estimated FDR, empirical FDP quantiles, and empirical $\Pr(\mathrm{FDP}>.5)$; parentheses give MCSEs. Quantiles are defined in Appendix~\ref{app:simulation-measures}; FDP is zero when no hypotheses are rejected.}\label{tab:e4-fdp}
\smallskip
\begin{tabular}{lrrrr}
\toprule
 & & \multicolumn{2}{c}{FDP quantile} & \\
\cmidrule(lr){3-4}
\multicolumn{1}{c}{Method} & \multicolumn{1}{c}{FDR (MCSE)} & \multicolumn{1}{c}{95th pct.} & \multicolumn{1}{c}{99th pct.} & \multicolumn{1}{c}{$\Pr(\mathrm{FDP}>.5)$ (MCSE)} \\
\midrule
\multicolumn{5}{@{}l}{\textit{Random allocation}}\\
t / BH & .0846 (.0035) & .3059 & .5845 & .0170 (.0041) \\
t / BY & .0114 (.0011) & .0667 & .1600 & .0000 (.0000) \\
DPFA-n+ & .1063 (.0011) & .1651 & .1909 & .0000 (.0000) \\
DPFA-t+ & .1015 (.0011) & .1596 & .1810 & .0000 (.0000) \\
\addlinespace
\multicolumn{5}{@{}l}{\textit{Aligned allocation}}\\
t / BH & .0854 (.0035) & .3019 & .5887 & .0150 (.0038) \\
t / BY & .0115 (.0012) & .0625 & .2000 & .0000 (.0000) \\
DPFA-n+ & .1067 (.0011) & .1667 & .1900 & .0000 (.0000) \\
DPFA-t+ & .1015 (.0011) & .1604 & .1835 & .0000 (.0000) \\
\bottomrule
\end{tabular}
\end{table}

\subsection{E4: Comparisons using public packages}
\label{app:e4-package}

Table~\ref{tab:e4-official} gives the comparison at $n=200$ summarized in Section~\ref{sec:numerical-studies}, based on 100 matched datasets per condition; both public packages use their native selection rules (Appendix~\ref{app:simulation-protocol}).
The FarmTest FDR estimates, $.1108$--$.1137$, differed from $.10$ by less than $1.96$ MCSE ($.0061$--$.0074$).

\begin{table}[!htbp]
\centering
\small
\setlength{\tabcolsep}{3pt}
\caption{Public-package comparison in E4 at $n=200$ and $q=.10$, using 100 matched datasets per allocation. FarmTest and MOUTHWASH use their native selection rules. Entries are estimated FDR and power (MCSE).}\label{tab:e4-official}
\smallskip
\begin{tabular}{lrrrr}
\toprule
 & \multicolumn{2}{l}{Random allocation} & \multicolumn{2}{l}{Aligned allocation} \\
\cmidrule(lr){2-3}\cmidrule(lr){4-5}
\multicolumn{1}{c}{Method} & \multicolumn{1}{c}{FDR (MCSE)} & \multicolumn{1}{c}{Power (MCSE)} & \multicolumn{1}{c}{FDR (MCSE)} & \multicolumn{1}{c}{Power (MCSE)} \\
\midrule
DPFA-n+ & .1234 (.0059) & .2546 (.0072) & .1265 (.0067) & .2330 (.0078) \\
DPFA-t+ & .1006 (.0062) & .2168 (.0077) & .0962 (.0065) & .1989 (.0079) \\
MOUTHWASH & .0198 (.0043) & .0708 (.0086) & .0169 (.0044) & .0408 (.0066) \\
FarmTest & .1108 (.0061) & .2338 (.0075) & .1137 (.0074) & .1871 (.0073) \\
FARM-H / $m$ & .1175 (.0062) & .2520 (.0070) & .1484 (.0084) & .1928 (.0070) \\
FARM-H / St+ & .1318 (.0061) & .2698 (.0069) & .1648 (.0084) & .2109 (.0075) \\
\bottomrule
\end{tabular}
\end{table}

\clearpage

\begingroup
\renewcommand{\refname}{References for the appendices}
\widowpenalty=10000
\clubpenalty=10000
\bibliographystyle{plainnat}
\bibliography{references}
\endgroup

\end{document}